\documentclass[fleqn,11pt]{wlscirep}
\usepackage[utf8]{inputenc}
\usepackage[T1]{fontenc}
\usepackage{xr-hyper}
\usepackage{hyperref}
\usepackage{booktabs}
\usepackage{threeparttable}
\usepackage{caption}
\usepackage{adjustbox}
\usepackage{multirow}
\usepackage{longtable}
\usepackage{xcolor}
\usepackage{tabularx}
\usepackage{makecell}
\usepackage{booktabs}
\usepackage{lineno}
\usepackage{float}
\newif\ifshowrev
\showrevtrue
\DeclareRobustCommand{\rev}[1]{\ifshowrev{\color{blue}#1}\else#1\fi}
\DeclareRobustCommand{\tbd}[1]{{\color{red}[\textbf{TBD} #1]}}

\title{Physics-hybrid emulation preserves street-scale thermal responses to urban design interventions}

\author[1,3,4,6]{Shengao Yi}
\author[2,*]{Tianhong Zhao}
\author[3,5]{Paolo Santi}
\author[1]{Xiaojiang Li}
\author[3,7]{Carlo Ratti}

\affil[1]{Department of City and Regional Planning, University of Pennsylvania, Philadelphia, PA 19104, USA}
\affil[2]{School of Artificial Intelligence, Shenzhen Technology University, Shenzhen 518118, China}
\affil[3]{Senseable City Laboratory, Massachusetts Institute of Technology, Cambridge, MA 02139, USA}
\affil[4]{Penn Institute for Urban Research, University of Pennsylvania, Philadelphia, PA 19104, USA}
\affil[5]{Istituto di Informatica e Telematica, CNR, Pisa, Italy}
\affil[6]{Leonard Davis Institute of Health Economics, University of Pennsylvania, Philadelphia, PA 19104, USA}
\affil[7]{Politecnico di Milano, Milan 20133, Italy}
\affil[*]{corresponding.author zhaotianhong@sztu.edu.cn}

\begin{abstract}

Pedestrian heat stress varies significantly across urban space, yet street-scale thermal modeling remains computationally demanding for evaluating alternative urban designs. Here, we develop SHADE-UTCI, a physics-hybrid emulator that combines deterministic shadow computation with learned radiative and surface temperature processes. Trained on 1-m resolution simulations from eight US cities, SHADE-UTCI reproduced the Universal Thermal Climate Index (UTCI) simulated by SOLWEIG with a city-averaged mean absolute error of 0.047~$^\circ$C, increasing to 0.181~$^\circ$C in the independently held-out city of New York. Incorporating deterministic shading reduced the root mean squared error of UTCI by 48\% in a matched architecture comparison. Against independent field observations in Phoenix and Dortmund, replacing SOLWEIG with SHADE-UTCI changed mean absolute errors by less than 0.3~$^\circ$C. Across 50 tree and building interventions in nine cities, SHADE-UTCI reproduced the direction of simulated thermal changes for 99.6\% of affected pixel-hours within 10 m of the interventions. End-to-end runtime benchmarks indicated a 22-fold acceleration over GPU-accelerated SOLWEIG. We deploy SHADE-UTCI in Shadeprint, a browser-based application that enables interactive evaluation of street-scale heat stress and urban design interventions in cities worldwide. These results establish a computational approach for integrating fine-scale thermal modeling into urban planning and design.
\end{abstract}

\begin{document}

\flushbottom
\maketitle

\thispagestyle{empty}

\section*{Introduction}

Extreme heat poses a growing challenge to urban environments, with implications for public health and outdoor thermal comfort \cite{tuholske2021global,vicedo2021burden}. At the pedestrian level, thermal conditions vary substantially across space and time due to interactions between urban geometry, vegetation, solar radiation, and atmospheric conditions \cite{lindberg2008solweig}. Buildings and tree canopies alter shading, sky view factors, and shortwave and longwave radiation exchanges, producing considerable variations in mean radiant temperature ($T_{\mathrm{mrt}}$) and outdoor thermal stress over short distances \cite{shashua2011influence,middel2016impact}. These variations shape pedestrian thermal exposure along streets and in public spaces, particularly during periods of intense solar exposure. Understanding fine-scale urban thermal environments is essential for assessing pedestrian heat exposure and informing climate-responsive urban planning, including street trees, shading infrastructure, and other heat mitigation strategies.

Physics-based urban microclimate models provide detailed representations of the processes governing outdoor thermal environments. Models such as ENVI-met simulate interactions among urban surfaces, vegetation, and the atmosphere, including airflow and heat exchange \cite{bruse1998simulating}, while the Solar and LongWave Environmental Irradiance Geometry (SOLWEIG) model calculates three-dimensional shortwave and longwave radiation fluxes to estimate spatial variations in $T_{\mathrm{mrt}}$ \cite{lindberg2008solweig,lindberg2011influence}. These models enable the assessment of thermal conditions under different urban geometries, vegetation configurations, and meteorological conditions. However, high-resolution simulations require substantial computational resources, particularly when extended across entire cities, multiple time periods, and alternative planning scenarios. Recent advances in GPU-accelerated simulation have improved computational efficiency and enabled city-scale thermal modeling \cite{li2021gpu,kamath2026solweig,zonato2026glide}. Nevertheless, repeated simulations across large spatial domains and diverse environmental conditions remain computationally demanding.

Recent advances in machine learning have enabled computationally efficient surrogate models for urban thermal environments. For example, Briegel et al.\ developed a U-Net-based emulator trained on SOLWEIG simulations to predict pedestrian-level $T_{\mathrm{mrt}}$ at 1-m resolution, enabling long-term thermal comfort assessments in Freiburg, Germany \cite{briegel2023modelling}. Yi et al.\ proposed GSM-UTCI, a multimodal deep learning framework integrating urban morphology, land cover, and meteorological conditions to predict monthly mean values of the Universal Thermal Climate Index (UTCI) for each hour of the day at fine spatial resolution and evaluate urban greening scenarios in Philadelphia \cite{yi2025planning}. These studies demonstrate the potential of machine learning to accelerate high-resolution thermal modeling. However, accurately representing spatially complex radiation processes remains challenging, particularly the effects of solar direction, building and canopy heights, and surrounding geometry on local shading. Inferring shadow patterns from urban geometry can introduce prediction errors, particularly at low solar elevations and near shadow boundaries. Ground surface temperatures also depend on prior solar exposure, which is not explicitly represented in models using only current-hour inputs. Urban design applications also impose a requirement beyond reconstructing existing thermal conditions: emulators must reproduce how thermal environments respond to changes in urban geometry. High predictive accuracy under existing conditions does not necessarily establish the reliability of estimated intervention effects.

\begin{figure}[htbp]
\centering
\includegraphics[width=\linewidth]{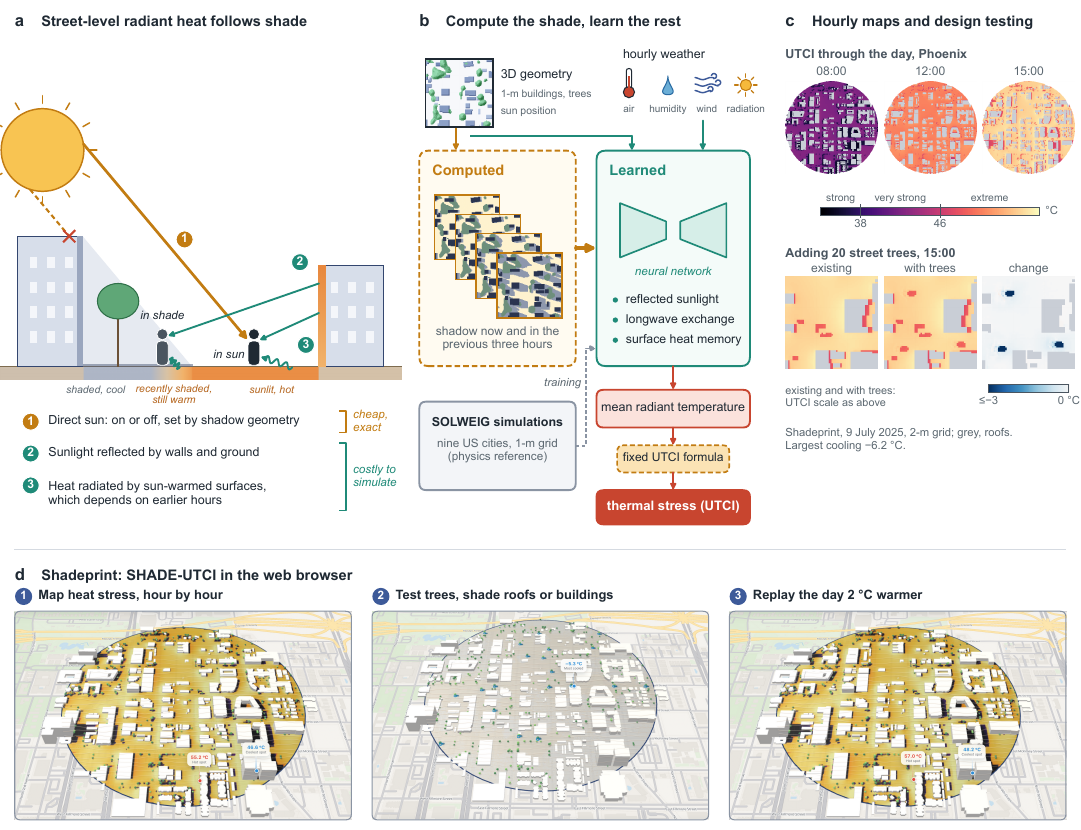}
\caption{\textbf{Conceptual framework of SHADE-UTCI and its application in urban design.}
\textbf{(a)} Pedestrian radiant heat exposure is influenced by direct sunlight (1), shortwave radiation reflected by walls and ground surfaces (2), and longwave radiation emitted by surrounding surfaces (3). Direct solar exposure depends on urban geometry and solar position, while surface temperatures and emitted radiation also depend on prior solar exposure.
\textbf{(b)} SHADE-UTCI computes ground shading for the current and three preceding hours using 1-m urban morphology data and solar geometry. A neural network trained on SOLWEIG simulations from eight US cities learns the remaining radiative exchange and surface temperature processes from urban geometry, shadow history, and hourly meteorological conditions. The network predicts $T_{\mathrm{mrt}}$, and UTCI is calculated using the fixed UTCI polynomial.
\textbf{(c)} SHADE-UTCI predictions in Shadeprint for a Phoenix neighborhood on 9 July 2025 at 2-m resolution. The top row shows UTCI at 08:00, 12:00, and 15:00, with heat stress category thresholds of 32, 38, and 46~$^\circ$C for strong, very strong, and extreme heat stress, respectively. The bottom row shows UTCI at 15:00 before and after adding 20 street trees and the resulting change. The maximum reduction in UTCI was 6.2~$^\circ$C. Gray areas indicate buildings.
\textbf{(d)} Shadeprint enables users to run SHADE-UTCI in a web browser to (1) map hourly heat stress, (2) evaluate tree, shading structure, and building interventions, and (3) assess thermal conditions with air temperature increased by 2~$^\circ$C.}
\label{fig:concept}
\end{figure}

To address these challenges, we develop the Shadow-Hybrid Attention-Decoupled Emulator for UTCI (SHADE-UTCI), a physics-hybrid emulator that combines deterministic ground shading with learned radiative exchange and surface temperature processes. Using 1-m resolution SOLWEIG simulations across nine US cities, we examine how deterministic shading and hybrid architecture improve thermal reconstruction, whether the resulting emulator generalizes across urban environments, and whether it preserves thermal responses to changes in urban geometry. We further evaluate agreement with independent field observations and computational performance relative to GPU-accelerated SOLWEIG. Finally, we demonstrate the integration of SHADE-UTCI into Shadeprint, a browser-based application for interactive thermal assessment of urban design interventions (Fig.~\ref{fig:concept}).

\section*{Results}
\subsection*{High-fidelity reconstruction of street-scale thermal environments}

We evaluated SHADE-UTCI against SOLWEIG-GPU on 97,488 patch-hours from spatially held-out locations in the eight development cities. SHADE-UTCI reproduced SOLWEIG-GPU simulations with a city-averaged mean absolute error (MAE) of 0.047~$^\circ$C and root mean squared error (RMSE) of 0.135~$^\circ$C for UTCI, with a pooled coefficient of determination ($R^2$) of 0.9998. The corresponding $T_{\mathrm{mrt}}$ MAE and RMSE were 0.180 and 0.529~$^\circ$C, respectively. Pixel-hour predictions closely followed the 1:1 line across the test ranges of UTCI (approximately 10--50~$^\circ$C) and $T_{\mathrm{mrt}}$ (approximately 5--85~$^\circ$C). Pooled bias was 0.002~$^\circ$C for UTCI and 0.007~$^\circ$C for $T_{\mathrm{mrt}}$ (Fig.~\ref{fig:accuracy}b). Pooled and city-averaged performance metrics are reported in Supplementary Table~\ref{tab:benchmark_full}.

To assess fine-scale spatial reconstruction independently of differences in patch-mean thermal conditions, we calculated the patch-demeaned anomaly $R^2$, which was 0.995 for both UTCI and $T_{\mathrm{mrt}}$ (Supplementary Table~\ref{tab:benchmark_full}). At selected test locations, SHADE-UTCI reproduced thermal contrasts between sunlit and shaded surfaces and the movement of shadow boundaries throughout the day. Patch-level UTCI MAE ranged from 0.04 to 0.05~$^\circ$C in Chicago and from 0.09 to 0.18~$^\circ$C in Los Angeles. Emulation errors were concentrated near shadow boundaries and building edges, particularly around elongated shadows at 18:30 in Los Angeles (Fig.~\ref{fig:accuracy}a; $T_{\mathrm{mrt}}$ results in Supplementary Fig.~\ref{fig:reconstruction_tmrt}).

Across the diurnal cycle, pooled UTCI RMSE was approximately 0.03~$^\circ$C at night and reached 0.19~$^\circ$C at 07:30 (Supplementary Table~\ref{tab:hourly_results}). Errors were largest in the early morning (06:30--08:30) and late afternoon (15:30--18:30), corresponding to periods of low solar elevation and elongated shadows. City-averaged UTCI MAE was 0.016~$^\circ$C at night and peaked at 0.079~$^\circ$C (95\% confidence interval (CI): 0.076--0.083~$^\circ$C) at 16:30. The corresponding $T_{\mathrm{mrt}}$ MAEs were 0.055 and 0.325~$^\circ$C (95\% CI: 0.311--0.340~$^\circ$C), respectively (Fig.~\ref{fig:accuracy}c). Predictions of shortwave and longwave radiation, ground surface temperature, solar visibility, and absorbed radiant flux density achieved pooled $R^2$ values of 0.9946--0.9993 and spatial anomaly $R^2$ values of 0.9854--0.9963 (Supplementary Table~\ref{tab:auxiliary_results}).

\begin{figure}[htbp]
\centering
\includegraphics[width=\linewidth]{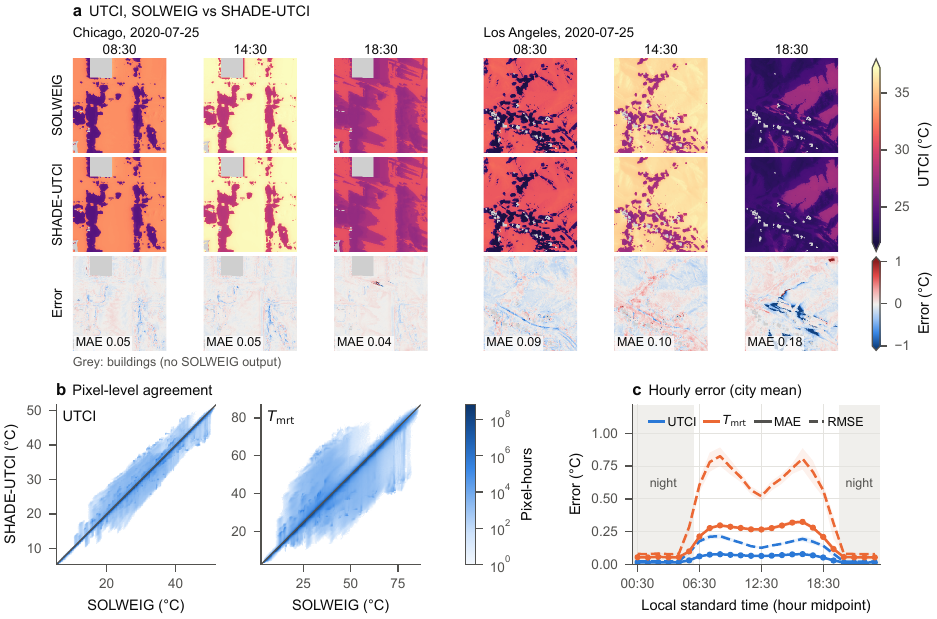}
\caption{\textbf{Reconstruction of SOLWEIG-GPU thermal fields at spatially held-out test locations.}
\textbf{(a)} UTCI simulated by SOLWEIG-GPU (top row), predicted by SHADE-UTCI (middle row), and emulation errors (SHADE-UTCI minus SOLWEIG-GPU; bottom row) for two held-out test patches in Chicago and Los Angeles on 25 July 2020 at 08:30, 14:30, and 18:30 local standard time (hour midpoints). For each city, the patch with the largest spatial standard deviation of SOLWEIG-GPU UTCI at 14:30 was selected. Simulated and predicted UTCI share a common color scale, and emulation errors are clipped at $\pm1$~$^\circ$C for visualization. Numbers indicate patch-level MAE. Gray areas indicate buildings, where pedestrian-level thermal outputs are unavailable.
\textbf{(b)} Pixel-hour agreement between SHADE-UTCI and SOLWEIG-GPU for UTCI and $T_{\mathrm{mrt}}$ across the complete eight-city test set (97,488 patch-hours). Colors indicate pixel-hour counts on a logarithmic scale, and diagonal lines indicate 1:1 agreement.
\textbf{(c)} Hourly MAE (solid lines) and RMSE (dashed lines) for UTCI and $T_{\mathrm{mrt}}$, averaged across the eight cities with equal weight. Shaded bands indicate 95\% CIs derived from 2,000 city-stratified bootstrap resamples of source tiles. Gray vertical bands indicate nighttime hours. The corresponding $T_{\mathrm{mrt}}$ maps are shown in Supplementary Fig.~\ref{fig:reconstruction_tmrt}.}
\label{fig:accuracy}
\end{figure}

\subsection*{Deterministic shading and hybrid architecture improve thermal reconstruction}

Nine model architectures were compared using a common benchmark of 164,856 training patch-hours and 97,488 spatially held-out test patch-hours across eight cities. All models shared the same random seed, normalization statistics, validation data, and optimization protocol (Table~\ref{tab:benchmark}). SHADE-UTCI achieved the lowest city-averaged MAE and RMSE for both UTCI and $T_{\mathrm{mrt}}$. Its UTCI MAE was 0.047~$^\circ$C, compared with 0.109~$^\circ$C for the standard U-Net, 0.097~$^\circ$C for the Swin-style U-Net, and 0.248~$^\circ$C for the re-implemented Briegel et al.\ model \cite{briegel2023modelling}. Despite having 32\% more parameters than SHADE-UTCI, the Swin-style U-Net had 2.3 times its city-averaged UTCI RMSE. Paired differences in city-averaged errors and their 95\% CIs are shown in Fig.~\ref{fig:shadow_contribution}a, with detailed metrics in Supplementary Tables~\ref{tab:benchmark_full} and \ref{tab:city_results}.

Model comparisons indicate the importance of both deterministic shading and spatial context for thermal reconstruction (Fig.~\ref{fig:shadow_contribution}a; Table~\ref{tab:benchmark}). Adding the eight shadow-history channels to the standard U-Net reduced city-averaged UTCI RMSE by 42\% (from 0.329 to 0.189~$^\circ$C) and $T_{\mathrm{mrt}}$ RMSE by 43\% (from 1.26 to 0.71~$^\circ$C), but reduced UTCI MAE by only 17\%, with a small positive UTCI bias remaining (Supplementary Table~\ref{tab:benchmark_full}). The per-pixel multilayer perceptron (MLP), which received the same shadow information but lacked spatial context, had a UTCI MAE of 0.219~$^\circ$C and RMSE of 0.390~$^\circ$C. With the same shadow input, SHADE-UTCI achieved 49\% lower city-averaged UTCI MAE and 29\% lower RMSE than the shadow-informed U-Net.

Emulation errors varied with solar conditions and distance to shadow boundaries (Fig.~\ref{fig:shadow_contribution}b,c). During periods of low solar elevation (06:30--08:30 and 15:30--18:30), city-averaged UTCI MAE was 0.18~$^\circ$C for the standard U-Net, 0.13~$^\circ$C for the shadow-informed U-Net, and 0.07~$^\circ$C for SHADE-UTCI. At SOLWEIG shadow boundaries, the UTCI MAE of the standard U-Net was 0.54~$^\circ$C on the sunlit side and 0.42~$^\circ$C on the shaded side. The corresponding errors decreased to 0.16 and 0.18~$^\circ$C with deterministic shadow input and to 0.10 and 0.12~$^\circ$C with SHADE-UTCI. Beyond 16~m from shadow boundaries, errors of the per-pixel MLP remained substantially larger than those of SHADE-UTCI, indicating the importance of surrounding geometry beyond local shading conditions. In a Phoenix test patch at 18:30, with a solar elevation of 13$^\circ$, the errors of the standard U-Net followed elongated building shadows, with a patch-level MAE of 0.15~$^\circ$C compared with 0.05~$^\circ$C for SHADE-UTCI (Fig.~\ref{fig:shadow_contribution}d).

Architecture ablations further examined the contributions of height-aware solar attention (HSA), decoder structure, and deterministic shading (Supplementary Table~\ref{tab:matched_ablations}, Panel A). In matched comparisons without deterministic shadow input, introducing HSA reduced city-averaged UTCI RMSE by 4\%, while introducing the dual decoder reduced RMSE by a further 6\%. Adding deterministic shadow history to the dual-decoder architecture produced the largest improvement, reducing UTCI RMSE from 0.265 to 0.139~$^\circ$C (48\%; 95\% CI for the difference: $-0.133$ to $-0.118$~$^\circ$C), UTCI MAE by 27\%, and $T_{\mathrm{mrt}}$ RMSE by 46\%. Pooled UTCI RMSE decreased by 56--62\% during the early morning and late afternoon, with minimal changes at night (Supplementary Table~\ref{tab:hourly_results}). Compared with the shadow-informed dual-decoder model, SHADE-UTCI further reduced city-averaged UTCI RMSE by 2.7\% and MAE by 7.3\%, with approximately 5\% fewer parameters. The two architectures exhibited similar error patterns across hours and distances from shadow boundaries (Fig.~\ref{fig:shadow_contribution}b,c).

Matched experiments also examined deterministic UTCI calculation and full multi-task supervision (Supplementary Table~\ref{tab:matched_ablations}, Panel B). With thermal labels only, calculating UTCI from predicted $T_{\mathrm{mrt}}$ using the fixed polynomial slightly reduced city-averaged UTCI MAE (from 0.068 to 0.066~$^\circ$C), while increasing RMSE (from 0.151 to 0.159~$^\circ$C). The fixed polynomial maintained consistency between UTCI and predicted $T_{\mathrm{mrt}}$. Full multi-task supervision, without changing the network architecture, reduced UTCI MAE by 29\% (from 0.066 to 0.047~$^\circ$C; 95\% CI for the difference: $-0.020$ to $-0.018$~$^\circ$C) and RMSE by 15\%. The improvements were strongest at night and around midday, with smaller reductions during periods of low solar elevation. Across solar elevations, canopy cover, building cover, and building height, SHADE-UTCI consistently achieved the lowest UTCI and $T_{\mathrm{mrt}}$ MAE, although its confidence intervals overlapped with those of the shadow-informed dual-decoder model (Supplementary Fig.~\ref{fig:conditions}).
\begin{table}[htbp]
\centering
\caption{\textbf{Benchmark comparison on the eight-city held-out test set.}
All nine models were trained from scratch on the same 164,856 training patch-hours (seed 2026) and evaluated on 97,488 test patch-hours. Error metrics are averaged across cities with equal weight and expressed in $^\circ$C. Exact shadow indicates access to deterministic ground shading for the current and three preceding hours, calculated using the SOLWEIG shadow algorithm. Complete performance metrics and pooled results are reported in Supplementary Table~\ref{tab:benchmark_full}.}
\label{tab:benchmark}
\small
\setlength{\tabcolsep}{4pt}
\renewcommand{\arraystretch}{1.15}
\begin{tabularx}{\textwidth}{@{}Xcccccc@{}}
\toprule
Model &
\makecell{Exact\\shadow} &
\makecell{Parameters\\(M)} &
\makecell{UTCI\\MAE} &
\makecell{UTCI\\RMSE} &
\makecell{$T_{\mathrm{mrt}}$\\MAE} &
\makecell{$T_{\mathrm{mrt}}$\\RMSE} \\
\midrule
Standard U-Net
& No & 7.77 & 0.109 & 0.329 & 0.360 & 1.256 \\
Swin-style U-Net
& No & 27.20 & 0.097 & 0.314 & 0.336 & 1.200 \\
Briegel et al.\ U-Net$^{a}$
& No & 3.29 & 0.248 & 0.608 & 0.932 & 2.299 \\
\addlinespace[2pt]
Per-pixel MLP + shadow
& Yes & 0.14 & 0.219 & 0.390 & 0.828 & 1.541 \\
U-Net + shadow
& Yes & 7.77 & 0.091 & 0.189 & 0.289 & 0.710 \\
\addlinespace[2pt]
HSA + single decoder
& No & 18.59 & 0.077 & 0.283 & 0.292 & 1.082 \\
HSA + dual decoder
& No & 20.35 & 0.069 & 0.265 & 0.263 & 1.012 \\
HSA + dual decoder + shadow
& Yes & 21.67 & 0.050 & 0.139 & 0.193 & 0.543 \\
\textbf{SHADE-UTCI}
& Yes & 20.59 & \textbf{0.047} & \textbf{0.135} & \textbf{0.180} & \textbf{0.529} \\
\bottomrule
\end{tabularx}

\vspace{4pt}
\begin{minipage}{\textwidth}
\footnotesize
$^{a}$Re-implemented using the available morphology inputs and the common benchmark protocol (Methods). Detailed model configurations are provided in Supplementary Table~\ref{tab:model_definitions}.
\end{minipage}
\end{table}

\begin{figure}[htbp]
\centering
\includegraphics[width=\linewidth]{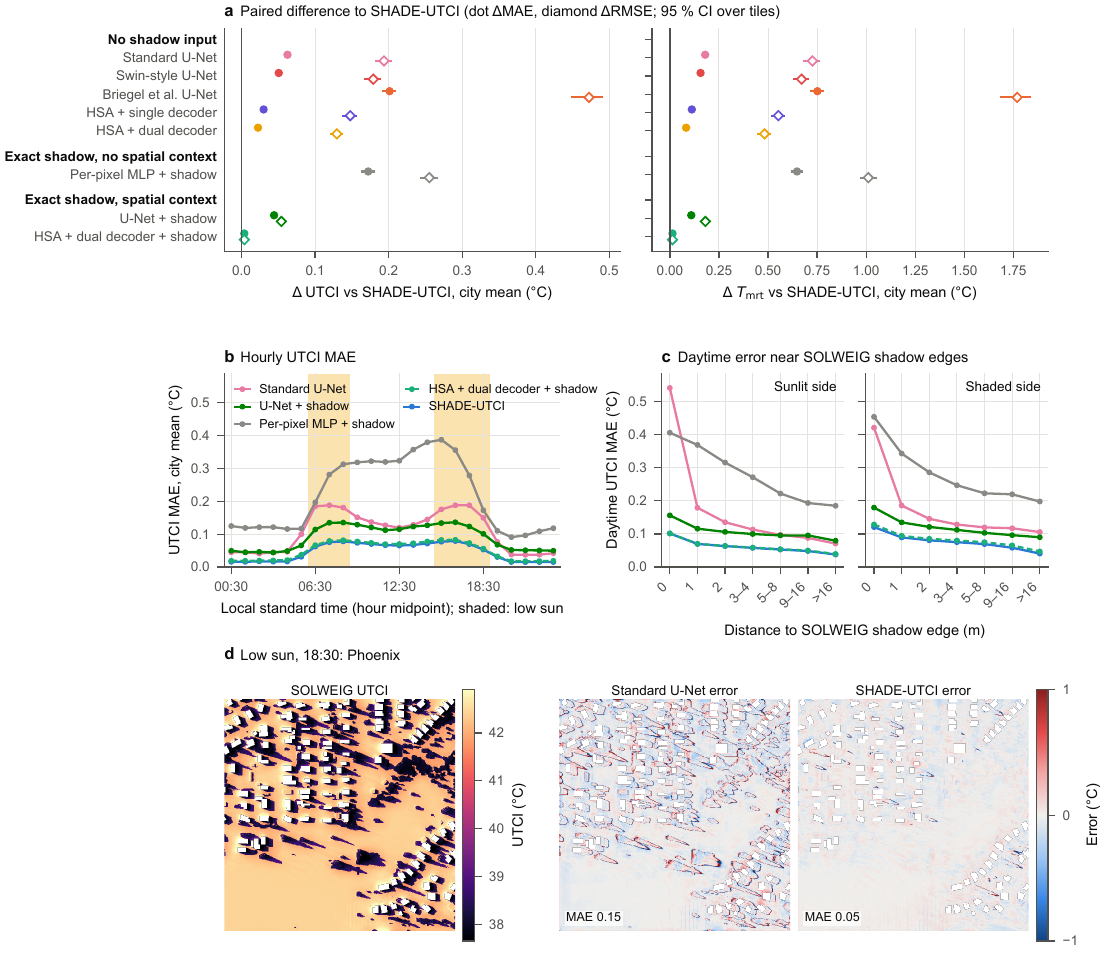}
\caption{\textbf{Contributions of deterministic shading and spatial context to thermal reconstruction.}
\textbf{(a)} Paired differences in city-averaged MAE (filled circles) and RMSE (open diamonds) between comparison models and SHADE-UTCI for UTCI (left) and $T_{\mathrm{mrt}}$ (right). Models are grouped by access to deterministic shadow information and spatial context. Positive values indicate larger errors than SHADE-UTCI. Horizontal lines indicate 95\% CIs from 2,000 city-stratified bootstrap resamples of source tiles, with identical resamples used across models.
\textbf{(b)} Hourly UTCI MAE averaged across the eight cities with equal weight. Shaded bands indicate periods of low solar elevation (06:30--08:30 and 15:30--18:30 local standard time).
\textbf{(c)} Daytime UTCI MAE by distance to the nearest SOLWEIG shadow boundary for sunlit (left) and shaded (right) pixels. The dashed curves for HSA + dual decoder + shadow in (b) and (c) nearly overlap those for SHADE-UTCI.
\textbf{(d)} SOLWEIG-GPU UTCI and emulation errors (model minus SOLWEIG-GPU) of the standard U-Net and SHADE-UTCI for a held-out test patch in Phoenix on 22 June 2020 at 18:30 (solar elevation of 13$^\circ$). The patch was selected based on the largest spatial variability of SOLWEIG-GPU UTCI among the exported patches at this hour. Numbers indicate patch-level MAE. White areas indicate buildings. All panels are based on the eight-city held-out test set.}
\label{fig:shadow_contribution}
\end{figure}
\subsection*{Generalization across development cities and to New York City}

\begin{figure}[htbp]
\centering
\includegraphics[width=\textwidth]{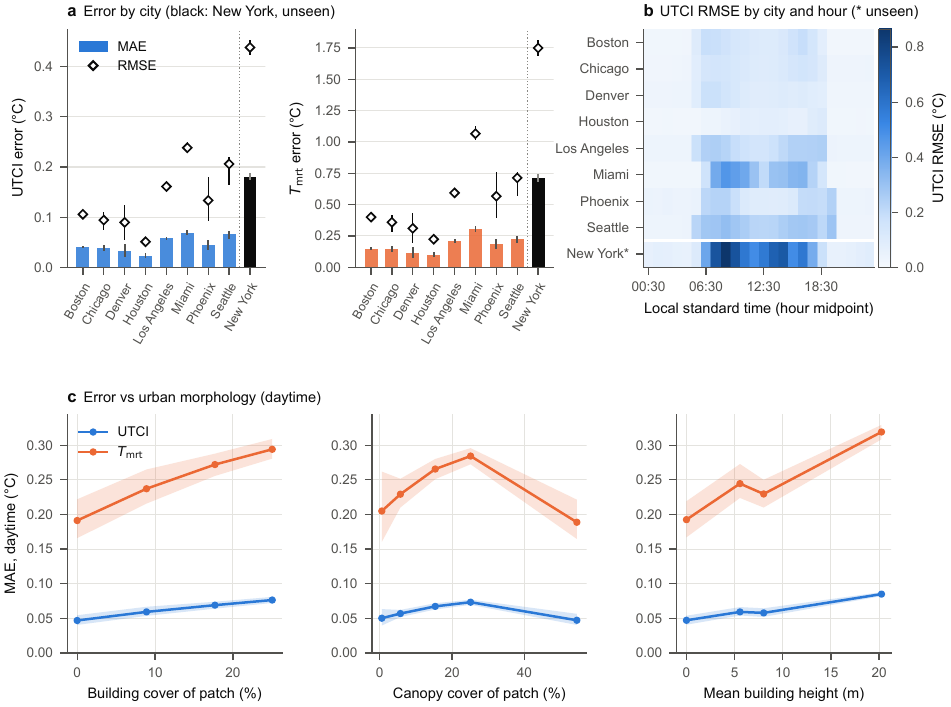}
\caption{\textbf{Generalization across the development cities and to New York City.}
\textbf{(a)} MAE (bars) and RMSE (diamonds) of SHADE-UTCI relative to SOLWEIG-GPU for UTCI (left) and $T_{\mathrm{mrt}}$ (right) across the test locations of each development city and in New York City (black), which was excluded from training, normalization, and model selection. Vertical lines indicate 95\% CIs from 2,000 bootstrap resamples of source tiles within each city. The Boston and Miami test sets each contain only two source tiles, limiting the reliability of the bootstrap confidence intervals.
\textbf{(b)} UTCI RMSE by city and hour. Hours are shown in local standard time as interval midpoints, and New York City is shown in the bottom row.
\textbf{(c)} Daytime MAE of UTCI and $T_{\mathrm{mrt}}$ across the eight-city test set as a function of patch-level building cover, canopy cover, and mean building height over building pixels. Patches were grouped into quantile bins. Points indicate bin medians, and shaded bands indicate 95\% CIs from 2,000 city-stratified bootstrap resamples of source tiles.}
\label{fig:generalization}
\end{figure}

Performance was evaluated at spatially held-out locations across the eight development cities and in New York City, which was excluded from training, normalization, and model selection. Across the development-city test locations, UTCI MAE ranged from 0.023~$^\circ$C in Houston to 0.068~$^\circ$C in Miami, and RMSE ranged from 0.051 to 0.238~$^\circ$C (Fig.~\ref{fig:generalization}a; Supplementary Table~\ref{tab:city_results}). The corresponding $T_{\mathrm{mrt}}$ MAE ranged from 0.102~$^\circ$C in Houston to 0.304~$^\circ$C in Miami. SHADE-UTCI achieved the lowest or joint-lowest UTCI MAE in every development city. Miami had a positive UTCI bias of 0.026~$^\circ$C, while biases in all other cities were within $\pm0.007$~$^\circ$C. Miami also had the smallest test set, comprising two source tiles and 45 patch-days.

Across the eight development cities, emulation errors were larger during daytime and smallest at night (Fig.~\ref{fig:generalization}b). Daytime MAE increased with building cover and mean building height, from approximately 0.05 to 0.08~$^\circ$C for UTCI and from 0.19 to 0.29--0.32~$^\circ$C for $T_{\mathrm{mrt}}$. Errors were highest at intermediate canopy cover (approximately 25\%) and lowest in patches with the highest canopy cover (Fig.~\ref{fig:generalization}c).

In New York City, the same SHADE-UTCI checkpoint achieved a UTCI MAE of 0.181~$^\circ$C (95\% CI: 0.175--0.186), an RMSE of 0.438~$^\circ$C (0.424--0.452), and a patch-demeaned anomaly $R^2$ of 0.948 across 138,024 patch-hours at 1,917 locations. The corresponding $T_{\mathrm{mrt}}$ MAE and RMSE were 0.713 and 1.749~$^\circ$C, respectively. UTCI MAE and RMSE were 3.9 and 3.2 times the corresponding city-averaged values across the eight development cities (Fig.~\ref{fig:generalization}a). SHADE-UTCI exhibited a cold bias relative to SOLWEIG-GPU in New York City of $-0.109$~$^\circ$C for UTCI and $-0.436$~$^\circ$C for $T_{\mathrm{mrt}}$. Errors were largest in the morning, with hourly UTCI RMSE peaking at 0.87~$^\circ$C at 08:30 (bias: $-0.36$~$^\circ$C). Nighttime RMSE remained below 0.09~$^\circ$C (Fig.~\ref{fig:generalization}b; Supplementary Table~\ref{tab:nyc_results}).

\subsection*{Agreement with independent field observations}

\begin{figure}[htbp]
\centering
\includegraphics[width=\linewidth]{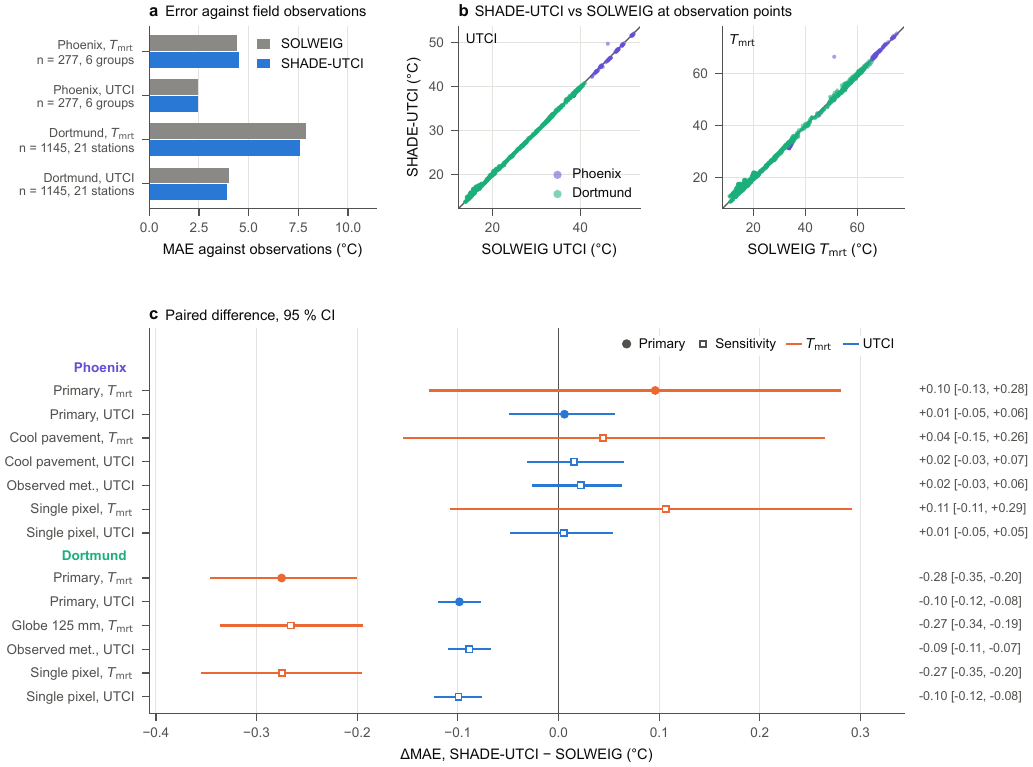}
\caption{\textbf{Agreement of SOLWEIG-GPU and SHADE-UTCI with independent field observations.}
\textbf{(a)} MAE of SOLWEIG-GPU (gray) and SHADE-UTCI (blue) against field-derived $T_{\mathrm{mrt}}$ and UTCI on identical records: 277 records collected over conventional asphalt surfaces in Phoenix (COPE; Garfield, Maryvale, and Westcliff, August--September 2020; six neighborhood--surface groups) and 1,145 station-hours from 21 stations of the Dortmund biometeorological network (30 June--2 July 2025).
Model values were extracted as medians within a square window with a nominal half-width of 3~m around each observation location.
\textbf{(b)} Agreement between SHADE-UTCI and SOLWEIG-GPU for UTCI and $T_{\mathrm{mrt}}$ at the same observation locations and times. Diagonal lines indicate 1:1 agreement.
\textbf{(c)} Paired differences in MAE ($\Delta\mathrm{MAE}=\mathrm{MAE}_{\mathrm{SHADE}}-\mathrm{MAE}_{\mathrm{SOLWEIG}}$). Negative values indicate lower observational errors for SHADE-UTCI. Filled circles indicate the primary analysis, and open squares indicate sensitivity analyses using cool-pavement records in Phoenix ($n=229$), single-pixel extraction, UTCI recalculated with observed air temperature, relative humidity, and height-adjusted wind speed, and $T_{\mathrm{mrt}}$ derived using a 125-mm globe diameter in Dortmund. Horizontal lines indicate 95\% CIs from 5,000 paired bootstrap resamples of clusters (neighborhood--surface groups in Phoenix and stations in Dortmund). Numerical estimates and CIs are shown on the right.}
\label{fig:observations}
\end{figure}

We evaluated model agreement with two independent field datasets: the Phoenix Cool Pavement Evaluation (COPE) dataset in the United States and the Dortmund biometeorological station network in Germany. Phoenix is one of the development cities, but none of the COPE measurement dates was included in model training. SOLWEIG-GPU and SHADE-UTCI were evaluated against the same field-derived $T_{\mathrm{mrt}}$ and UTCI values. We calculated the MAE of each model and the paired difference, $\Delta\mathrm{MAE}=\mathrm{MAE}_{\mathrm{SHADE}}-\mathrm{MAE}_{\mathrm{SOLWEIG}}$, using common valid records (Fig.~\ref{fig:observations}). The same SHADE-UTCI checkpoint was used for both datasets.

In Phoenix, the primary analysis included 277 valid records collected over conventional asphalt surfaces in Garfield, Maryvale, and Westcliff. SOLWEIG-GPU and SHADE-UTCI achieved $T_{\mathrm{mrt}}$ MAEs of 4.44 and 4.53~$^\circ$C, respectively, with a paired difference of $+0.10$~$^\circ$C (95\% CI: $-0.13$ to $+0.28$). The corresponding UTCI MAEs both rounded to 2.44~$^\circ$C, with a paired difference of $+0.01$~$^\circ$C ($-0.05$ to $+0.06$) (Fig.~\ref{fig:observations}a,c). At the same observation locations and times, SHADE-UTCI reproduced SOLWEIG-GPU with a UTCI MAE of 0.12~$^\circ$C and a $T_{\mathrm{mrt}}$ MAE of 0.52~$^\circ$C (Fig.~\ref{fig:observations}b). Recalculating UTCI using observed air temperature, relative humidity, and height-adjusted wind speed reduced UTCI MAE to 1.09~$^\circ$C for SOLWEIG-GPU and 1.12~$^\circ$C for SHADE-UTCI, indicating the contribution of meteorological forcing to observational errors. Paired differences remained small across sensitivity analyses using cool-pavement records ($n=229$; $\Delta$MAE of $+0.04$~$^\circ$C for $T_{\mathrm{mrt}}$ and $+0.02$~$^\circ$C for UTCI), single-pixel extraction ($+0.11$ and $+0.01$~$^\circ$C), and observed meteorology ($+0.02$~$^\circ$C for UTCI). All 95\% CIs included zero (Fig.~\ref{fig:observations}c; Supplementary Table~\ref{tab:field_results}). The Phoenix CIs should be interpreted with caution because the bootstrap analysis included only six clusters.

In Dortmund, which was excluded from model development, field measurements were collected by a biometeorological station network from 30 June to 2 July 2025. After quality control and spatiotemporal matching, the analysis included 1,145 station-hours from 21 stations. SOLWEIG-GPU and SHADE-UTCI had $T_{\mathrm{mrt}}$ MAEs of 7.87 and 7.59~$^\circ$C and UTCI MAEs of 4.01 and 3.91~$^\circ$C, respectively. The paired differences were $-0.28$~$^\circ$C for $T_{\mathrm{mrt}}$ (95\% CI: $-0.35$ to $-0.20$) and $-0.10$~$^\circ$C for UTCI ($-0.12$ to $-0.08$) (Fig.~\ref{fig:observations}a,c). SHADE-UTCI predicted slightly higher UTCI and $T_{\mathrm{mrt}}$ than SOLWEIG-GPU, with mean differences of $+0.11$ and $+0.35$~$^\circ$C, respectively. This positive offset partly compensated for the cold bias of SOLWEIG-GPU relative to observations (UTCI bias of $-2.96$~$^\circ$C). At the observation locations and times, SHADE-UTCI reproduced SOLWEIG-GPU with a UTCI MAE of 0.16~$^\circ$C and a $T_{\mathrm{mrt}}$ MAE of 0.56~$^\circ$C (Fig.~\ref{fig:observations}b). The paired differences remained similar when using a 125-mm globe diameter ($-0.27$~$^\circ$C for $T_{\mathrm{mrt}}$), single-pixel extraction ($-0.27$ and $-0.10$~$^\circ$C), and observed meteorology ($-0.09$~$^\circ$C for UTCI) (Fig.~\ref{fig:observations}c). Validation settings and station-level errors are provided in Supplementary Tables~\ref{tab:dortmund_validation}, \ref{tab:field_results}, and \ref{tab:field_sites}. Across both field datasets, the differences in observational MAE between SHADE-UTCI and SOLWEIG-GPU were small relative to the observational errors of either model.

\subsection*{Fidelity of thermal responses to urban design interventions}

We evaluated thermal responses to changes in building and canopy geometry using paired SOLWEIG-GPU simulations across nine cities. The experiment covered one simulation tile and one date per city, with 50 edits spanning six intervention types: tree addition, tree removal, building addition, building removal, building-height adjustment, and combined building and street-tree addition (Supplementary Table~\ref{tab:intervention_design}). 
Pixel-level responses were evaluated over 3,936 patch-hours, comprising 58 prediction patches containing edited pixels and 106 neighboring patches whose morphology context contained an edit. Patch-level comparisons were restricted to the 58 edited patches. 
Unedited SOLWEIG-GPU simulations reproduced the archived reference fields exactly for all nine output variables. Changes in UTCI and $T_{\mathrm{mrt}}$ were calculated relative to each model's unedited baseline under identical meteorological forcing. In the SOLWEIG-GPU reference simulations, the mean absolute daytime UTCI change was below 0.02~$^\circ$C at distances of 30--100~m from the edits and approached zero beyond 100~m. Response magnitudes and spatial variability by intervention type are reported in Supplementary Table~\ref{tab:intervention_results} (Panel A).

\begin{figure}[htbp]
\centering
\includegraphics[width=\linewidth]{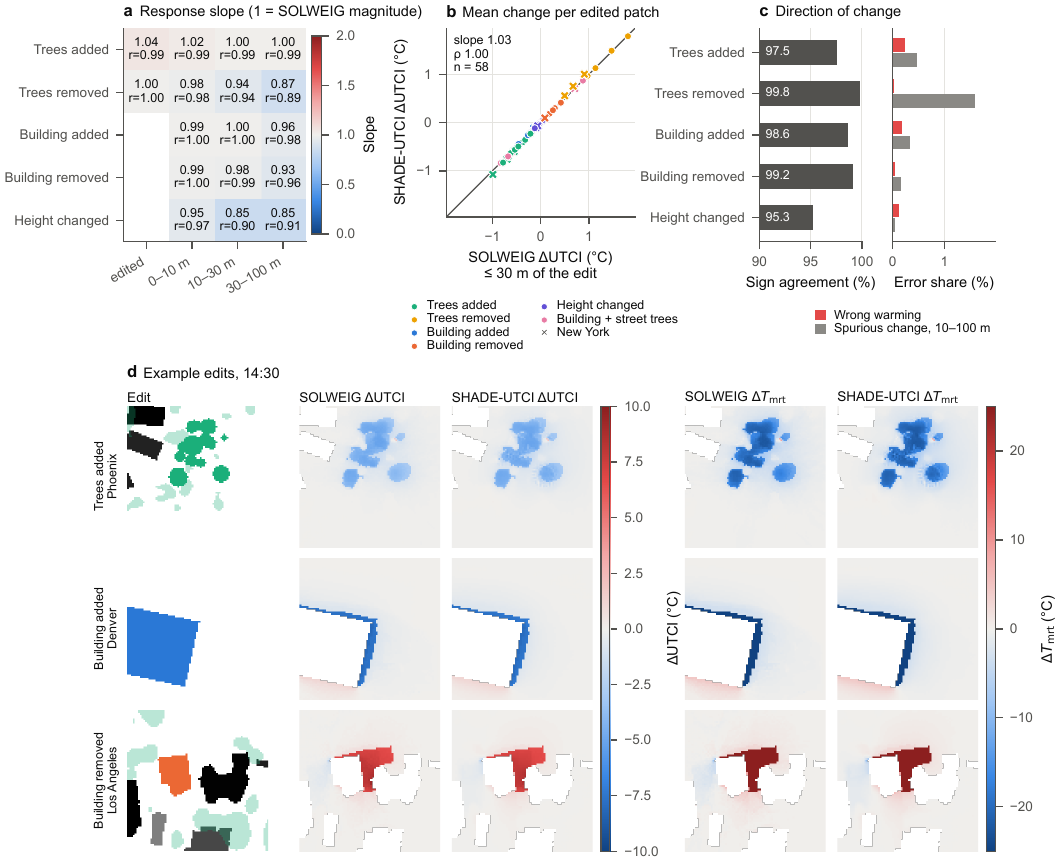}
\caption{\textbf{Fidelity of thermal responses to urban design interventions.}
Daytime thermal changes (edited minus baseline) from paired SOLWEIG-GPU simulations and SHADE-UTCI predictions across nine simulation tiles. Pixel-level metrics include both edited and neighboring patches, whereas patch-level metrics include only the 58 patches containing edited pixels.
\textbf{(a)} Regression slopes through the origin of emulated against simulated UTCI changes by intervention type and distance from the edit, with correlations ($r$) calculated across pixel-hours. A slope of 1 indicates agreement in response magnitude. Cells with fewer than 2,000 pixel-hours are left blank. Edited building pixels are excluded from the evaluation. CIs from 2,000 bootstrap resamples of the nine source tiles are reported in Supplementary Table~\ref{tab:intervention_results}.
\textbf{(b)} Mean UTCI changes within 30~m of the edits across the 58 edited patches, colored by intervention type. Crosses indicate New York City patches, and the diagonal line indicates 1:1 agreement.
\textbf{(c)} Directional agreement over edited pixels and within the 0--10~m distance band for pixel-hours with an absolute simulated UTCI change greater than 0.1~$^\circ$C. Incorrect warming denotes an emulated warming greater than 0.1~$^\circ$C where SOLWEIG-GPU simulates cooling greater than 0.1~$^\circ$C in magnitude. Spurious changes were evaluated separately at distances of 10--100~m, among pixel-hours with an absolute simulated UTCI change of at most 0.05~$^\circ$C. Detailed directional agreement metrics are reported in Supplementary Table~\ref{tab:intervention_direction}.
\textbf{(d)} Spatial distributions of changes in UTCI and $T_{\mathrm{mrt}}$ simulated by SOLWEIG-GPU and predicted by SHADE-UTCI at 14:30 for tree addition in Phoenix, building addition in Denver, and building removal in Los Angeles. For each intervention type shown, the patch with the largest SOLWEIG-GPU thermal change at this hour was selected.}
\label{fig:intervention}
\end{figure}

Intervention response fidelity was evaluated using regression slopes of emulated against simulated thermal changes, correlation, MAE of thermal changes, and directional agreement. For tree addition, the daytime UTCI response at edited pixels had a slope of 1.04 (95\% CI: 1.03--1.05) and a correlation of 0.99, with mean changes of $-2.29$~$^\circ$C for SOLWEIG-GPU and $-2.55$~$^\circ$C for SHADE-UTCI. The corresponding slope and correlation for tree removal were both 1.00 (slope 95\% CI: 1.00--1.00). For building addition, the response within 0--10~m had a slope of 0.99 (0.99--1.00) and a correlation of 1.00 (Fig.~\ref{fig:intervention}a). Within 30~m of the edits, slopes ranged from 0.94 to 1.04 across the reported intervention types, except for building-height adjustment at 10--30~m, where the slope was 0.85 (0.64--0.98) and the mean simulated change was $-0.013$~$^\circ$C. At distances of 30--100~m, mean simulated changes had magnitudes of 0.015~$^\circ$C or less, with slopes of 0.85--1.00 and correlations of 0.89--0.99. Mean UTCI changes within 30~m of the edits showed close agreement across the 58 evaluated patches, including those in New York City (slope: 1.03; Spearman's $\rho$: 1.00; Fig.~\ref{fig:intervention}b).

Within 10~m of the edits, 99.6\% of pixel-hours with an absolute simulated UTCI change greater than 0.1~$^\circ$C had the same direction of change in SHADE-UTCI, while 0.2\% exhibited an opposite change exceeding 0.1~$^\circ$C in magnitude. At distances of 10--100~m, spurious changes occurred in 0.8\% of pixel-hours with an absolute simulated UTCI change of at most 0.05~$^\circ$C. Across intervention types, directional agreement over edited pixels and the 0--10~m distance band ranged from 95.3\% for building-height adjustment to 99.8\% for tree removal. Incorrect warming affected at most 0.24\% of pixel-hours (tree addition), and spurious changes at 10--100~m were most frequent around removed trees (1.6\%) (Fig.~\ref{fig:intervention}c; Supplementary Tables~\ref{tab:intervention_results} and \ref{tab:intervention_direction}).

The comparison models showed larger discrepancies in intervention responses. The standard U-Net predicted changes in the opposite direction for 8.9\% of affected pixel-hours within 10~m of added trees. The Swin-style U-Net overestimated cooling at added trees, predicting a mean UTCI change of $-3.18$~$^\circ$C compared with $-2.29$~$^\circ$C in SOLWEIG-GPU, and its response slopes for building-height adjustments were only 0.63--0.69. The re-implemented Briegel et al.\ U-Net showed limited responses beyond the immediate vicinity of the edits: at 10--30~m, its response slopes were 0.11--0.33, and 64--67\% of affected pixel-hours exhibited negligible responses. The per-pixel MLP with deterministic shadow input predicted changes of at most 0.05~$^\circ$C in magnitude for 65--90\% of affected pixel-hours around the edits, indicating limited sensitivity to changes in surrounding urban geometry. Within 10~m of all edits, the fraction of affected pixel-hours with changes in the opposite direction was 0.2\% for SHADE-UTCI, compared with 0.4--1.9\% for the other spatial models (Supplementary Tables~\ref{tab:intervention_results} and \ref{tab:intervention_direction}).

Across spatially held-out intervention locations in the eight development cities, slopes of mean UTCI changes over the edited patches ranged from 0.98 to 1.10 by city, with rank correlations of 0.97--1.00. In New York City, the slope was 1.11 across 11 edited patches (Supplementary Table~\ref{tab:intervention_results}). The spatial maps at 14:30 show that SHADE-UTCI reproduced both the magnitude and spatial distribution of SOLWEIG-GPU-simulated changes in UTCI and $T_{\mathrm{mrt}}$, including cooling beneath added tree crowns in Phoenix, shading from a new building in Denver, and warming of exposed ground following building removal in Los Angeles (Fig.~\ref{fig:intervention}d).

\subsection*{Computational acceleration and interactive urban design}

\begin{figure}[htbp]
\centering
\includegraphics[width=0.8\linewidth]{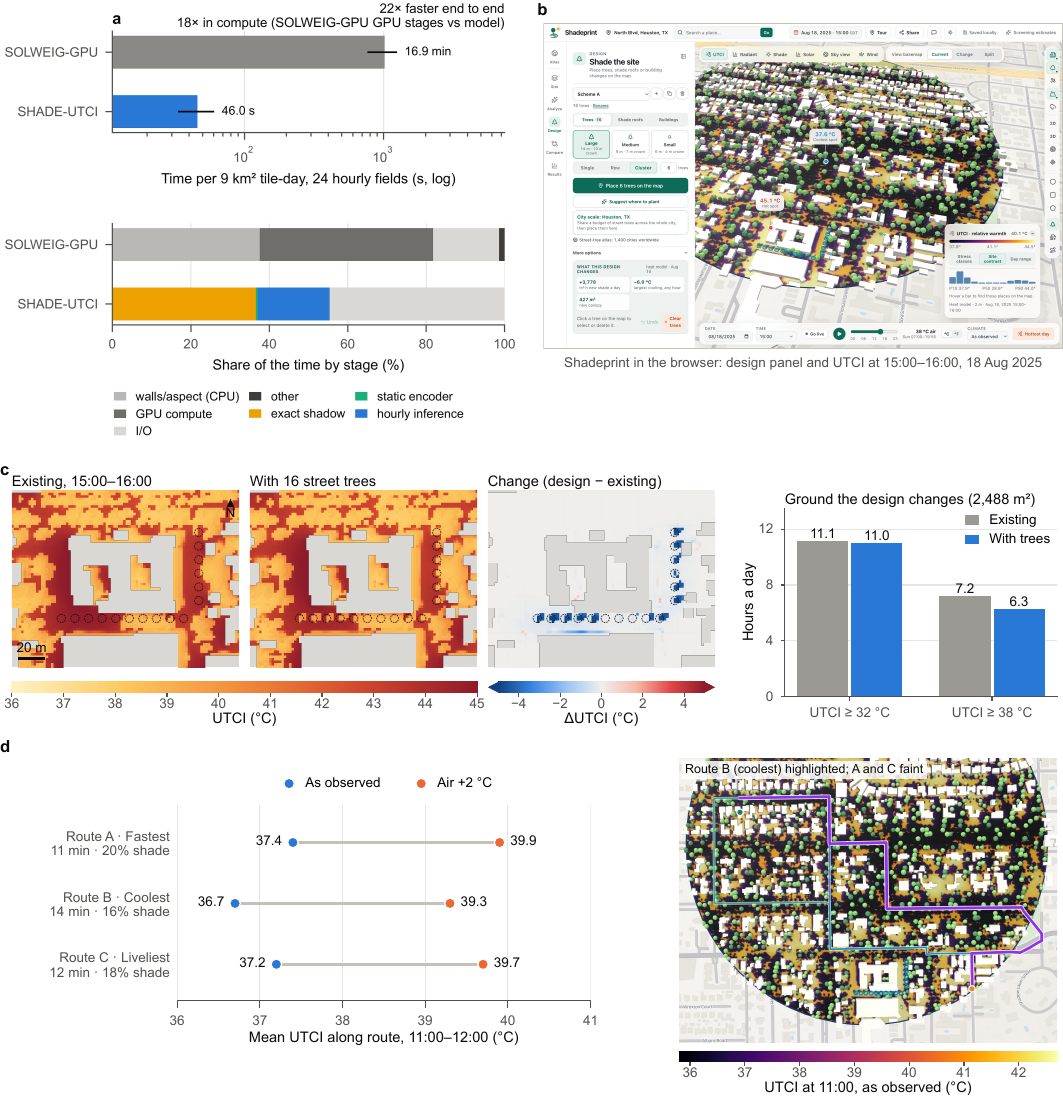}
\caption{\textbf{Computational performance and street-scale urban design evaluation with Shadeprint.}
\textbf{(a)} End-to-end runtime per tile-day (24 hourly fields over a $3,000\times3,000$-pixel core at 1-m resolution) for SOLWEIG-GPU and SHADE-UTCI on a single NVIDIA RTX 5880 Ada Generation GPU (top, logarithmic scale), and the proportion of runtime by computational stage (bottom). Bars indicate mean runtimes across the three timed intervention tiles, and whiskers indicate the range. SOLWEIG-GPU stages comprise CPU computation of wall heights and aspects, GPU computation of sky view factors, hourly radiation, and UTCI, input and output, and other operations. SHADE-UTCI runtimes are normalized by area and include deterministic shadow computation, input loading, and output storage.
\textbf{(b)} Shadeprint interface showing a design with 16 added street trees and predicted UTCI at 15:00--16:00.
\textbf{(c)} Predicted UTCI at 15:00--16:00 under existing conditions and after adding 16 street trees, and the resulting UTCI change (design minus existing conditions) at 2-m resolution. Dashed circles indicate tree crowns, and gray areas indicate buildings. Bars show the mean daily duration of strong or greater (UTCI $\geq 32$~$^\circ$C) and very strong or greater (UTCI $\geq 38$~$^\circ$C) heat stress across the affected area (2,488~m$^2$).
\textbf{(d)} Mean UTCI along three walking routes at 11:00--12:00 under baseline meteorological conditions and with air temperature increased by 2~$^\circ$C while holding other meteorological inputs constant. The map shows the spatial distribution of UTCI under baseline conditions, with the route with the lowest mean UTCI (B) highlighted. Panels (b)--(d) show a case study in Boulevard Oaks, Houston, Texas, covering 0.50~km$^2$ on 18 August 2025. All times are local daylight time. Browser predictions were generated on an Apple M5 Pro laptop using Google Chrome and WebGPU. On the ONNX export test input evaluated on the CPU, storing model weights in 16-bit precision resulted in a maximum absolute UTCI difference of 0.021~$^\circ$C and a mean absolute difference of 0.0025~$^\circ$C relative to the 32-bit ONNX export.}
\label{fig:shadeprint}
\end{figure}

End-to-end runtime was evaluated for matched 24-hour simulations of three of the nine intervention tiles (Boston, Phoenix, and Seattle) on a single NVIDIA RTX 5880 Ada Generation GPU, with one SOLWEIG-GPU run and three SHADE-UTCI runs per tile. SOLWEIG-GPU required a mean of 16.9~min per buffered $3,400\times3,400$-pixel tile-day (range: 12.9--20.6~min). The computational domain included a 200-pixel buffer on each side to account for surrounding urban geometry, with outputs retained only over the central $3,000\times3,000$-pixel core. GPU computation of sky view factors, hourly radiation, and UTCI accounted for 7.5~min (44\%), CPU computation of wall heights and aspects for 6.4~min (38\%), and reading of meteorological forcing and writing of outputs for 2.9~min (17\%). The area-normalized runtime of SHADE-UTCI for generating the same nine output fields over the $3,000\times3,000$-pixel tile core was 46.0~s (range: 33.7--59.9~s), including deterministic shadow computation, input loading, and output storage, corresponding to an estimated 22-fold acceleration (Fig.~\ref{fig:shadeprint}a; Supplementary Table~\ref{tab:runtime}). Excluding the CPU computation of wall heights and aspects in SOLWEIG-GPU, which must be repeated when building geometry changes, the estimated acceleration was 14-fold. The GPU computation of SOLWEIG-GPU took approximately 18 times as long as the computational stages of SHADE-UTCI excluding input and output. Within SHADE-UTCI, deterministic shadow computation required 16.8~s per tile-day and hourly inference required 8.4~s, whereas static encoding, performed once per location and reused across all 24 hours, required 0.24~s. The remaining 20.5~s (45\%) was spent on input loading and output storage.

We implemented SHADE-UTCI in Shadeprint, a browser-based application that integrates globally available urban morphology and meteorological data for interactive evaluation of street-scale thermal conditions and urban design scenarios (Fig.~\ref{fig:shadeprint}b; Supplementary Table~\ref{tab:shadeprint_config}). Shadeprint generates hourly $T_{\mathrm{mrt}}$ and UTCI fields, maps heat stress duration, and compares existing and modified urban configurations. Users can modify trees, buildings, and shading structures, compare pedestrian routes based on modeled thermal exposure, and assess thermal sensitivity to air temperature increases of 1.5, 2, or 3~$^\circ$C. Model inference runs locally on the user's device. For a study area of 0.50~km$^2$ within a $512\times512$-pixel prediction patch at 2-m resolution, supported by an $896\times896$-pixel morphology context, inference required approximately 0.34~s for one hourly prediction and 8.2~s for all 24 hours (9.5~s including weather data retrieval). These times were measured on a laptop with an Apple M5 Pro processor using Google Chrome and WebGPU.

A case study in Boulevard Oaks, Houston, Texas, evaluated the addition of 16 street trees (9~m tall with 7-m crowns, adding 427~m$^2$ of canopy) along Bissonnet Street and Institute Lane on 18 August 2025, the hottest day of 2025 at the site. During the hottest hour (14:00--15:00 local time), the added trees reduced modeled UTCI by at least 0.5~$^\circ$C over 324~m$^2$, with a mean reduction of 2.5~$^\circ$C within this area. At 15:00--16:00, the corresponding values were 688~m$^2$ and 3.4~$^\circ$C. The maximum UTCI reduction across all hours was 6.0~$^\circ$C, while the mean UTCI across the entire study area changed by approximately 0.01~$^\circ$C. Across the 2,488~m$^2$ where the absolute UTCI change reached at least 0.5~$^\circ$C at any hour, the mean duration of very strong or greater heat stress (UTCI $\geq 38$~$^\circ$C) decreased from 7.2 to 6.3~h (Fig.~\ref{fig:shadeprint}c). This contrast illustrates how area-wide thermal averages can obscure localized benefits at the spatial scale of urban design interventions. In the route comparison at 11:00--12:00, the route with the lowest mean UTCI was 0.7~$^\circ$C cooler than the fastest route and required an additional 3~min of walking. Increasing air temperature by 2~$^\circ$C while holding other meteorological inputs constant increased mean UTCI along the routes by 2.5--2.6~$^\circ$C (Fig.~\ref{fig:shadeprint}d).

For the Houston case study, SHADE-UTCI under the browser deployment configuration reproduced SOLWEIG-GPU simulations using identical input rasters and meteorological forcing, with a UTCI MAE of 0.20~$^\circ$C across open-ground pixel-hours (daytime MAE: 0.31~$^\circ$C; $r=0.996$). Among pixel-hours where either model predicted an absolute UTCI change of at least 0.5~$^\circ$C, the MAE of intervention-induced changes was 0.56~$^\circ$C (response slope: 0.86; $r=0.91$). Maximum UTCI reductions were 6.0~$^\circ$C for Shadeprint and 6.1~$^\circ$C for SOLWEIG-GPU (Supplementary Table~\ref{tab:shadeprint_config}).

\section*{Discussion}

SHADE-UTCI combines deterministic shadow computation with learned radiative and thermal processes to enable fine-scale urban heat stress modeling. The emulator reproduced SOLWEIG-GPU simulations with a city-averaged UTCI MAE of 0.047~$^\circ$C across eight development cities and an MAE of 0.181~$^\circ$C in New York City. Its central methodological contribution is the separation of ground shading from the more computationally demanding processes of radiative exchange and surface heating. Adding deterministic shadow history to the HSA dual-decoder architecture reduced UTCI RMSE by 48\%, with the largest improvements at low solar elevations. Increasing network capacity alone produced substantially smaller improvements, as illustrated by the Swin-style U-Net. The relatively large errors of the per-pixel MLP with shadow further demonstrate the importance of spatial context in thermal reconstruction. Full multi-task supervision reduced city-averaged UTCI MAE by 29\% without changing the network architecture, with the largest improvements at night and around midday. These findings highlight the importance of identifying and explicitly resolving physical processes that are difficult for neural networks to reconstruct. In urban thermal modeling, deterministic shading provides a computationally efficient representation of the spatial discontinuities in solar exposure introduced by buildings and vegetation.

The cross-city and observational evaluations reveal different sources of model uncertainty. In New York City, emulation errors were larger during daytime, particularly in the morning, with a systematic cold bias relative to SOLWEIG-GPU. The dense and high-rise urban morphology of New York City may contribute to these larger errors, consistent with the increasing errors observed at greater building cover and height across the development cities (Fig.~\ref{fig:generalization}c). The present evaluation does not isolate the effects of cross-city transfer from those of differences in urban morphology. Against field observations in Phoenix and Dortmund, substituting SHADE-UTCI for SOLWEIG-GPU changed MAE by less than 0.3~$^\circ$C, substantially smaller than the observational errors of either model. Recalculating UTCI with observed meteorological conditions reduced observational UTCI MAE by approximately half at both sites (from 2.44 to 1.09~$^\circ$C in Phoenix and from 4.01 to 2.11~$^\circ$C in Dortmund for SOLWEIG-GPU). The use of uniform radiative and thermal properties for walls and ground surfaces across all simulation domains may also contribute to discrepancies between SOLWEIG-GPU and field observations. These findings indicate that improvements in the underlying physical simulations, urban morphology data, and meteorological inputs remain important for reducing uncertainty in fine-scale thermal estimates.

The use of thermal emulators in urban planning introduces an additional requirement: predictions must remain reliable when urban geometry changes. Models that accurately reconstruct existing thermal fields may still misrepresent the magnitude, direction, or spatial extent of intervention-induced changes. 
The Swin-style U-Net illustrates this distinction: despite a pooled UTCI $R^2$ of 0.9985, it overestimated cooling at added trees by 39\% and reproduced only 63--69\% of the simulated response to building-height adjustments. SHADE-UTCI reproduced the direction of simulated UTCI changes for 99.6\% of affected pixel-hours within 10~m of the edits. By explicitly evaluating responses to modified building and canopy configurations, our framework connects emulator validation to the intended application of urban design. Intervention response fidelity should therefore be considered alongside conventional prediction metrics when developing environmental emulators for planning applications.

The spatial and temporal resolution of SHADE-UTCI enables urban design evaluation at the scale of individual trees, buildings, and street segments. Its estimated 22-fold acceleration over SOLWEIG-GPU supports interactive evaluation of design alternatives through Shadeprint. In the Houston case study, adding 16 street trees reduced the modeled mean duration of very strong or greater heat stress from 7.2 to 6.3~h within the affected area, while the mean UTCI across the entire study area changed by approximately 0.01~$^\circ$C. This contrast illustrates how spatially aggregated indicators can obscure localized thermal benefits. By integrating globally available urban morphology and meteorological data with browser-based inference, Shadeprint makes fine-scale thermal modeling more accessible for urban planning and design. Alternative tree locations, building configurations, and pedestrian routes can be evaluated iteratively, allowing thermal considerations to inform spatial decisions throughout the design process.

Several limitations define the scope of these findings. Training covered three warm-season dates per city under fixed leaf-on conditions, and generalization to other seasons, climates, and urban morphologies requires further evaluation. Benchmark models were trained with a single random seed and common optimization settings, and several comparison models reached the maximum training budget. Deterministic shadow computation is limited to ground shading within the available spatial context, while wall shading remains learned. SHADE-UTCI inherits the physical assumptions and uncertainties of SOLWEIG-GPU, as well as uncertainties in urban morphology data and meteorological forcing. Field validation was limited to Phoenix and Dortmund, with differences between measurement and model receptor heights in Dortmund. The intervention experiments covered one tile and one date per city and captured changes in radiative exposure under prescribed meteorological forcing. Geometry-induced changes in local airflow, air temperature, and vegetation transpiration are not explicitly represented. Shadeprint introduces additional uncertainty through alternative input data, a 2-m prediction grid, and simplified representations of shading structures; its deployment configuration was evaluated at one site on one day.Future research should extend the framework to additional seasons and climates, improve the representation of wall shading, incorporate spatially varying surface properties, and expand observational and intervention-based validation across diverse urban environments. Computer vision-based mapping of urban surface materials could support the parameterization of spatially varying albedo and other material properties in future thermal simulations.

\section*{Methods}

\subsection*{SOLWEIG-informed urban thermal simulation dataset}

\subsubsection*{Urban morphology data}

We collected building, vegetation, and terrain elevation data for nine US cities: Boston, Chicago, Denver, Houston, Los Angeles, Miami, New York City, Phoenix, and Seattle. Their locations and climate zones are shown in Supplementary Fig.~\ref{fig:study_areas}. Building heights were obtained from GlobalBuildingAtlas, which provides building height estimates at 3-m resolution derived primarily from PlanetScope imagery acquired in 2019, supplemented by imagery from 2018 \cite{zhu2025globalbuildingatlas}. Tree canopy heights were obtained from the High Resolution Canopy Height Maps developed by Meta and the World Resources Institute (WRI) at approximately 1-m resolution \cite{tolan2024very}. The underlying satellite imagery spans 2009--2020, with approximately 80\% acquired during 2018--2020. Terrain elevation was obtained from the US Geological Survey (USGS) 3D Elevation Program (3DEP) 1/3-arc-second digital elevation model (DEM), with a ground spacing of approximately 10~m \cite{us20193d}. Dataset characteristics and temporal coverage are summarized in Supplementary Table~\ref{tab:urban_morphology_sources}.

The three morphology inputs comprised building height above ground, tree canopy height above ground, and terrain elevation. Building height was calculated as the nonnegative difference between the building digital surface model (DSM) and DEM within their common valid domain. Tree canopy heights were represented relative to local ground elevation. For each city, the morphology rasters were aligned to a common projected grid at 1-m resolution with consistent spatial dimensions and affine transformations. These rasters provided the urban geometry for SOLWEIG-GPU simulations and SHADE-UTCI development.

\subsubsection*{Meteorological data}

Meteorological data were obtained from the ERA5-Land hourly reanalysis dataset through Google Earth Engine (GEE) \cite{munoz2021era5}. ERA5-Land provides hourly meteorological fields at a spatial resolution of approximately 0.1$^\circ$ ($\sim$11~km at the equator). We extracted 2-m air temperature, 2-m dew-point temperature, surface pressure, 10-m horizontal wind components, and downward surface solar radiation. Air temperature, dew-point temperature, pressure, and wind components were averaged between consecutive hourly endpoints to represent conditions at the midpoint of each hourly interval (HH:30). Relative humidity was calculated from air temperature and dew-point temperature using the Magnus formula. Wind speed and direction were derived from the averaged horizontal wind components.

Hourly surface solar radiation energy was obtained from the GEE band
\texttt{surface\_\allowbreak solar\_\allowbreak radiation\_\allowbreak
downwards\_\allowbreak hourly}. For each hourly interval, the radiation energy associated with the interval-end timestamp was divided by 3,600~s to obtain global horizontal irradiance (GHI; W\,m$^{-2}$). GHI was decomposed into diffuse horizontal irradiance (DHI) and direct normal irradiance (DNI) using the Erbs model \cite{erbs1982estimation}, with solar geometry evaluated at the interval midpoint. At solar elevations of 3$^\circ$ or less, DNI was set to zero and DHI was set equal to GHI. City-specific fixed UTC offsets were used to express all intervals in local standard time, excluding daylight saving time. Invalid land cells in the ERA5-Land data, including masked coastal cells exported as numerical zeros, were filled using the nearest valid land cells before bilinear interpolation to the urban simulation grids.

\subsubsection*{SOLWEIG-GPU simulations and thermal outputs}

Urban thermal environments were simulated using a modified GPU-accelerated implementation of SOLWEIG (SOLWEIG-GPU) \cite{lindberg2008solweig,li2021gpu}. SOLWEIG estimates $T_{\mathrm{mrt}}$ by modeling shortwave and longwave radiation exchanges among urban surfaces, vegetation, the sky, and a pedestrian receptor. Building and canopy geometry, terrain elevation, solar position, and meteorological data were used to calculate shading, sky view factors, surface temperatures, and radiative fluxes (Supplementary Fig.~\ref{fig:solweig_workflow}).

Simulations were performed at a pedestrian receptor height of 1.1~m using consistent radiative and surface parameters across all cities. Building wall and ground albedos were set to 0.20 and 0.15, respectively, with corresponding emissivities of 0.90 and 0.95. Vegetation was represented using a leaf-on shortwave transmissivity of 0.03 and a trunk height of 25\% of canopy height. Ground and wall thermal properties were held constant across all simulation domains. The complete model configuration is provided in Supplementary Table~\ref{tab:solweig_parameters}.

Each city was divided into spatial tiles with a $3,000\times3,000$-pixel central region and a 200-pixel computational buffer on each side. Simulations covered three selected warm-season dates in 2020 for each city, with hourly calculations from 00:30 to 23:30 local standard time. Surface temperature states were initialized at the beginning of each simulation day and updated sequentially. Outputs were retained from the central regions of the simulation tiles.

Nine variables were retained for emulator development: UTCI, $T_{\mathrm{mrt}}$, downward and upward shortwave radiation ($K_{\downarrow}$ and $K_{\uparrow}$), downward and upward longwave radiation ($L_{\downarrow}$ and $L_{\uparrow}$), ground surface temperature ($T_g$), transmission-weighted solar visibility, and total absorbed radiant flux density ($S_{\mathrm{str}}$). The variable $T_g$ represents absolute modeled ground surface temperature. Solar visibility can take intermediate values under partially transmitting vegetation. UTCI was calculated from $T_{\mathrm{mrt}}$, air temperature, relative humidity, and background 10-m wind speed using the UTCI polynomial approximation. These hourly fields provided the reference data for SHADE-UTCI development and evaluation. Examples of simulated UTCI fields at 14:30 local standard time are shown in Supplementary Fig.~\ref{fig:solweig_utci_examples}.

\subsection*{Multi-city dataset construction and spatial partitioning}

The retained $3,000\times3,000$-pixel SOLWEIG simulation cores were divided into $512\times512$-pixel prediction patches using a nominal stride of 512 pixels. Where a core dimension was not divisible by 512, an additional patch aligned with the core boundary was extracted, allowing overlap with the preceding patch within the same core. Each prediction patch was paired with an $896\times896$-pixel morphology context, providing a 192-pixel margin on each side. Context rasters were assembled from georeferenced morphology patches, and locations without complete valid context were excluded. Each retained spatial location contributed 72 patch-hours across three dates and 24 hours per date.

Eight cities were used for model development, and New York City was reserved for independent evaluation. Within each development city, spatial locations were grouped into $6,000\times6,000$-pixel blocks, which were deterministically assigned to training, validation, and internal test partitions, targeting approximately 80\%, 10\%, and 10\% of eligible locations, respectively. Each block was assigned to a single partition, and all dates and hours from the same spatial location remained in that partition. The complete $896\times896$-pixel context of each location was required to fall within its assigned block, preventing spatial overlap of input contexts across partitions. Record counts by city and partition are provided in Supplementary Table~\ref{tab:multicity_dataset}.

Benchmark samples were selected at the patch-day level, retaining all 24 hours for each selected location and date. Up to 1,000 training and 63 validation patch-days were selected per development city. Cities with fewer eligible patch-days contributed all available records. Samples were distributed across dates and selected within each date using a deterministic hash ordering with a fixed random seed (2026). The resulting benchmark comprised 6,869 training patch-days (164,856 patch-hours) and 489 validation patch-days (11,736 patch-hours). The complete spatially held-out test partition contained 4,062 patch-days (97,488 patch-hours). The independent New York City test set contained 5,751 patch-days (138,024 patch-hours) from 1,917 spatial locations. All nine benchmark models used the same training, validation, and internal test partitions (Supplementary Table~\ref{tab:benchmark_subset}).

Data quality checks included source-grid alignment, file availability, valid UTCI coverage, morphology context completeness, and temporal metadata. During patch extraction, patches were retained if at least 5\% of pixels contained finite, non-NoData UTCI values in the first hourly band. Preliminary spatial screening excluded patches in which at least 90\% of pixels had building surface elevation (\texttt{Building\_DSM}) values at or below 1~m or were invalid. The retained \texttt{Building\_DSM} tile identifiers were used to synchronize input and output files. Final inclusion required complete valid morphology context and metadata for all 72 patch-hours. Training losses and evaluation metrics excluded invalid target pixels and pixels masked by the SOLWEIG output threshold for buildings with above-ground heights exceeding 2~m. Building geometry was retained as model input.

\subsection*{SHADE-UTCI model architecture}

SHADE-UTCI combines deterministic ground shading with learned radiative exchange and surface temperature dynamics. The architecture consists of three components: a static encoder that processes urban geometry, an hourly branch conditioned on exact shadow maps, meteorological forcing, and solar geometry, and a single decoder with a multi-task output head (Supplementary Fig.~\ref{fig:shade_architecture}). Each prediction covers a $512\times512$-pixel region, supported by an $896\times896$-pixel context of building height, canopy height, and terrain elevation. The model contains 20.59 million parameters (Supplementary Table~\ref{tab:shade_architecture}).

\textbf{Static encoder.} Normalized building height, canopy height, terrain elevation, and a validity mask are processed by a residual U-Net encoder with five scales. The encoder has a base width of 24 channels, doubled at each of four downsampling steps, followed by dilated residual blocks with dilation rates of 1, 2, 4, and 8 at the coarsest scale. The static encoder receives no meteorological or solar information. Its features are computed once per location and reused across all hourly predictions during inference.

\textbf{Exact shadow and shadow history.} For each hour $h$, ground shading is computed using a batched implementation of the SOLWEIG wall-height shadow algorithm (\texttt{shadowingfunction\_wallheight\_23}). Shading is calculated for ground receptors within the central prediction region using the full 896-pixel context as potential occluders. Buildings are opaque, and vegetation is represented using the same leaf-on transmissivity (0.03) and trunk-height ratio (0.25) as in the SOLWEIG simulations. Tests using synthetic geometry produced pixel-level agreement with the original function. Shadow maps are computed for the current hour and the three preceding hours ($h$ to $h-3$) using the corresponding solar positions. Hours preceding the start of the simulation day are treated as nighttime. Shadow history is represented by eight channels: four hourly shadow maps, a lag-weighted shadow map based on the weights of the SOLWEIG surface temperature delay scheme, the change in shadow between $h-1$ and $h$, and day/night indicators for $h$ and $h-1$. Shadow computation contains no learnable parameters and is included in all reported inference times. For training, shadow maps were precomputed and stored losslessly. Stored and on-the-fly shadow maps are bit-identical.

\textbf{Hourly conditioning and fusion.} The eight shadow channels are processed by a shadow pyramid that generates features at five spatial scales. At each scale, static features cropped to the central prediction region are concatenated with shadow features, fused using a $1\times1$ convolution and a residual block, and conditioned through feature-wise linear modulation (FiLM). FiLM parameters combine scalar and spatial meteorological terms. The scalar term is derived from 25 scalar features representing time of day, day of year, solar elevation and azimuth, geographic coordinates, mean elevation, fixed UTC offset, metric grid-transformation coefficients, pixel size, and solar elevation and azimuth for hours $h-1$ to $h-3$. The spatial term is derived from smoothed meteorological fields within the prediction region. The final FiLM layers are initialized to zero.

\textbf{Height-aware solar attention.} Two HSA layers with four attention heads each operate at both 1/8 and 1/16 resolution, using cached static features and a separate geometry encoding at 1/8 resolution. Each query attends to reference locations along the solar azimuth at five fixed distances (8, 24, 64, 128, and 192~m) and three adaptive distances derived from a context-level height scale and solar elevation (height fractions of 0.25, 0.5, and 1.0). Reference locations are adjusted using learned offsets along and perpendicular to the solar direction, with a maximum distance of 384~m and a maximum lateral offset of 4~m. Terrain-adjusted object heights, receptor elevations at 1.1~m above ground, and ray clearances along the solar direction contribute to the attention bias. True-east and true-north offsets in meters are mapped to raster coordinates using the local grid transformation. Reference locations outside valid geometry are masked, and a local token maintains a valid attention operation when no external reference is available. The attention layers estimate coarse-scale solar visibility and apply feature updates gated by daylight conditions. Exact shadow provides explicit ground-shading information, while HSA represents directional geometric context at coarser scales. The contribution of HSA is evaluated using a matched variant without HSA (Supplementary Table~\ref{tab:matched_ablations}, Panel A).

\textbf{Decoder and output head.} A single decoder upsamples the fused features through four stages to the $512\times512$-pixel prediction grid. A full-resolution refinement block receives the decoder output and the eight shadow channels and applies a residual update. Its output layer is initialized to zero. A $1\times1$ convolution generates the output fields, with UTCI calculated from predicted $T_{\mathrm{mrt}}$ and meteorological inputs. Architecture variants include a dual-decoder model with learned background and solar-directional branches and a corresponding model with exact shadow added to its skip connections. Model configurations are provided in Supplementary Table~\ref{tab:model_definitions}.

\subsection*{Physics-guided thermal prediction and optimization}

SHADE-UTCI predicts $T_{\mathrm{mrt}}$ from urban morphology, meteorological forcing, exact shadow history, and solar geometry. The predicted $T_{\mathrm{mrt}}$ is combined with air temperature ($T_a$), relative humidity ($RH$), and 10-m wind speed ($V_{10}$) through a deterministic UTCI calculation layer:

\begin{equation}
\widehat{\mathrm{UTCI}} =
f_{\mathrm{UTCI}}
\left(T_a,\widehat{T}_{\mathrm{mrt}},RH,V_{10}\right),
\label{eq:utci_prediction}
\end{equation}

where $f_{\mathrm{UTCI}}$ denotes the UTCI polynomial approximation used in SOLWEIG. The calculation is implemented in single-precision floating point, with wind speed bounded between 0.5 and 17~m\,s$^{-1}$.

The multi-task prediction head also estimates the four shortwave and longwave radiation components, ground surface temperature, solar visibility, and absorbed radiant flux density. Primary supervision uses variable-specific validity masks and Smooth L1 losses ($\beta=0.5$), normalized using training-set statistics. The primary loss is calculated as the weighted mean of the losses across supervised variables. An additional loss increases the supervision weight of the direct $T_{\mathrm{mrt}}$ prediction. A separate direct UTCI prediction is supervised as an auxiliary output, while the final UTCI output is calculated using Eq.~\ref{eq:utci_prediction}.

An auxiliary radiation reconstruction network estimates positive absorbed radiant flux density from the four predicted radiation components and solar visibility, with gradients detached from these inputs. Its log-space output is supervised using absorbed radiation derived from reference $T_{\mathrm{mrt}}$ through the Stefan--Boltzmann relation, with a Smooth L1 loss ($\beta=0.1$). This branch is optimized independently of the primary thermal predictions. A separate penalty discourages negative values in the four predicted shortwave and longwave radiation components.

HSA visibility logits are supervised at 1/8 and 1/16 resolution using binary cross-entropy with logits and average-pooled, transmission-weighted visibility targets. Supervision is restricted to daylight cells with valid pooled target and geometry support. The visibility losses are averaged across the two scales. All loss weighting coefficients are provided in Supplementary Table~\ref{tab:shade_loss}. Comparisons between models with and without exact shadow focus on thermal prediction accuracy, with solar visibility evaluated as an auxiliary output.

\subsection*{Model training and evaluation}

\textbf{Model training.} SHADE-UTCI and eight comparison architectures were trained from random initialization using the same 164,856 training patch-hours and 11,736 validation patch-hours. Input and target normalization statistics were estimated from the benchmark training partition using deterministic stratified sampling by city, date, and hour. Two records were selected per stratum, yielding 1,152 patch-hours. Up to 20,000 valid pixels were sampled per raster, with static morphology data counted once per location. The same normalization statistics were used across all architectures.

Training used the AdamW optimizer with a learning rate of $2\times10^{-4}$, weight decay of $10^{-4}$, and a cosine learning rate schedule over a maximum of 100 epochs. All models were trained on a single NVIDIA RTX 5880 Ada Generation GPU with a micro-batch size of 8 and eight gradient accumulation steps, yielding an effective batch size of 64. Each epoch included all 164,856 training patch-hours in a seeded order. Early stopping was applied after 10 consecutive epochs without improvement in the validation thermal score (Supplementary Tables~\ref{tab:training_config} and \ref{tab:training_runs}). Checkpoints were selected using a thermal validation score combining global RMSE (weight: 0.50), patch-macro MAE (0.25), and source-tile-macro MAE (0.25) for UTCI and $T_{\mathrm{mrt}}$. The score for each variable was normalized by its training-set standard deviation, and the two scores were averaged. Checkpoint selection used the complete benchmark validation partition.

The selected SHADE-UTCI checkpoint was used for the eight-city held-out test, independent New York City evaluation, field observations in Phoenix and Dortmund, and urban morphology intervention experiments. The same model weights were exported for Shadeprint. Browser deployment accuracy was evaluated separately to account for export precision and differences in input data and spatial resolution (Methods, \textit{Shadeprint web application}).

\textbf{Comparison models.} The nine-architecture benchmark evaluated the contributions of deterministic shadow information, spatial context, and the hybrid architecture (Supplementary Table~\ref{tab:model_definitions}). All models used the same prediction grid, training and validation samples, normalization statistics, and optimization budget. Models with spatial encoders received the same $896\times896$-pixel morphology context, while the per-pixel MLP received only pointwise inputs. GSM-UTCI \cite{yi2025planning} was not included in the benchmark because its prediction targets are monthly mean diurnal UTCI profiles, which differ from the date-specific hourly thermal fields evaluated in this study.

\begin{itemize}
\item \textit{Generic architectures without exact shadow:} a standard U-Net (7.77 million parameters) and a Swin-style U-Net transformer, which predict UTCI and $T_{\mathrm{mrt}}$ directly using spatial inputs and scalar features broadcast as constant channels; and a reimplementation of the $T_{\mathrm{mrt}}$ U-Net proposed by Briegel et al.\ \cite{briegel2023modelling} (3.29 million parameters, base width of 64 channels), which calculates UTCI from predicted $T_{\mathrm{mrt}}$ using the fixed polynomial. The reimplementation used building height, canopy height, terrain elevation, a validity mask, wall height, and wall orientation within the common spatial context.

\item \textit{Shadow-informed baselines:} a standard U-Net with the eight deterministic shadow-history channels appended to its inputs, and a per-pixel MLP with three hidden layers of 256 units each. The MLP receives local spatial and meteorological inputs, shadow history, and scalar features without neighboring spatial context.

\item \textit{Architecture variants:} an HSA model with a single decoder (18.59 million parameters), a model with interacting background and solar-directional decoders (20.35 million parameters), and a corresponding dual-decoder model with deterministic shadow history added to its skip connections (21.67 million parameters). Comparing the single- and dual-decoder models evaluates the decoder design, and the two dual-decoder models evaluate the contribution of explicit shadow information within the same underlying architecture.
\end{itemize}

Additional matched controls evaluate solar-geometry conditioning without HSA and, using the SHADE-UTCI network with identical initial weights, direct UTCI regression, $T_{\mathrm{mrt}}$ prediction followed by the fixed UTCI polynomial, and full multi-task supervision. The latter controls differ only in their output pathway and loss terms, and their selected epochs are reported with the results (Supplementary Table~\ref{tab:matched_ablations}).

\textbf{Evaluation.} Prediction accuracy was evaluated using bias, MAE, RMSE, and the coefficient of determination ($R^2$). Metrics averaged across cities with equal weight were used as the primary performance summary, with pooled-pixel metrics reported separately. Within-patch spatial reconstruction was evaluated using spatial anomaly $R^2$, calculated after subtracting the valid-pixel mean separately from each predicted and reference patch. Performance was stratified by city, hour, solar elevation, shading condition, tree cover, and urban morphology characteristics.

City-specific 95\% CIs were estimated from 2,000 bootstrap resamples of source tiles within each city. Paired differences between architectures were estimated using 2,000 city-stratified bootstrap resamples of source tiles, with identical resampled tiles across models. Errors near shadow boundaries were evaluated by stratifying daytime pixels according to their distance to the nearest edge of the SOLWEIG shadow mask, separately for sunlit and shaded pixels. All architectures were trained once using random seed 2026. New York City was excluded from training, normalization, validation, and model selection.

\subsection*{Independent observational validation}

\textbf{Validation design.} Independent field measurements from Phoenix, Arizona, and Dortmund, Germany, were used to evaluate SOLWEIG-GPU and SHADE-UTCI at the same valid observation locations and times. For each thermal variable, we calculated bias, MAE, RMSE, and the paired difference in MAE ($\Delta\mathrm{MAE}=\mathrm{MAE}_{\mathrm{SHADE}}-\mathrm{MAE}_{\mathrm{SOLWEIG}}$). The 95\% CIs were estimated from 5,000 paired bootstrap resamples of clusters, defined as six neighborhood--surface groups in Phoenix (sidewalk or street in each of three neighborhoods) and 21 stations in Dortmund. SHADE-UTCI predictions were also compared with SOLWEIG-GPU at the observation locations and times to quantify emulation errors independently of observational errors.

\textbf{Phoenix COPE.} Field observations were obtained from version 2 of the Phoenix Cool Pavement Evaluation (COPE) dataset. Measurements were collected in Garfield (18 August 2020), Maryvale (5 September 2020), and Westcliff (20 September 2020). Of the 648 available observations, 590 contained complete core meteorological and thermal variables. Conventional-asphalt observations were used for the primary validation (289 eligible records), and cool-pavement observations were used for a separate sensitivity analysis (241 eligible records). The matching protocol is detailed in Supplementary Table~\ref{tab:cope_validation}. Reference $T_{\mathrm{mrt}}$ was derived from six-directional shortwave and longwave radiation measurements collected using the MaRTy mobile biometeorological platform. Phoenix was one of the eight development cities, but none of the COPE measurement dates was included in the training dataset.

Observation timestamps were converted to Phoenix local standard time (UTC$-7$). Model outputs at HH:30 were linearly interpolated to observation times using adjacent valid hourly fields. Model values were extracted as the median of valid raster cells within a square window centered on the cell containing the observation location, with a nominal half-width of 3~m. Single-cell extraction was evaluated as a sensitivity analysis. Observed wind speed at 1.7~m was adjusted to 10~m using a neutral logarithmic wind profile with a roughness length ($z_0$) of 0.1~m. Primary comparisons used the dataset-provided detrended air temperature and $T_{\mathrm{mrt}}$. Observation-derived UTCI was calculated from these variables, measured relative humidity, and height-adjusted wind speed using the same UTCI polynomial. Meteorological forcing sensitivity was evaluated by recalculating UTCI using model-predicted $T_{\mathrm{mrt}}$ and observed air temperature, relative humidity, and height-adjusted wind speed.

\textbf{Dortmund.} Field observations were obtained from the Dortmund biometeorological station network between 30 June and 2 July 2025, covering 25 candidate stations. SOLWEIG-GPU and SHADE-UTCI were run on a 1-m projected grid using GlobalBuildingAtlas building heights, Meta--WRI canopy heights, and FABDEM bare-earth elevation \cite{hawker202230}. Hourly ERA5-Land meteorological forcing was processed following the same procedure as for the US simulations. Observation timestamps were converted from UTC to Central European standard time (UTC+1), consistent with the fixed time reference used for model simulations.

Observations at the native sampling interval were screened using source quality-control flags and physical-range checks. UTCI was recalculated at the native sampling interval from valid meteorological and $T_{\mathrm{mrt}}$ observations. Station observations were aggregated into hourly intervals centered at HH:30, requiring at least nine valid native records per hour. Station $T_{\mathrm{mrt}}$ was derived from globe temperature measurements. A sensitivity analysis recalculated $T_{\mathrm{mrt}}$ using the 125-mm globe diameter specified in the station documentation in place of the 150-mm diameter assumed in the source software. Instruments were mounted approximately 3.15--3.5~m above ground, compared with the model receptor height of 1.1~m. Observed wind speeds were adjusted from the documented sensor heights to the 10-m UTCI reference height using a neutral logarithmic wind profile with $z_0=0.1$~m. Site characteristics, matched sample counts, observation-derived UTCI, and paired model errors are reported in Supplementary Tables~\ref{tab:dortmund_validation} and \ref{tab:field_sites}. Spatial extraction and sensitivity analyses using single-cell extraction and observed meteorological forcing followed the same procedures as in Phoenix.

\subsection*{Computational benchmarking and urban morphology scenario evaluation}

\textbf{Computational benchmarking.} The computational cost of generating the SOLWEIG-GPU dataset was estimated from the number of simulation tiles and the measured processing time per tile-day. Across the nine cities, 1,227 spatial tiles were simulated for three dates, yielding 3,681 tile-day simulations, each covering 24 hourly conditions. Each tile comprised a $3,000\times3,000$-pixel core with a 200-pixel buffer on each side, yielding a maximum computational domain of $3,400\times3,400$ pixels. Simulation outputs were retained from the central core. Using the mean stage-specific runtimes from the benchmark described below (Supplementary Table~\ref{tab:runtime}), 7.5~min of GPU computation and 16.9~min of end-to-end processing per tile-day, the complete dataset required an estimated 459 GPU-hours of computation and 1,039 hours of end-to-end processing on a single NVIDIA RTX 5880 Ada Generation GPU. City-specific computational requirements are summarized in Supplementary Table~\ref{tab:simulation_cost}.

SHADE-UTCI was benchmarked against SOLWEIG-GPU on three of the nine intervention tiles (Boston, Phoenix, and Seattle) under identical meteorological forcing on a single NVIDIA RTX 5880 Ada Generation GPU (48~GB). SOLWEIG-GPU was run on the baseline configuration of each tile with the same settings used for the intervention simulations, and its runtime was recorded by stage, with GPU synchronization at each stage boundary: computation of wall heights and aspects (CPU); sky view factor, hourly radiation, and UTCI computation (GPU); reading of meteorological forcing and writing of the nine output fields; and remaining operations. SHADE-UTCI was run three times on the baseline tile-day of the same tiles. Its runtime was measured separately for four stages: deterministic shadow computation for daylight hours, providing shadow history for hours $h-3$ to $h$; static encoding, performed once per location and reused across all 24 hours; hourly inference; and input and output operations, including raster loading, host--device transfers, and storage of the nine predicted fields for 24 hours in half precision. For both models, the stage-specific runtimes summed to the measured end-to-end runtime. Before benchmarking, staged SHADE-UTCI predictions were verified against the standard model forward pass, and computed shadow maps were confirmed to be identical to those used in model evaluation. Because SHADE-UTCI operated on prediction patches within each tile, its stage-specific runtimes were normalized to the full $3,000\times3,000$-pixel core in proportion to the area covered. The estimated speedup was calculated as the ratio of mean SOLWEIG-GPU runtime to mean area-normalized SHADE-UTCI runtime per tile-day, and was also calculated excluding SOLWEIG-GPU wall preprocessing and for GPU computation alone.

\textbf{Paired intervention experiments.} We selected one original SOLWEIG simulation tile and one simulation date per city, using spatially held-out test blocks in the eight development cities and independent evaluation locations in New York City. Each tile was simulated twice with SOLWEIG-GPU over 24 hours under identical meteorological forcing: once with the original urban geometry and once with modified building and canopy heights at two to seven locations, each in a different 512-pixel patch. The 50 edits covered six intervention types: tree addition, tree removal, building addition, building removal, building-height adjustment, and combined building and street-tree addition. Due to overlap between archived prediction patches, the edited pixels occurred in 61 patches, of which 58 passed the benchmark quality checks and were retained for evaluation. An additional 106 neighboring prediction patches whose $896\times896$-pixel morphology context contained an edit were included in the pixel-level evaluation, yielding 3,936 patch-hours across 164 patches. Patch-level metrics were calculated using only the 58 patches containing edited pixels. The unedited simulations reproduced the archived SOLWEIG reference outputs exactly, with a maximum absolute difference of zero across all nine variables and identical validity masks and buffers. The archived outputs were therefore used as the reference baseline. SHADE-UTCI was applied to the original and modified morphology inputs under identical meteorological forcing. Response magnitude and aggregate performance metrics are reported in Supplementary Table~\ref{tab:intervention_results}, with detailed directional agreement metrics reported in Supplementary Table~\ref{tab:intervention_direction}.

Thermal changes were calculated as the difference between edited and baseline predictions over pixels valid in both configurations. 
For each intervention type and distance band (edited pixels, 0--10, 10--30, 30--100, 100--200, and 200--512~m from the edits), we evaluated changes in daytime UTCI and $T_{\mathrm{mrt}}$ using the least-squares regression slope through the origin of emulated against simulated changes, pixel-level correlation, directional agreement, and MAE of thermal changes. A slope of one indicates agreement in response magnitude. Responses were summarized for spatially held-out locations in the eight development cities and separately for New York City. City-level response slopes were not interpreted when mean thermal changes were close to zero, as in Phoenix (mean $\Delta$UTCI of $-0.02$~$^\circ$C). The 95\% CIs for response slopes were estimated from 2,000 bootstrap resamples of the nine simulation tiles. Intervention type and distance-band combinations with fewer than 2,000 pixel-hours were excluded from reporting. Directional metrics were calculated using daytime pixel-hours. Among pixel-hours with an absolute simulated UTCI change greater than 0.1~$^\circ$C, we calculated the fractions with an emulated change of the same sign, an opposite-sign change exceeding 0.1~$^\circ$C in magnitude, or an absolute change of at most 0.05~$^\circ$C (negligible response). The same-sign and negligible-response categories can overlap. Incorrect warming was defined as an emulated warming greater than 0.1~$^\circ$C where SOLWEIG-GPU simulated cooling greater than 0.1~$^\circ$C in magnitude. These metrics were evaluated jointly over edited pixels and the 0--10~m distance band. Spurious changes were defined as absolute emulated UTCI changes greater than 0.1~$^\circ$C where absolute simulated changes were at most 0.05~$^\circ$C. The spurious-change fraction was calculated among daytime pixel-hours meeting the latter criterion within the combined 10--100~m distance band.

\subsection*{Shadeprint web application}

Shadeprint (\url{https://shadeprint.app/}) is a single-page web application developed using React, TypeScript, MapLibre GL JS, and deck.gl, with SHADE-UTCI deployed in the browser through ONNX Runtime Web. The selected benchmark-trained SHADE-UTCI checkpoint was exported to ONNX with convolutional and linear layer weights stored in 16-bit floating point and computations performed in 32-bit precision, reducing model storage requirements. The exported model has a file size of 43.2~MB. On the export test input evaluated using ONNX Runtime on the CPU, the maximum differences from the 32-bit ONNX export were 0.021~$^\circ$C for UTCI and 0.088~$^\circ$C for $T_{\mathrm{mrt}}$, with mean differences of 0.0025 and 0.010~$^\circ$C, respectively. Inference uses WebGPU when supported by the browser, with a CPU fallback. Ground shading for hours $h-3$ to $h$ is computed in the browser using a port of the shadow algorithm used during model training, providing the same eight shadow-history channels as in the benchmark.

For a user-defined study area (a circle or rectangle of up to 6~km$^2$), building footprints and heights are obtained from Overture Maps, existing canopy heights from the Meta--WRI global canopy height map, and hourly meteorological data from Open-Meteo forecasts or historical reanalysis. Users can also upload building geometries as vector data or height rasters. All spatial inputs are rasterized on a 2-m grid. Each $512\times512$-pixel prediction patch covers $1,024\times1,024$~m and is supported by an $896\times896$-pixel context with a 192-pixel margin on each side. Areas larger than a single prediction patch are processed using overlapping patches with individual morphology contexts. Predictions are blended across a 64-m overlap using linear weights that sum to one. With WebGPU, hourly predictions for the selected day are computed and cached in the browser. The CPU fallback prioritizes the displayed hour and computes additional hours on request.

Urban design interventions include trees with specified locations, species, dimensions, and growth years; buildings; and shading structures with specified dimensions, heights, and orientations. Trees and buildings modify the canopy and building height rasters, respectively. Shading structures are represented in the canopy height raster at their roof elevations as an approximation of elevated roofs with open space beneath them. Existing and modified urban configurations are evaluated under identical meteorological forcing. Outputs include spatial maps of thermal changes, hourly area fractions within UTCI heat stress categories, and heat stress duration above user-defined UTCI thresholds. Pedestrian routes are compared using modeled UTCI along each route at the selected hour. Air temperature sensitivity analyses apply fixed increases of 1.5, 2, or 3~$^\circ$C while holding relative humidity, solar radiation, cloud cover, and wind constant. Results can be exported as GeoTIFF and CSV files or as a one-page report. Uploaded files and design configurations remain in the user's browser.

To evaluate thermal prediction accuracy under the browser deployment configuration, the SOLWEIG-GPU implementation used to generate the training dataset was run at 2-m resolution using the same building height, canopy height, and terrain rasters supplied to Shadeprint for the Houston case study. Identical hourly meteorological forcing was applied uniformly across the simulation domain. UTCI predictions were compared over open-ground pixels within the study area across the 23 hourly intervals from 01:00 to 24:00 local daylight time on 18 August. The remaining nighttime interval (00:00--01:00 on 19 August) was not included because the corresponding browser predictions were not exported. Intervention responses were evaluated by comparing differences between the modified and existing configurations for each model.

\bibliography{sample}

\section*{Data availability}

The urban morphology datasets used in this study are publicly available. Building heights were obtained from GlobalBuildingAtlas (\url{https://doi.org/10.14459/2025mp1782307}). Tree canopy heights were obtained from the Meta--WRI High Resolution Canopy Height Maps (\url{https://datasets.wri.org/datasets/meta-tree-canopy-height}). Terrain elevation data were obtained from the US Geological Survey 3D Elevation Program (3DEP) 1/3-arc-second digital elevation model (\url{https://data.usgs.gov/datacatalog/data/USGS:3a81321b-c153-416f-98b7-cc8e5f0e17c3}) and, for Dortmund, from FABDEM V1-2 (\url{https://research-information.bris.ac.uk/en/datasets/fabdem-v1-2/}). Hourly meteorological forcing was derived from ERA5-Land, available through Google Earth Engine (\url{https://developers.google.com/earth-engine/datasets/catalog/ECMWF_ERA5_LAND_HOURLY}). Building America climate zone data are available from the US Department of Energy (\url{https://www.arcgis.com/home/item.html?id=8e5c3c6e1fa94e379553e199dcc4e777}). Independent field observations were obtained from the City of Phoenix Cool Pavement Evaluation (COPE) dataset, publicly available through DesignSafe (\url{https://doi.org/10.17603/ds2-71a1-n812}) and the Dortmund biometeorological station network of the Data2Resilience project, retrieved through its public API (\url{https://api.data2resilience.de/docs}). The SOLWEIG-GPU simulation outputs and processed model datasets were generated for this study. Shadeprint reads building data from Overture Maps (\url{https://overturemaps.org}), canopy heights from the Meta--WRI global canopy height map and weather from Open-Meteo (\url{https://open-meteo.com}).

\section*{Code availability}

The SHADE-UTCI source code, including the model, the deterministic shadow computation, and the training, evaluation, and prediction scripts, is available at \url{https://github.com/ShengaoYi/SHADE-UTCI} under the GNU General Public License v3.0 or later, as it includes code derived from SOLWEIG-GPU. The trained benchmark weights and the corresponding normalization statistics will be deposited in a public repository with a persistent identifier upon publication. Shadeprint is available at \url{https://shadeprint.app/}.

\section*{Acknowledgements}

This work is supported by the National Science Foundation, USA No. 2543192 and 2525118.

\section*{Author contributions statement}

S.Y. conceived and designed the study, developed the analytical framework, collected and processed the data, performed the analyses, developed Shadeprint, created the visualizations, and wrote the original manuscript. T.Z. contributed to study conceptualization and methodological development and provided resources. P.S., X.L., and C.R. contributed to study conceptualization and supervised the research. All authors reviewed and edited the manuscript and approved the final version.

\expandafter\ifx\csname showrevtrue\endcsname\relax
  \csname newif\expandafter\endcsname\csname ifshowrev\endcsname
  \showrevtrue
\fi
\providecommand{\rev}[1]{\ifshowrev{\color{blue}#1}\else#1\fi}
\providecommand{\tbd}[1]{{\color{red}[\textbf{TBD} #1]}}

\renewcommand{\thefigure}{\arabic{figure}}
\captionsetup[figure]{name=Supplementary Figure}
\renewcommand{\thetable}{\arabic{table}}
\captionsetup[table]{name=Supplementary Table}
\setcounter{figure}{0}
\setcounter{table}{0}

\section*{Supplementary Information}

\subsection*{Supplementary Tables}

\begin{table}[H]
\centering
\begin{threeparttable}
\caption{\textbf{Detailed benchmark metrics on the eight-city held-out test set.}
Panels A and B report metrics pooled over all 97,488 test patch-hours.
Panel C reports metrics averaged across the eight cities with equal weight.
Temperature errors are expressed in $^\circ$C.}
\label{tab:benchmark_full}

\scriptsize
\setlength{\tabcolsep}{3pt}
\renewcommand{\arraystretch}{1.20}

\begin{tabularx}{\linewidth}{
    @{}p{0.28\linewidth}
    *{6}{>{\centering\arraybackslash}X}@{}
}
\toprule

\multicolumn{7}{@{}l}{\textbf{Panel A. Pooled UTCI metrics}} \\
\addlinespace[2pt]

\textbf{Model}
& \textbf{Bias}
& \textbf{MAE}
& \textbf{RMSE}
& \textbf{$R^2$}
& \makecell{\textbf{Anomaly}\\\textbf{$R^2$}}
& \makecell{\textbf{Tile-macro}\\\textbf{MAE}} \\
\midrule

Standard U-Net
& 0.000 & 0.104 & 0.342 & 0.9983 & 0.9537 & 0.102 \\

Swin-style U-Net
& $-0.006$ & 0.089 & 0.317 & 0.9985 & 0.9593 & 0.089 \\

Briegel et al.\ U-Net
& 0.031 & 0.243 & 0.687 & 0.9931 & 0.8212 & 0.232 \\

Per-pixel MLP + shadow
& 0.000 & 0.190 & 0.329 & 0.9984 & 0.9630 & 0.191 \\

U-Net + shadow
& 0.025 & 0.083 & 0.167 & 0.9996 & 0.9900 & 0.083 \\

HSA + single decoder
& $-0.002$ & 0.069 & 0.287 & 0.9988 & 0.9663 & 0.069 \\

HSA + dual decoder
& 0.001 & 0.062 & 0.267 & 0.9990 & 0.9708 & 0.062 \\

HSA + dual decoder + shadow
& 0.006 & 0.043 & 0.121 & \textbf{0.9998} & 0.9944 & 0.044 \\

\addlinespace[3pt]
\textbf{SHADE-UTCI}
& 0.002 & \textbf{0.041} & \textbf{0.120}
& \textbf{0.9998} & \textbf{0.9946} & \textbf{0.041} \\

\midrule

\multicolumn{7}{@{}l}{\textbf{Panel B. Pooled $T_{\mathrm{mrt}}$ metrics}} \\
\addlinespace[2pt]

\textbf{Model}
& \textbf{Bias}
& \textbf{MAE}
& \textbf{RMSE}
& \textbf{$R^2$}
& \makecell{\textbf{Anomaly}\\\textbf{$R^2$}}
& \makecell{\textbf{Tile-macro}\\\textbf{MAE}} \\
\midrule

Standard U-Net
& $-0.015$ & 0.340 & 1.318 & 0.9945 & 0.9551 & 0.336 \\

Swin-style U-Net
& 0.003 & 0.310 & 1.220 & 0.9953 & 0.9607 & 0.308 \\

Briegel et al.\ U-Net
& 0.103 & 0.934 & 2.597 & 0.9788 & 0.8351 & 0.895 \\

Per-pixel MLP + shadow
& 0.003 & 0.732 & 1.297 & 0.9947 & 0.9626 & 0.739 \\

U-Net + shadow
& $-0.058$ & 0.263 & 0.632 & 0.9987 & 0.9903 & 0.263 \\

HSA + single decoder
& $-0.010$ & 0.270 & 1.104 & 0.9962 & 0.9679 & 0.269 \\

HSA + dual decoder
& 0.003 & 0.242 & 1.026 & 0.9967 & 0.9723 & 0.241 \\

HSA + dual decoder + shadow
& 0.024 & 0.169 & 0.473 & \textbf{0.9993} & 0.9945 & 0.172 \\

\addlinespace[3pt]
\textbf{SHADE-UTCI}
& 0.007 & \textbf{0.158} & \textbf{0.472}
& \textbf{0.9993} & \textbf{0.9946} & \textbf{0.162} \\

\midrule

\multicolumn{7}{@{}l}{\textbf{Panel C. City-averaged metrics}} \\
\addlinespace[2pt]

& \multicolumn{3}{c}{\textbf{UTCI}}
& \multicolumn{3}{c}{\textbf{$T_{\mathrm{mrt}}$}} \\
\cmidrule(lr){2-4}
\cmidrule(lr){5-7}

\textbf{Model}
& \textbf{Bias}
& \textbf{MAE}
& \textbf{RMSE}
& \textbf{Bias}
& \textbf{MAE}
& \textbf{RMSE} \\
\midrule

Standard U-Net
& 0.003 & 0.109 & 0.329 & 0.003 & 0.360 & 1.256 \\

Swin-style U-Net
& $-0.004$ & 0.097 & 0.314 & 0.012 & 0.336 & 1.200 \\

Briegel et al.\ U-Net
& 0.041 & 0.248 & 0.608 & 0.141 & 0.932 & 2.299 \\

Per-pixel MLP + shadow
& 0.006 & 0.219 & 0.390 & 0.056 & 0.828 & 1.541 \\

U-Net + shadow
& 0.033 & 0.091 & 0.189 & $-0.025$ & 0.289 & 0.710 \\

HSA + single decoder
& 0.000 & 0.077 & 0.283 & 0.002 & 0.292 & 1.082 \\

HSA + dual decoder
& 0.003 & 0.069 & 0.265 & 0.013 & 0.263 & 1.012 \\

HSA + dual decoder + shadow
& 0.009 & 0.050 & 0.139 & 0.034 & 0.193 & 0.543 \\

\addlinespace[3pt]
\textbf{SHADE-UTCI}
& 0.005 & \textbf{0.047} & \textbf{0.135}
& 0.020 & \textbf{0.180} & \textbf{0.529} \\

\bottomrule
\end{tabularx}

\begin{tablenotes}[flushleft]
\footnotesize
\item \textbf{Notes:} Pooled metrics are calculated across all
valid pixel-hours. City-averaged metrics are arithmetic means
of individual city metrics, including RMSE.
Anomaly $R^2$ is calculated after separately removing the
valid-pixel mean of each predicted and reference patch-hour
before pooling. Tile-macro MAE assigns equal weight to each
source tile. Bold values indicate the best available performance
for MAE, RMSE, $R^2$, and anomaly $R^2$.
Paired differences from SHADE-UTCI with 95\% CIs are shown in Fig.~\ref{fig:shadow_contribution}a.
\end{tablenotes}

\end{threeparttable}
\end{table}

\clearpage

\begin{table}[htbp]
\centering
\begin{threeparttable}
\caption{\textbf{Hourly UTCI RMSE on the eight-city held-out test set.}
Metrics are pooled across all test pixels at each hour. All errors in $^\circ$C.}
\label{tab:hourly_results}
\scriptsize
\setlength{\tabcolsep}{2.5pt}
\renewcommand{\arraystretch}{1.20}
\begin{tabularx}{\textwidth}{
    @{}p{0.22\textwidth}
    *{11}{>{\centering\arraybackslash}X}@{}
}
\toprule
\textbf{Model}
& \textbf{00:30}
& \textbf{06:30}
& \textbf{07:30}
& \textbf{08:30}
& \textbf{10:30}
& \textbf{12:30}
& \textbf{14:30}
& \textbf{16:30}
& \textbf{17:30}
& \textbf{18:30}
& \textbf{20:30} \\
\midrule
Standard U-Net
& 0.065 & 0.535 & 0.589 & 0.551 & 0.369
& 0.300 & 0.380 & 0.538 & 0.528 & 0.395 & 0.061 \\

Swin-style U-Net
& 0.050 & 0.465 & 0.555 & 0.534 & 0.367 & 0.307 & 0.375 & 0.495 & 0.434 & 0.308 & 0.052 \\

Briegel et al.\ U-Net
& 0.107 & 1.186 & 1.398 & 1.104 & 0.522 & 0.417 & 0.661 & 1.267 & 1.170 & 0.756 & 0.089 \\

Per-pixel MLP + shadow
& 0.167 & 0.328 & 0.417 & 0.431 & 0.413
& 0.424 & 0.488 & 0.462 & 0.385 & 0.276 & 0.136 \\

U-Net + shadow
& 0.078 & 0.220 & 0.252 & 0.256 & 0.186 & 0.173 & 0.206 & 0.232 & 0.222 & 0.201 & 0.074 \\

Solar geometry without HSA
& 0.036 & 0.457 & 0.552 & 0.518 & 0.320 & 0.277 & 0.343 & 0.478 & 0.413 & 0.296 & 0.035 \\

HSA + single decoder
& 0.033 & 0.434 & 0.524 & 0.495 & 0.308 & 0.268 & 0.330 & 0.461 & 0.394 & 0.281 & 0.033 \\

HSA + dual decoder
& \textbf{0.027} & 0.413 & 0.495 & 0.458 & 0.283
& 0.246 & 0.303 & 0.423 & 0.370 & 0.273 & 0.027 \\

HSA + dual decoder + shadow
& 0.030 & 0.181 & 0.194 & 0.193 & 0.130
& 0.115 & 0.140 & \textbf{0.162} & \textbf{0.158} & 0.168 & 0.029 \\

\addlinespace[3pt]
Direct, thermal labels only
& 0.066 & 0.185 & 0.195 & 0.200 & 0.146 & 0.137 & 0.160 & 0.178 & 0.177 & 0.170 & 0.054 \\

Polynomial, thermal labels only
& 0.049 & 0.186 & 0.205 & 0.206 & 0.158 & 0.146 & 0.173 & 0.210 & 0.179 & \textbf{0.167} & 0.048 \\

\addlinespace[3pt]
\textbf{SHADE-UTCI}
& \textbf{0.027}
& \textbf{0.179}
& \textbf{0.191}
& \textbf{0.187}
& \textbf{0.126}
& \textbf{0.109}
& \textbf{0.133}
& 0.173
& 0.175
& 0.170
& \textbf{0.026} \\
\bottomrule
\end{tabularx}
\begin{tablenotes}[flushleft]
\footnotesize
\item \textbf{Notes:} Hours represent interval midpoints
in local standard time. Bold values indicate the lowest
available RMSE at each hour.
The two thermal-label-only rows share the SHADE-UTCI network and are supervised with UTCI and $T_{\mathrm{mrt}}$ only (Supplementary Table~\ref{tab:matched_ablations}, Panel B). The solar-geometry row is the matched control without HSA (Supplementary Table~\ref{tab:matched_ablations}, Panel A).
For SHADE-UTCI, $T_{\mathrm{mrt}}$ RMSE ranged from
0.09 to 0.11~$^\circ$C at night, was 0.45~$^\circ$C
at 12:30, and ranged from 0.69 to 0.73~$^\circ$C
at 07:30--08:30 and 16:30--17:30.
\end{tablenotes}
\end{threeparttable}
\end{table}

\clearpage

\begin{table}[htbp]
\centering
\begin{threeparttable}
\caption{\textbf{Prediction accuracy across the nine target variables.}
SHADE-UTCI was evaluated against SOLWEIG-GPU on the
eight-city held-out test set (97,488 patch-hours).}
\label{tab:auxiliary_results}

\scriptsize
\setlength{\tabcolsep}{2.5pt}
\renewcommand{\arraystretch}{1.16}

\begin{tabularx}{\linewidth}{
    @{}p{0.18\linewidth}
    >{\centering\arraybackslash}p{0.10\linewidth}
    *{7}{>{\centering\arraybackslash}X}@{}
}
\toprule

\multicolumn{9}{@{}l}{
\textbf{Panel A. Overall prediction accuracy}} \\
\addlinespace[2pt]

& & \multicolumn{5}{c}{\textbf{Pooled}}
& \multicolumn{2}{c}{\textbf{City-averaged}} \\

\cmidrule(lr){3-7}
\cmidrule(lr){8-9}

\textbf{Variable}
& \textbf{Unit}
& \textbf{Bias}
& \textbf{MAE}
& \textbf{RMSE}
& \textbf{$R^2$}
& \makecell{\textbf{Anomaly}\\\textbf{$R^2$}}
& \textbf{MAE}
& \textbf{RMSE} \\

\midrule

UTCI
& $^\circ$C
& 0.002 & 0.041 & 0.120
& 0.9998 & 0.9946 & 0.047 & 0.135 \\

$T_{\mathrm{mrt}}$
& $^\circ$C
& 0.007 & 0.158 & 0.472
& 0.9993 & 0.9946 & 0.180 & 0.529 \\

\addlinespace[2pt]

$K_{\downarrow}$
& W\,m$^{-2}$
& 0.32 & 2.30 & 7.66
& 0.9993 & 0.9963 & 2.64 & 9.55 \\

$K_{\uparrow}$
& W\,m$^{-2}$
& 0.03 & 0.40 & 1.17
& 0.9993 & 0.9945 & 0.47 & 1.34 \\

$L_{\downarrow}$
& W\,m$^{-2}$
& 0.06 & 1.03 & 1.82
& 0.9979 & 0.9878 & 1.00 & 1.60 \\

$L_{\uparrow}$
& W\,m$^{-2}$
& 0.02 & 0.65 & 2.46
& 0.9990 & 0.9886 & 0.73 & 2.26 \\

\addlinespace[2pt]

$T_g$
& $^\circ$C
& 0.009 & 0.080 & 0.411
& 0.9988 & 0.9905 & 0.098 & 0.430 \\

$S_{\mathrm{vis}}$
& --
& 0.0008 & 0.0035 & 0.0350
& 0.9946 & 0.9854 & 0.0045 & 0.0385 \\

$S_{\mathrm{str}}$
& W\,m$^{-2}$
& $-0.01$ & 1.09 & 3.24
& 0.9993 & 0.9946 & 1.21 & 3.58 \\

\midrule
\end{tabularx}

\begin{tabularx}{\linewidth}{
    @{}p{0.22\linewidth}
    >{\centering\arraybackslash}p{0.14\linewidth}
    *{6}{>{\centering\arraybackslash}X}@{}
}

\multicolumn{8}{@{}l}{
\textbf{Panel B. Thermal prediction errors by solar visibility
and tree cover}} \\
\addlinespace[2pt]

& & \multicolumn{3}{c}{\textbf{UTCI ($^\circ$C)}}
& \multicolumn{3}{c}{\textbf{$T_{\mathrm{mrt}}$ ($^\circ$C)}} \\

\cmidrule(lr){3-5}
\cmidrule(lr){6-8}

\textbf{Condition}
& \makecell{\textbf{Pixel-hour}\\\textbf{share (\%)}}
& \textbf{Bias}
& \textbf{MAE}
& \textbf{RMSE}
& \textbf{Bias}
& \textbf{MAE}
& \textbf{RMSE} \\

\midrule

Sunlit
& 35.5
& $-0.014$ & 0.053 & 0.130
& $-0.055$ & 0.215 & 0.527 \\

Shaded or nighttime
& 64.5
& 0.011 & 0.034 & 0.114
& 0.041 & 0.128 & 0.439 \\

\addlinespace[3pt]

Tree canopy
& 17.9
& 0.008 & 0.029 & 0.063
& 0.032 & 0.112 & 0.245 \\

No tree canopy
& 82.1
& 0.001 & 0.043 & 0.129
& 0.001 & 0.169 & 0.508 \\

\bottomrule
\end{tabularx}

\begin{tablenotes}[flushleft]
\footnotesize
\item \textbf{Notes:} Final UTCI is calculated from predicted
$T_{\mathrm{mrt}}$ and meteorological inputs using the fixed
UTCI polynomial.
$K_{\downarrow}$ and $K_{\uparrow}$ denote downward and upward
shortwave radiation, and $L_{\downarrow}$ and $L_{\uparrow}$
denote downward and upward longwave radiation.
$T_g$ denotes ground surface temperature,
$S_{\mathrm{vis}}$ denotes transmission-weighted solar visibility,
and $S_{\mathrm{str}}$ denotes absorbed radiant flux density.
Solar visibility ranges from zero to one.
Anomaly $R^2$ is calculated after independently demeaning
predicted and reference fields within each patch-hour.
City-averaged metrics assign equal weight to each city.
Panel B reports pooled metrics across all 24 hours.
Sunlit pixel-hours have reference solar visibility
$\geq 0.5$; the remaining pixel-hours, including nighttime,
are grouped separately.
Tree canopy is defined by canopy height greater than 2~m.
Solar visibility classification using a threshold of 0.5
yielded an intersection over union of 0.996,
a precision of 0.998, and a recall of 0.998.
\end{tablenotes}

\end{threeparttable}
\end{table}

\clearpage

\begin{table}[htbp]
\centering
\begin{threeparttable}
\caption{\textbf{City-level model performance on the eight-city held-out test set.}
All temperature errors are expressed in $^\circ$C.}
\label{tab:city_results}

\scriptsize
\setlength{\tabcolsep}{2.5pt}
\renewcommand{\arraystretch}{1.16}

\begin{tabularx}{\linewidth}{
    @{}p{0.24\linewidth}
    *{9}{>{\centering\arraybackslash}X}@{}
}
\toprule

\textbf{Model / Metric}
& \textbf{BOS}
& \textbf{CHI}
& \textbf{DEN}
& \textbf{HOU}
& \textbf{LA}
& \textbf{MIA}
& \textbf{PHX}
& \textbf{SEA}
& \makecell{\textbf{City}\\\textbf{mean}} \\

\midrule

\multicolumn{10}{@{}l}{\textbf{Panel A. UTCI RMSE}} \\
\addlinespace[2pt]

Standard U-Net
& 0.276 & 0.305 & 0.267 & 0.101
& 0.530 & 0.301 & 0.334 & 0.513 & 0.329 \\

Swin-style U-Net
& 0.274 & 0.311 & 0.279 & 0.084 & 0.482 & 0.296 & 0.303 & 0.483 & 0.314 \\

Briegel et al.\ U-Net
& 0.475 & 0.604 & 0.481 & 0.160 & 1.190 & 0.511 & 0.547 & 0.892 & 0.608 \\

Per-pixel MLP + shadow
& 0.346 & 0.357 & 0.269 & 0.248
& 0.411 & 0.678 & 0.287 & 0.525 & 0.390 \\

U-Net + shadow
& 0.151 & 0.142 & 0.120 & 0.085 & 0.229 & 0.340 & 0.176 & 0.268 & 0.189 \\

HSA + single decoder
& 0.245 & 0.283 & 0.257 & 0.071 & 0.450 & 0.247 & 0.259 & 0.450 & 0.283 \\

HSA + dual decoder
& 0.227 & 0.256 & 0.243 & 0.066
& 0.420 & 0.245 & 0.241 & 0.418 & 0.265 \\

HSA + dual decoder + shadow
& 0.111 & 0.101 & 0.094 & \textbf{0.051}
& 0.165 & 0.246 & \textbf{0.129} & 0.212 & 0.139 \\

\addlinespace[2pt]

\textbf{SHADE-UTCI}
& \textbf{0.106}
& \textbf{0.094}
& \textbf{0.090}
& \textbf{0.051}
& \textbf{0.161}
& \textbf{0.238}
& 0.133
& \textbf{0.206}
& \textbf{0.135} \\

\midrule

\multicolumn{10}{@{}l}{\textbf{Panel B. UTCI MAE}} \\
\addlinespace[2pt]

Standard U-Net
& 0.094 & 0.100 & 0.073 & 0.054 & 0.167 & 0.113 & 0.113 & 0.160 & 0.109 \\

Swin-style U-Net
& 0.083 & 0.095 & 0.071 & 0.044 & 0.143 & 0.101 & 0.092 & 0.148 & 0.097 \\

Briegel et al.\ U-Net
& 0.180 & 0.246 & 0.203 & 0.093 & 0.481 & 0.207 & 0.220 & 0.355 & 0.248 \\

Per-pixel MLP + shadow
& 0.190 & 0.237 & 0.151 & 0.152 & 0.253 & 0.323 & 0.161 & 0.285 & 0.219 \\

U-Net + shadow
& 0.075 & 0.079 & 0.056 & 0.064 & 0.112 & 0.141 & 0.084 & 0.115 & 0.091 \\

HSA + single decoder
& 0.068 & 0.071 & 0.057 & 0.032 & 0.117 & 0.076 & 0.069 & 0.123 & 0.077 \\

HSA + dual decoder
& 0.061 & 0.063 & 0.052 & 0.030 & 0.105 & 0.071 & 0.061 & 0.110 & 0.069 \\

HSA + dual decoder + shadow
& 0.045 & 0.044 & 0.037 & 0.027
& 0.062 & 0.071 & \textbf{0.044} & 0.073 & 0.050 \\

\addlinespace[2pt]

\textbf{SHADE-UTCI}
& \textbf{0.040}
& \textbf{0.039}
& \textbf{0.033}
& \textbf{0.023}
& \textbf{0.058}
& \textbf{0.068}
& \textbf{0.044}
& \textbf{0.067}
& \textbf{0.047} \\

\midrule

\multicolumn{10}{@{}l}{
\textbf{Panel C. Additional SHADE-UTCI metrics}} \\
\addlinespace[2pt]

UTCI bias
& 0.001 & 0.002 & $-0.002$ & 0.003
& 0.003 & 0.026 & 0.000 & 0.007 & 0.005 \\

$T_{\mathrm{mrt}}$ MAE
& 0.149 & 0.147 & 0.115 & 0.102
& 0.210 & 0.304 & 0.183 & 0.229 & 0.180 \\

$T_{\mathrm{mrt}}$ RMSE
& 0.400 & 0.359 & 0.311 & 0.224
& 0.594 & 1.066 & 0.567 & 0.713 & 0.529 \\

\bottomrule
\end{tabularx}

\begin{tablenotes}[flushleft]
\footnotesize
\item \textbf{Notes:} BOS, Boston; CHI, Chicago;
DEN, Denver; HOU, Houston; LA, Los Angeles;
MIA, Miami; PHX, Phoenix; SEA, Seattle.
City means assign equal weight to each city.
Bold values indicate the lowest available error within
each column of Panels A and B. 
Miami has the fewest test locations
(two source tiles, 45 patch-days).
City-level CIs are shown in Fig.~\ref{fig:generalization}a.
\end{tablenotes}

\end{threeparttable}
\end{table}

\clearpage

\begin{table}[htbp]
\centering
\begin{threeparttable}
\caption{\textbf{Architecture and output-chain ablation results.}
Error metrics are averaged across the eight development cities
with equal weight and expressed in $^\circ$C.
Changes in UTCI RMSE are calculated relative to the preceding
configuration within each panel.}
\label{tab:matched_ablations}

\scriptsize
\setlength{\tabcolsep}{2.5pt}
\renewcommand{\arraystretch}{1.16}

\begin{tabularx}{\linewidth}{
    @{}p{0.28\linewidth}
    *{7}{>{\centering\arraybackslash}X}@{}
}
\toprule

& & \multicolumn{2}{c}{\textbf{UTCI}}
& \multicolumn{2}{c}{\textbf{$T_{\mathrm{mrt}}$}}
& \multicolumn{2}{c}{\textbf{$\Delta$ UTCI RMSE}} \\

\cmidrule(lr){3-4}
\cmidrule(lr){5-6}
\cmidrule(lr){7-8}

\textbf{Model}
& \makecell{\textbf{Params.}\\\textbf{(M)}}
& \textbf{MAE}
& \textbf{RMSE}
& \textbf{MAE}
& \textbf{RMSE}
& \textbf{($^\circ$C)}
& \textbf{(\%)} \\

\midrule

\multicolumn{8}{@{}l}{
\textbf{Panel A. Architecture and deterministic shading}} \\
\addlinespace[2pt]

Solar geometry without HSA
& 18.29
& 0.080 & 0.294 & 0.303 & 1.124
& -- & -- \\

HSA + single decoder
& 18.59
& 0.077 & 0.283 & 0.292 & 1.082
& $-0.012$ & $-3.9$ \\

HSA + dual decoder
& 20.35
& 0.069 & 0.265 & 0.263 & 1.012
& $-0.018$ & $-6.4$ \\

HSA + dual decoder + shadow
& 21.67
& 0.050 & 0.139 & 0.193 & 0.543
& $-0.126$ & $-47.6$ \\

\addlinespace[3pt]

\textbf{SHADE-UTCI}
& 20.59
& \textbf{0.047} & \textbf{0.135}
& \textbf{0.180} & \textbf{0.529}
& $-0.004$ & $-2.7$ \\

\midrule

\multicolumn{8}{@{}l}{
\textbf{Panel B. UTCI prediction pathway and multi-task supervision}} \\
\addlinespace[2pt]

Direct UTCI and $T_{\mathrm{mrt}}$
& 20.59
& 0.068 & 0.151 & 0.224 & 0.574
& -- & -- \\

UTCI from $T_{\mathrm{mrt}}$ by polynomial
& 20.59
& 0.066 & 0.159 & 0.253 & 0.624
& $+0.008$ & $+5.0$ \\

\addlinespace[3pt]

\textbf{Polynomial with full supervision (SHADE-UTCI)}
& 20.59
& \textbf{0.047} & \textbf{0.135}
& \textbf{0.180} & \textbf{0.529}
& $-0.024$ & $-15.1$ \\

\bottomrule
\end{tabularx}

\begin{tablenotes}[flushleft]
\footnotesize
\item \textbf{Notes:} All models follow the common
benchmark training and evaluation protocol (seed 2026).
Panel A examines architectural configurations involving
height-aware solar attention (HSA), decoder structure,
and deterministic shadow inputs.
The two dual-decoder models differ in their access to
the eight shadow-history channels.
SHADE-UTCI integrates a reusable static encoder,
an hourly conditioning branch, and a single decoder. The variant without HSA samples geometry features at five fixed distances along the solar azimuth with a single attention head, without metric heights; it was selected at epoch 97 and reached the 100-epoch limit. 
Paired differences from the preceding row (95\% CIs) in city-averaged UTCI RMSE were $-0.012$~$^\circ$C ($-0.013$ to $-0.009$) for HSA, $-0.018$~$^\circ$C ($-0.021$ to $-0.017$) for the dual decoder, $-0.126$~$^\circ$C ($-0.133$ to $-0.118$) for exact shadow, $-0.004$~$^\circ$C ($-0.007$ to $-0.001$) for SHADE-UTCI, $+0.008$~$^\circ$C ($+0.005$ to $+0.011$) for the fixed polynomial, and $-0.024$~$^\circ$C ($-0.027$ to $-0.022$) for full multi-task supervision; the corresponding differences in UTCI MAE were $-0.003$ ($-0.004$ to $-0.003$), $-0.008$ ($-0.008$ to $-0.007$), $-0.019$ ($-0.021$ to $-0.017$), $-0.004$ ($-0.005$ to $-0.003$), $-0.002$ ($-0.003$ to $-0.001$), and $-0.019$~$^\circ$C ($-0.020$ to $-0.018$).
Confidence intervals are based on 2,000 paired,
city-stratified bootstrap resamples of source tiles.
Panel B rows share the SHADE-UTCI network and initial weights (seed 2026) and differ only in their output pathway and loss terms. The first two rows are supervised with UTCI and $T_{\mathrm{mrt}}$ only, without the seven radiative, surface-temperature and visibility targets, the absorbed-radiation reconstruction, the radiation non-negativity penalty and the HSA visibility loss. Under the common early-stopping rule (patience 10), the direct, polynomial and fully supervised models were selected at epochs 28, 14 and 61 and stopped at epochs 38, 24 and 71, so the comparison between the first two rows includes a difference in training length. City-mean UTCI bias was $+0.016$, $+0.007$ and $+0.005$~$^\circ$C for the three rows. With full supervision, UTCI MAE and RMSE were lower in all eight cities than in either model supervised with thermal labels only.
Bold values indicate the lowest errors within each panel.
Model configurations are described in Supplementary
Table~\ref{tab:model_definitions}.
\end{tablenotes}

\end{threeparttable}
\end{table}

\clearpage

\begin{table}[htbp]
\centering
\begin{threeparttable}
\caption{\textbf{Model architectures and configurations for benchmark comparisons and ablation experiments.}
Panel A describes the nine benchmark architectures.
Panel B describes additional matched controls.}
\label{tab:model_definitions}

\scriptsize
\setlength{\tabcolsep}{3pt}
\renewcommand{\arraystretch}{1.20}

\begin{tabularx}{\linewidth}{
    @{}p{0.22\linewidth}
    p{0.19\linewidth}
    >{\raggedright\arraybackslash}X
    p{0.15\linewidth}
    >{\centering\arraybackslash}p{0.09\linewidth}@{}
}
\toprule

\textbf{Model}
& \textbf{Shadow information}
& \textbf{Architecture}
& \textbf{UTCI output}
& \makecell{\textbf{Parameters}\\\textbf{(M)}} \\

\midrule

\multicolumn{5}{@{}l}{\textbf{Panel A. Benchmark architectures}} \\
\addlinespace[3pt]

Standard U-Net
& None
& Standard U-Net; scalar features broadcast as constant channels
& Direct
& 7.77 \\

\addlinespace[2pt]

Swin-style U-Net
& None
& Swin-style U-Net transformer; scalar features broadcast as constant channels
& Direct
& 27.20 \\

\addlinespace[2pt]

Briegel et al.\ U-Net$^{a}$
& None
& U-Net with base width of 64 channels; wall height and orientation as additional inputs
& Polynomial from $T_{\mathrm{mrt}}$
& 3.29 \\

\addlinespace[2pt]

Per-pixel MLP + shadow
& Exact shadow history (8 channels)
& Three hidden layers of 256 units; no neighboring spatial context
& Direct
& 0.14 \\

\addlinespace[2pt]

U-Net + shadow
& Exact shadow history (8 channels)
& Standard U-Net with additional shadow input channels
& Direct
& 7.77 \\

\addlinespace[2pt]

HSA + single decoder
& Learned (HSA)
& HSA with a single decoder
& Polynomial from $T_{\mathrm{mrt}}$
& 18.59 \\

\addlinespace[2pt]

HSA + dual decoder
& Learned (HSA)
& HSA with interacting background and solar-directional decoders
& Polynomial from $T_{\mathrm{mrt}}$
& 20.35 \\

\addlinespace[2pt]

HSA + dual decoder + shadow
& Exact shadow history (8 channels)
& HSA with dual decoders and shadow-conditioned skip connections
& Polynomial from $T_{\mathrm{mrt}}$
& 21.67 \\

\addlinespace[3pt]

\textbf{SHADE-UTCI}
& Exact shadow history (8 channels)
& Static encoder, shadow pyramid, HSA, single decoder, and shadow refinement
& Polynomial from $T_{\mathrm{mrt}}$
& 20.59 \\

\midrule

\multicolumn{5}{@{}l}{\textbf{Panel B. Additional matched controls}} \\
\addlinespace[3pt]

Solar geometry without HSA
& None; learned solar visibility
& Single decoder; HSA replaced by single-head sampling of geometry features at five fixed distances along the solar azimuth, without metric heights
& Polynomial from $T_{\mathrm{mrt}}$
& 18.29 \\

\addlinespace[2pt]

Direct UTCI and $T_{\mathrm{mrt}}$
& Exact shadow history (8 channels)
& As SHADE-UTCI; UTCI and $T_{\mathrm{mrt}}$ losses only
& Direct
& 20.59 \\

\addlinespace[2pt]

UTCI from $T_{\mathrm{mrt}}$ by polynomial
& Exact shadow history (8 channels)
& As SHADE-UTCI; UTCI and $T_{\mathrm{mrt}}$ losses only
& Polynomial from $T_{\mathrm{mrt}}$
& 20.59 \\

\addlinespace[2pt]

Polynomial with full supervision
& Exact shadow history (8 channels)
& SHADE-UTCI, with all auxiliary radiative losses
& Polynomial from $T_{\mathrm{mrt}}$
& 20.59 \\

\bottomrule
\end{tabularx}

\begin{tablenotes}[flushleft]
\footnotesize

\item \textbf{Notes:} All benchmark architectures used the same
training and validation records, normalization statistics,
prediction grid, and optimization protocol.
Spatial architectures used an $896\times896$-pixel morphology
context and a $512\times512$-pixel prediction region.
The per-pixel MLP used pointwise inputs without neighboring
spatial context. HSA, height-aware solar attention;
MLP, multilayer perceptron; M, million parameters.
The three output-chain controls in Panel B share the SHADE-UTCI network and initial weights and differ only in their output pathway and loss terms. 
\item[$^{a}$] Reimplemented from Briegel et al.\
\cite{briegel2023modelling}.
Land cover and sky view factors were not available in the
simulation archive. The reimplementation used building height,
canopy height, terrain elevation, a validity mask, wall height,
and wall orientation, with the common spatial context and
training protocol.

\end{tablenotes}

\end{threeparttable}
\end{table}

\clearpage
\begin{table}[htbp]
\centering
\begin{threeparttable}
\caption{\textbf{Independent evaluation of SHADE-UTCI in New York City.}
Overall and hourly prediction errors relative to SOLWEIG-GPU,
with the eight-city held-out test set as a reference.
Temperature errors are expressed in $^\circ$C.}
\label{tab:nyc_results}

\scriptsize
\setlength{\tabcolsep}{3pt}
\renewcommand{\arraystretch}{1.20}

\begin{tabularx}{\linewidth}{
    @{}p{0.30\linewidth}
    >{\centering\arraybackslash}X
    >{\centering\arraybackslash}p{0.23\linewidth}
    >{\centering\arraybackslash}X
    >{\centering\arraybackslash}p{0.09\linewidth}@{}
}
\toprule

\multicolumn{5}{@{}l}{\textbf{Panel A. Overall prediction performance}} \\
\addlinespace[2pt]

& \multicolumn{2}{c}{\textbf{New York City}}
& & \\
\cmidrule{2-3}

\textbf{Metric}
& \textbf{Estimate}
& \textbf{95\% CI}
& \makecell{\textbf{Eight-city}\\\textbf{test}}
& \textbf{Ratio} \\

\midrule

Patch-hours
& 138,024 & -- & 97,488 & -- \\

\addlinespace[3pt]

UTCI bias
& $-0.109$ & -- & 0.002 & -- \\

UTCI MAE
& 0.181 & [0.175, 0.186] & 0.041 & 4.5 \\

UTCI RMSE
& 0.438 & [0.424, 0.452] & 0.120 & 3.7 \\

UTCI anomaly $R^2$
& 0.948 & -- & 0.995 & -- \\

UTCI source-tile-macro MAE
& 0.179 & -- & 0.041 & 4.4 \\

\addlinespace[3pt]

$T_{\mathrm{mrt}}$ bias
& $-0.436$ & -- & 0.007 & -- \\

$T_{\mathrm{mrt}}$ MAE
& 0.713 & [0.690, 0.735] & 0.158 & 4.5 \\

$T_{\mathrm{mrt}}$ RMSE
& 1.749 & [1.690, 1.808] & 0.472 & 3.7 \\

$T_{\mathrm{mrt}}$ anomaly $R^2$
& 0.947 & -- & 0.995 & -- \\

\midrule

\multicolumn{5}{@{}l}{\textbf{Panel B. Hourly UTCI prediction errors}} \\
\addlinespace[2pt]

\textbf{Time}
& \multicolumn{2}{c}{\textbf{Bias}}
& \multicolumn{2}{c}{\textbf{RMSE}} \\

\midrule

19:30--04:30 (night)
& \multicolumn{2}{c}{$0.00$ to $+0.04$}
& \multicolumn{2}{c}{0.051--0.085} \\

06:30
& \multicolumn{2}{c}{$-0.150$}
& \multicolumn{2}{c}{0.405} \\

07:30
& \multicolumn{2}{c}{$-0.322$}
& \multicolumn{2}{c}{0.724} \\

08:30
& \multicolumn{2}{c}{$-0.364$}
& \multicolumn{2}{c}{0.865} \\

09:30
& \multicolumn{2}{c}{$-0.309$}
& \multicolumn{2}{c}{0.727} \\

10:30--12:30
& \multicolumn{2}{c}{$-0.23$ to $-0.19$}
& \multicolumn{2}{c}{0.50--0.57} \\

13:30--14:30
& \multicolumn{2}{c}{$-0.23$ to $-0.22$}
& \multicolumn{2}{c}{0.67--0.70} \\

15:30--17:30
& \multicolumn{2}{c}{$-0.22$ to $-0.14$}
& \multicolumn{2}{c}{0.38--0.58} \\

18:30
& \multicolumn{2}{c}{$-0.085$}
& \multicolumn{2}{c}{0.178} \\

\bottomrule
\end{tabularx}

\begin{tablenotes}[flushleft]
\footnotesize
\item \textbf{Notes:} The 95\% CIs were estimated from
2,000 bootstrap resamples of the 111 New York City source tiles.
Ratios represent New York City errors divided by the corresponding
pooled eight-city test errors.
Times represent hourly interval midpoints in local standard time.
Ranges in Panel B indicate minimum and maximum hourly values.
Dashes indicate statistics not reported or not applicable.
\end{tablenotes}

\end{threeparttable}
\end{table}

\clearpage
\begin{table}[htbp]
\centering
\begin{threeparttable}
\caption{\textbf{Agreement of SOLWEIG-GPU and SHADE-UTCI with independent field observations.}
Both models were evaluated on identical valid observation records.
Temperature errors are expressed in $^\circ$C.}
\label{tab:field_results}

\scriptsize
\setlength{\tabcolsep}{3pt}
\renewcommand{\arraystretch}{1.16}

\begin{tabularx}{\linewidth}{
    @{}p{0.24\linewidth}
    p{0.30\linewidth}
    *{4}{>{\centering\arraybackslash}X}@{}
}
\toprule

\textbf{Variable}
& \textbf{Comparison}
& \textbf{Bias}
& \textbf{MAE}
& \textbf{RMSE}
& \textbf{$R^2$} \\

\midrule

\multicolumn{6}{@{}l}{
\textbf{Panel A. Phoenix COPE, conventional asphalt ($n=277$)}} \\
\addlinespace[2pt]

UTCI
& SOLWEIG-GPU vs.\ observation
& $-1.74$ & 2.44 & 3.16 & 0.886 \\

& SHADE-UTCI vs.\ observation
& $-1.73$ & 2.44 & 3.17 & 0.885 \\

& SHADE-UTCI vs.\ SOLWEIG-GPU
& 0.01 & 0.12 & 0.27 & 0.999 \\

\addlinespace[2pt]

$T_{\mathrm{mrt}}$
& SOLWEIG-GPU vs.\ observation
& $-3.38$ & 4.44 & 6.42 & 0.902 \\

& SHADE-UTCI vs.\ observation
& $-3.35$ & 4.53 & 6.48 & 0.900 \\

& SHADE-UTCI vs.\ SOLWEIG-GPU
& 0.03 & 0.52 & 1.16 & 0.997 \\

\addlinespace[2pt]

UTCI (observed meteorology)
& SOLWEIG-GPU vs.\ observation
& $-0.84$ & 1.09 & 1.57 & 0.972 \\

& SHADE-UTCI vs.\ observation
& $-0.84$ & 1.12 & 1.58 & 0.972 \\

\midrule

\multicolumn{6}{@{}l}{
\textbf{Panel B. Dortmund ($n=1{,}145$ station-hours)}} \\
\addlinespace[2pt]

UTCI
& SOLWEIG-GPU vs.\ observation
& $-2.96$ & 4.01 & 4.77 & 0.626 \\

& SHADE-UTCI vs.\ observation
& $-2.85$ & 3.91 & 4.69 & 0.638 \\

& SHADE-UTCI vs.\ SOLWEIG-GPU
& 0.11 & 0.16 & 0.28 & 0.999 \\

\addlinespace[2pt]

$T_{\mathrm{mrt}}$
& SOLWEIG-GPU vs.\ observation
& $-4.84$ & 7.87 & 11.66 & 0.589 \\

& SHADE-UTCI vs.\ observation
& $-4.49$ & 7.59 & 11.56 & 0.595 \\

& SHADE-UTCI vs.\ SOLWEIG-GPU
& 0.35 & 0.56 & 0.91 & 0.997 \\

\addlinespace[2pt]

UTCI (observed meteorology)
& SOLWEIG-GPU vs.\ observation
& $-1.29$ & 2.11 & 3.05 & 0.847 \\

& SHADE-UTCI vs.\ observation
& $-1.18$ & 2.02 & 3.01 & 0.851 \\

\midrule
\end{tabularx}

\begin{tabularx}{\linewidth}{
    @{}p{0.23\linewidth}
    >{\centering\arraybackslash}p{0.09\linewidth}
    >{\centering\arraybackslash}p{0.07\linewidth}
    *{3}{>{\centering\arraybackslash}X}
    >{\centering\arraybackslash}p{0.20\linewidth}@{}
}

\multicolumn{7}{@{}l}{
\textbf{Panel C. Paired MAE differences and sensitivity analyses}} \\
\addlinespace[2pt]

& & & \multicolumn{2}{c}{\textbf{MAE}}
& & \\
\cmidrule(lr){4-5}

\textbf{Analysis}
& \textbf{Variable}
& \textbf{$n$}
& \textbf{SOLWEIG}
& \textbf{SHADE}
& \textbf{$\Delta$MAE}
& \textbf{95\% CI} \\

\midrule

\multicolumn{7}{@{}l}{\textit{Phoenix COPE}} \\
\addlinespace[2pt]

Primary
& $T_{\mathrm{mrt}}$ & 277
& 4.44 & 4.53 & $+0.10$ & [$-0.13$, $+0.28$] \\

Primary
& UTCI & 277
& 2.44 & 2.44 & $+0.01$ & [$-0.05$, $+0.06$] \\

Cool pavement
& $T_{\mathrm{mrt}}$ & 229
& 4.65 & 4.69 & $+0.04$ & [$-0.15$, $+0.26$] \\

Cool pavement
& UTCI & 229
& 2.54 & 2.55 & $+0.02$ & [$-0.03$, $+0.07$] \\

Observed meteorology
& UTCI & 277
& 1.09 & 1.12 & $+0.02$ & [$-0.03$, $+0.06$] \\

Single pixel
& $T_{\mathrm{mrt}}$ & 277
& 4.57 & 4.68 & $+0.11$ & [$-0.11$, $+0.29$] \\

Single pixel
& UTCI & 277
& 2.47 & 2.48 & $+0.01$ & [$-0.05$, $+0.05$] \\

\addlinespace[3pt]

\multicolumn{7}{@{}l}{\textit{Dortmund}} \\
\addlinespace[2pt]

Primary
& $T_{\mathrm{mrt}}$ & 1,145
& 7.87 & 7.59 & $-0.28$ & [$-0.35$, $-0.20$] \\

Primary
& UTCI & 1,145
& 4.01 & 3.91 & $-0.10$ & [$-0.12$, $-0.08$] \\

125-mm globe
& $T_{\mathrm{mrt}}$ & 1,145
& 8.28 & 8.01 & $-0.27$ & [$-0.34$, $-0.19$] \\

Observed meteorology
& UTCI & 1,145
& 2.11 & 2.02 & $-0.09$ & [$-0.11$, $-0.07$] \\

Single pixel
& $T_{\mathrm{mrt}}$ & 1,145
& 8.08 & 7.80 & $-0.27$ & [$-0.35$, $-0.20$] \\

Single pixel
& UTCI & 1,145
& 4.04 & 3.94 & $-0.10$ & [$-0.12$, $-0.08$] \\

\bottomrule
\end{tabularx}

\begin{tablenotes}[flushleft]
\footnotesize
\item \textbf{Notes:} Model values are extracted as medians
within a square window with a nominal half-width of 3~m
around each observation.
Observed meteorology refers to UTCI recalculated from
model-predicted $T_{\mathrm{mrt}}$ and observed air temperature,
relative humidity, and height-adjusted wind speed.
In Panel C, SOLWEIG and SHADE denote SOLWEIG-GPU and
SHADE-UTCI, respectively.
$\Delta$MAE is calculated as
$\mathrm{MAE}_{\mathrm{SHADE}}-\mathrm{MAE}_{\mathrm{SOLWEIG}}$.
The 95\% CIs were estimated from 5,000 paired bootstrap
resamples of clusters (six neighborhood--surface groups
in Phoenix and 21 stations in Dortmund).
Paired differences were calculated before rounding
the individual model MAEs.
\end{tablenotes}

\end{threeparttable}
\end{table}

\clearpage

\begin{table}[htbp]
\centering
\begin{threeparttable}
\caption{\textbf{Dortmund observations and validation settings.}
Dortmund lies outside the training domain.
SOLWEIG-GPU and SHADE-UTCI were evaluated using identical model inputs and observation records.}
\label{tab:dortmund_validation}

\scriptsize
\setlength{\tabcolsep}{3pt}
\renewcommand{\arraystretch}{1.20}

\begin{tabularx}{\linewidth}{
    @{}p{0.30\linewidth}
    >{\raggedright\arraybackslash}X@{}
}
\toprule

\textbf{Component}
& \textbf{Dortmund, Germany} \\

\midrule

Observations
& Biometeorological station network, 25 candidate stations \\

Period
& 30 June--2 July 2025 \\

Model domain
& 21 patches $\times$ 3 days (63 patch-days) \\

Sensor height
& Approximately 3.15--3.5~m \\

Temporal resolution
& Hourly means centered on HH:30; at least nine valid records per hour \\

Matched observations
& 1,145 station-hours across 21 stations \\

$T_{\mathrm{mrt}}$
& Derived from globe temperature; sensitivity analysis using a 125-mm globe diameter \\

Building height
& GlobalBuildingAtlas \\

Canopy height
& Meta--WRI \\

Terrain elevation
& FABDEM \\

Meteorological forcing
& ERA5-Land \\

Time reference
& Central European standard time (UTC+1) \\

Spatial extraction
& Median within a square window with a nominal half-width of 3~m \\

Model receptor height
& 1.1~m \\

Results
& Supplementary Table~\ref{tab:field_results} \\

\bottomrule
\end{tabularx}

\begin{tablenotes}[flushleft]
\footnotesize
\item \textbf{Notes:} Observation sensors were mounted above
the model receptor height for both models.
Observations were retained based on source quality-control
flags and physical-range checks.
Deterministic shadow maps were computed on the fly using
the same algorithm as the cached shadow computation.
\end{tablenotes}

\end{threeparttable}
\end{table}

\clearpage
\begin{table}[htbp]
\centering
\begin{threeparttable}
\caption{\textbf{Thermal prediction errors by measurement group and station.}
MAE values are expressed in $^\circ$C.
Both models were evaluated on identical valid observation records.}
\label{tab:field_sites}

\scriptsize
\setlength{\tabcolsep}{3pt}
\renewcommand{\arraystretch}{1.16}

\begin{tabularx}{\linewidth}{
    @{}p{0.24\linewidth}
    >{\centering\arraybackslash}p{0.05\linewidth}
    *{6}{>{\centering\arraybackslash}X}@{}
}
\toprule

& & \multicolumn{3}{c}{\textbf{$T_{\mathrm{mrt}}$ MAE}}
& \multicolumn{3}{c}{\textbf{UTCI MAE}} \\

\cmidrule(lr){3-5}
\cmidrule(lr){6-8}

\textbf{Group or station}
& \textbf{$n$}
& \textbf{SOLWEIG}
& \textbf{SHADE}
& \textbf{Emulation}
& \textbf{SOLWEIG}
& \textbf{SHADE}
& \textbf{Emulation} \\

\midrule

\multicolumn{8}{@{}l}{
\textbf{Panel A. Phoenix COPE by neighborhood and surface}} \\
\addlinespace[2pt]

Garfield, sidewalk
& 78 & 6.40 & 6.71 & 0.59 & 2.98 & 3.05 & 0.13 \\

Garfield, street
& 41 & 5.63 & 5.94 & 0.66 & 2.65 & 2.73 & 0.15 \\

Maryvale, sidewalk
& 44 & 5.46 & 5.13 & 0.69 & 2.95 & 2.87 & 0.17 \\

Maryvale, street
& 18 & 3.44 & 3.49 & 0.39 & 2.37 & 2.39 & 0.10 \\

Westcliff, sidewalk
& 64 & 2.09 & 2.02 & 0.36 & 1.71 & 1.66 & 0.08 \\

Westcliff, street
& 32 & 1.96 & 2.19 & 0.37 & 1.65 & 1.61 & 0.09 \\

\midrule

\multicolumn{8}{@{}l}{
\textbf{Panel B. Dortmund by station}} \\
\addlinespace[2pt]

DOBBHS
& 65 & 10.89 & 10.36 & 0.55 & 5.16 & 5.01 & 0.16 \\

DOBCLA
& 72 & 10.91 & 10.46 & 0.53 & 5.07 & 4.94 & 0.16 \\

DOBDHS
& 45 & 4.86 & 4.52 & 0.60 & 3.16 & 3.08 & 0.17 \\

DOBDKP
& 53 & 12.83 & 12.51 & 0.57 & 5.56 & 5.40 & 0.17 \\

DOBDOU
& 29 & 6.72 & 6.96 & 0.37 & 2.92 & 2.95 & 0.09 \\

DOBGAS
& 4 & 3.97 & 3.22 & 1.35 & 3.48 & 3.07 & 0.40 \\

DOBHAN
& 59 & 7.84 & 7.70 & 0.59 & 3.60 & 3.52 & 0.17 \\

DOBHBF
& 72 & 6.17 & 6.07 & 0.56 & 4.15 & 4.11 & 0.16 \\

DOBKPW
& 72 & 4.64 & 4.52 & 0.46 & 2.88 & 2.78 & 0.13 \\

DOBMSP
& 72 & 13.93 & 13.51 & 0.59 & 5.58 & 5.41 & 0.17 \\

DOBNOM
& 72 & 12.79 & 12.41 & 0.54 & 5.60 & 5.45 & 0.16 \\

DOBOHS
& 49 & 7.58 & 7.26 & 0.52 & 3.77 & 3.68 & 0.15 \\

DOBPSW
& 17 & 2.92 & 2.01 & 0.95 & 3.06 & 2.77 & 0.30 \\

DOBSBA
& 72 & 7.06 & 6.86 & 0.44 & 3.42 & 3.36 & 0.13 \\

DOBSPS
& 72 & 5.45 & 5.25 & 0.60 & 3.19 & 3.11 & 0.17 \\

DOBWEP
& 72 & 4.63 & 4.18 & 0.48 & 3.04 & 2.90 & 0.14 \\

DOBWFH
& 71 & 8.40 & 8.20 & 0.56 & 4.29 & 4.23 & 0.16 \\

DOBWFP
& 69 & 3.75 & 3.45 & 0.66 & 2.73 & 2.65 & 0.19 \\

DODBOL
& 25 & 10.21 & 10.36 & 0.47 & 3.99 & 3.99 & 0.13 \\

DODFRP
& 67 & 5.69 & 5.52 & 0.61 & 3.56 & 3.53 & 0.18 \\

DODPHX
& 16 & 6.03 & 5.76 & 0.56 & 4.06 & 3.97 & 0.16 \\

\bottomrule
\end{tabularx}

\begin{tablenotes}[flushleft]
\footnotesize
\item \textbf{Notes:} SOLWEIG and SHADE denote the MAE
of SOLWEIG-GPU and SHADE-UTCI against field observations,
respectively. Emulation denotes the MAE of SHADE-UTCI
against SOLWEIG-GPU at the same observation locations
and times. Model values were extracted as medians within
a square window with a nominal half-width of 3~m.
$n$ denotes the number of matched observation records.
Station DOBGAS contains only four valid records.
\end{tablenotes}

\end{threeparttable}
\end{table}

\clearpage

\begin{table}[htbp]
\centering
\begin{threeparttable}
\caption{\textbf{Design and configuration of the paired urban morphology intervention experiments.}}
\label{tab:intervention_design}

\scriptsize
\setlength{\tabcolsep}{3pt}
\renewcommand{\arraystretch}{1.16}

\begin{tabularx}{\linewidth}{
    @{}p{0.30\linewidth}
    >{\raggedright\arraybackslash}X@{}
}
\toprule

\textbf{Component}
& \textbf{Configuration} \\

\midrule

\multicolumn{2}{@{}l}{\textbf{Panel A. Simulation configuration}} \\
\addlinespace[2pt]

Simulation domains
& Nine tiles, one per city, selected from spatially held-out locations \\

Tile size
& $3,000\times3,000$-pixel core with a 200-pixel buffer on each side \\

Simulation period
& One warm-season date in 2020 per tile; 24 hourly conditions \\

Intervention locations
& 2--7 edits per tile; 50 edits in total \\

Evaluation samples
& 58 prediction patches containing edited pixels and 106
neighboring patches whose $896\times896$-pixel morphology
context contained an edit; 3,936 evaluated patch-hours
(164 patches $\times$ 24~h) \\

Reference baseline
& Archived SOLWEIG-GPU outputs; unedited simulations
reproduced all nine reference variables exactly \\

\midrule

\multicolumn{2}{@{}l}{\textbf{Panel B. Intervention design}} \\
\addlinespace[2pt]

Tree addition ($n=13$)
& Street-tree rows, clusters, or scattered trees;
tree height of 4--25~m and crown diameter of 3--16~m \\

Tree removal ($n=7$)
& Removal of 30--100\% of canopy within circular areas
of 10--40~m in patches with at least 3\% canopy cover \\

Building addition ($n=9$)
& One or two rectangular buildings with side lengths
of 10--60~m and heights sampled from existing buildings
within the same tile \\

Building removal ($n=6$)
& Removal of one to three existing buildings with
footprint areas of 30--5,000~m$^2$ \\

Building-height adjustment ($n=8$)
& Heights of one to three existing buildings scaled
by factors of 0.5--2.0, with a minimum change of 20\% \\

Combined building and street-tree addition ($n=7$)
& Addition of one building and an adjacent street-tree row \\

\midrule

\multicolumn{2}{@{}l}{\textbf{Panel C. Evaluation protocol}} \\
\addlinespace[2pt]

Distance bands from edits
& Edited pixels; 0--10, 10--30, 30--100,
100--200, and 200--512~m \\

Response magnitude
& Least-squares regression slope through the origin,
pixel-level correlation, and MAE of thermal changes \\

Directional agreement
& Fractions of pixels with the same direction, opposite
direction, or negligible response
($|\Delta|\leq0.05$~$^\circ$C), among pixels with an absolute
simulated change greater than 0.1~$^\circ$C \\

Extent of simulated effects
& Mean absolute UTCI change below 0.02~$^\circ$C
within the 30--100~m distance band and approaching
zero beyond 100~m \\

Uncertainty estimation
& 2,000 bootstrap resamples of the nine simulation tiles \\

Detailed results
& Supplementary Tables~\ref{tab:intervention_results}
and \ref{tab:intervention_direction} \\

\bottomrule
\end{tabularx}

\begin{tablenotes}[flushleft]
\footnotesize
\item \textbf{Notes:} Tiles were selected from spatially
held-out test blocks in the eight development cities and
independent evaluation locations in New York City.
Among interior tiles with complete buffered simulation
domains, the tile with the most test patches on the
selected date was retained. The three archive dates were
rotated across cities. Edited locations were separated
by at least two patch positions, with edits placed at
least 16~m inside each patch boundary. Terrain elevation
and meteorological forcing remained unchanged between
baseline and edited configurations.
Added street trees were positioned 3--8~m from buildings
at 6--10-m spacing. Tree clusters contained 5--20 trees,
and scattered configurations contained 5--15 trees.
Tree crowns were copied from existing vegetation or
generated parametrically, with crown diameters of
40--80\% of tree height.
Overlapping archived patches resulted in 61 patches
containing edited pixels, of which 58 passed the benchmark
quality checks. Pixel-level metrics were evaluated using
these 58 patches and 106 neighboring patches whose morphology
context contained an edit. Patch-level metrics were restricted
to the 58 patches containing edited pixels.
\end{tablenotes}

\end{threeparttable}
\end{table}

\clearpage
\begin{table}[htbp]
\centering
\begin{threeparttable}
\caption{\textbf{Thermal response fidelity across urban design interventions.}
Daytime UTCI changes were evaluated using paired baseline and edited
simulations (Supplementary Table~\ref{tab:intervention_design}).
Temperature changes and errors are expressed in $^\circ$C.}
\label{tab:intervention_results}

\scriptsize
\setlength{\tabcolsep}{2pt}
\renewcommand{\arraystretch}{1.16}

\begin{tabularx}{\linewidth}{
    @{}p{0.15\linewidth}
    >{\centering\arraybackslash}p{0.08\linewidth}
    >{\centering\arraybackslash}p{0.10\linewidth}
    *{3}{>{\centering\arraybackslash}X}
    >{\centering\arraybackslash}p{0.13\linewidth}
    *{3}{>{\centering\arraybackslash}X}@{}
}
\toprule

\multicolumn{10}{@{}l}{
\textbf{Panel A. SHADE-UTCI responses by intervention type and distance}} \\
\addlinespace[2pt]

\textbf{Intervention}
& \textbf{Band}
& \makecell{\textbf{Pixel-}\\\textbf{hours}}
& \makecell{\textbf{SOLWEIG}\\$\boldsymbol{\Delta}$}
& \makecell{\textbf{SHADE}\\$\boldsymbol{\Delta}$}
& \textbf{Slope}
& \textbf{95\% CI}
& \makecell{\textbf{Same}\\\textbf{sign}}
& \textbf{$r$}
& \makecell{$\boldsymbol{\Delta}$\\\textbf{MAE}} \\

\midrule

Tree addition
& Edited & 183,042
& $-2.289$ & $-2.545$
& 1.04 & [1.03, 1.05] & 0.969 & 0.99 & 0.324 \\

& 0--10 & 808,180
& $-0.723$ & $-0.771$
& 1.02 & [1.00, 1.02] & 0.978 & 0.99 & 0.108 \\

& 10--30 & 2,764,532
& $-0.128$ & $-0.134$
& 1.00 & [0.99, 1.01] & 0.992 & 0.99 & 0.027 \\

& 30--100 & 17,001,436
& $-0.015$ & $-0.014$
& 1.00 & [0.98, 1.01] & 0.994 & 0.99 & 0.010 \\

\addlinespace[3pt]

Tree removal
& Edited & 3,589,376
& 3.912 & 3.922
& 1.00 & [1.00, 1.00] & 0.999 & 1.00 & 0.114 \\

& 0--10 & 5,428,999
& 0.634 & 0.647
& 0.98 & [0.97, 1.00] & 0.997 & 0.98 & 0.099 \\

& 10--30 & 6,106,613
& 0.102 & 0.103
& 0.94 & [0.92, 0.96] & 0.992 & 0.94 & 0.036 \\

& 30--100 & 11,333,958
& 0.012 & 0.011
& 0.87 & [0.76, 0.92] & 0.980 & 0.89 & 0.012 \\

\addlinespace[3pt]

Building addition
& 0--10 & 327,668
& $-0.739$ & $-0.737$
& 0.99 & [0.99, 1.00] & 0.986 & 1.00 & 0.078 \\

& 10--30 & 964,210
& $-0.104$ & $-0.103$
& 1.00 & [0.97, 1.00] & 0.992 & 1.00 & 0.031 \\

& 30--100 & 6,774,582
& $-0.007$ & $-0.006$
& 0.96 & [0.91, 1.00] & 0.969 & 0.98 & 0.009 \\

\addlinespace[3pt]

Building removal
& 0--10 & 147,176
& 0.704 & 0.704
& 0.99 & [0.99, 0.99] & 0.992 & 1.00 & 0.063 \\

& 10--30 & 474,948
& 0.072 & 0.076
& 0.98 & [0.98, 1.00] & 0.993 & 0.99 & 0.024 \\

& 30--100 & 3,150,591
& 0.005 & 0.005
& 0.93 & [0.83, 0.98] & 0.983 & 0.96 & 0.005 \\

\addlinespace[3pt]

Building-height adjustment
& 0--10 & 180,321
& $-0.093$ & $-0.102$
& 0.95 & [0.90, 0.99] & 0.953 & 0.97 & 0.051 \\

& 10--30 & 628,526
& $-0.013$ & $-0.013$
& 0.85 & [0.64, 0.98] & 0.986 & 0.90 & 0.014 \\

& 30--100 & 4,647,572
& $-0.0004$ & $-0.0004$
& 0.85 & [0.42, 0.95] & 0.906 & 0.91 & 0.002 \\

\midrule
\end{tabularx}

\begin{tabularx}{\linewidth}{
    @{}p{0.24\linewidth}
    *{8}{>{\centering\arraybackslash}X}@{}
}

\multicolumn{9}{@{}l}{
\textbf{Panel B. Response fidelity across benchmark architectures}} \\
\addlinespace[2pt]

& \multicolumn{4}{c}{\textbf{Pixel-level metrics}}
& \multicolumn{2}{c}{\textbf{Patch-level metrics}}
& \multicolumn{2}{c}{\textbf{UTCI MAE}} \\

\cmidrule(lr){2-5}
\cmidrule(lr){6-7}
\cmidrule(lr){8-9}

\textbf{Model}
& \textbf{Slope}
& \makecell{\textbf{Same}\\\textbf{sign}}
& \makecell{\textbf{Opposite}\\\textbf{sign}}
& \makecell{\textbf{Spurious}\\\textbf{change}}
& \textbf{Slope}
& $\boldsymbol{\rho}$
& \textbf{Baseline}
& \textbf{Edited} \\

\midrule

Standard U-Net
& 0.97 & 0.973 & 0.015 & 0.028
& 0.99 & 1.00 & 0.160 & 0.165 \\

Swin-style U-Net
& 0.98 & 0.982 & 0.010 & 0.017
& 1.01 & 1.00 & 0.147 & 0.151 \\

Briegel et al.\ U-Net
& 0.93 & 0.963 & 0.019 & 0.005
& 0.96 & 0.99 & 0.313 & 0.319 \\

Per-pixel MLP + shadow
& 0.96 & 0.557 & 0.003 & 0.001
& 0.88 & 0.99 & 0.241 & 0.243 \\

U-Net + shadow
& 1.00 & 0.982 & 0.006 & 0.026
& 1.01 & 1.00 & 0.114 & 0.115 \\

HSA + single decoder
& 0.97 & 0.985 & 0.009 & 0.019
& 1.02 & 1.00 & 0.123 & 0.126 \\

HSA + dual decoder
& 0.97 & 0.983 & 0.011 & 0.015
& 1.00 & 1.00 & 0.115 & 0.118 \\

HSA + dual decoder + shadow
& 1.01 & 0.991 & 0.004 & 0.008
& 1.03 & 1.00 & 0.073 & 0.074 \\

\addlinespace[3pt]

\textbf{SHADE-UTCI}
& 1.00 & 0.996 & 0.002 & 0.008
& 1.01 & 1.00 & 0.075 & 0.075 \\

\bottomrule
\end{tabularx}

\begin{tablenotes}[flushleft]
\footnotesize
\item \textbf{Notes:} Distance bands are expressed in meters.
$\Delta$ denotes the mean daytime UTCI change
(edited minus baseline).
SOLWEIG and SHADE denote SOLWEIG-GPU and SHADE-UTCI,
respectively. Slope is the least-squares regression slope
through the origin of emulated against simulated changes.
The 95\% CIs were estimated from 2,000 bootstrap resamples
of the nine simulation tiles.
$r$ denotes pixel-level correlation, and $\rho$ denotes
Spearman's rank correlation.
Pixel-level metrics include the 58 patches containing edited
pixels and 106 neighboring patches whose morphology context
contained an edit.
Pixel-level slopes and directional agreement in Panel B
were evaluated within 10~m of the edits.
Spurious changes were defined as absolute emulated UTCI
changes greater than 0.1~$^\circ$C where absolute simulated
changes were at most 0.05~$^\circ$C. The spurious-change
fraction was calculated among daytime pixel-hours meeting
the latter criterion within 10--100~m of the edits.
Patch-level metrics use the daytime mean change over each
of the 58 patches containing edited pixels.
Within 30~m of the edits (Fig.~\ref{fig:intervention}b),
the SHADE-UTCI response slope was 1.03 and
rank correlation was 1.00.
For SHADE-UTCI, city-level patch slopes ranged from
0.98 to 1.11 and rank correlations from 0.97 to 1.00.
The New York City slope was 1.11 across 11 patches.
For added trees, the $T_{\mathrm{mrt}}$ response at edited
pixels had a slope of 1.04 and change MAE of
1.30~$^\circ$C.
Low spurious-change fractions of the Briegel et al.\ U-Net and the per-pixel MLP reflect weak responses beyond 10~m rather than accurate ones.
\end{tablenotes}

\end{threeparttable}
\end{table}

\clearpage

\begin{table}[htbp]
\centering
\begin{threeparttable}
\caption{\textbf{Directional agreement of thermal responses to urban design interventions.}
Values represent the fractions of affected pixel-hours with
the same direction, opposite direction, or negligible response,
reported in that order.}
\label{tab:intervention_direction}

\scriptsize
\setlength{\tabcolsep}{3pt}
\renewcommand{\arraystretch}{1.20}

\begin{tabularx}{\linewidth}{
    @{}p{0.18\linewidth}
    >{\centering\arraybackslash}p{0.09\linewidth}
    *{4}{>{\centering\arraybackslash}X}@{}
}
\toprule

\textbf{Intervention}
& \makecell{\textbf{Band}\\\textbf{(m)}}
& \makecell{\textbf{Standard}\\\textbf{U-Net}}
& \makecell{\textbf{Per-pixel MLP}\\\textbf{+ shadow}}
& \makecell{\textbf{HSA + dual}\\\textbf{decoder + shadow}}
& \textbf{SHADE-UTCI} \\

\midrule

Tree addition
& Edited
& 0.917 / 0.063 / 0.026
& 0.887 / 0.083 / 0.025
& 0.967 / 0.017 / 0.028
& 0.969 / 0.019 / 0.022 \\

& 0--10
& 0.863 / 0.089 / 0.066
& 0.349 / 0.008 / 0.647
& 0.903 / 0.053 / 0.064
& 0.978 / 0.008 / 0.032 \\

& 10--30
& 0.939 / 0.023 / 0.081
& 0.246 / 0.000 / 0.758
& 0.969 / 0.007 / 0.057
& 0.992 / 0.001 / 0.034 \\

\addlinespace[3pt]

Tree removal
& 0--10
& 0.970 / 0.016 / 0.031
& 0.206 / 0.002 / 0.794
& 0.996 / 0.001 / 0.013
& 0.997 / 0.001 / 0.012 \\

& 10--30
& 0.948 / 0.022 / 0.088
& 0.101 / 0.000 / 0.899
& 0.991 / 0.001 / 0.043
& 0.992 / 0.001 / 0.054 \\

\addlinespace[3pt]

Building addition
& 0--10
& 0.947 / 0.029 / 0.040
& 0.281 / 0.012 / 0.710
& 0.982 / 0.006 / 0.027
& 0.986 / 0.004 / 0.024 \\

\addlinespace[3pt]

Building removal
& 0--10
& 0.975 / 0.010 / 0.032
& 0.357 / 0.007 / 0.647
& 0.992 / 0.002 / 0.019
& 0.992 / 0.002 / 0.019 \\

\addlinespace[3pt]

Building-height adjustment
& 0--10
& 0.938 / 0.021 / 0.143
& 0.280 / 0.003 / 0.722
& 0.968 / 0.007 / 0.094
& 0.953 / 0.008 / 0.169 \\

& 10--30
& 0.963 / 0.006 / 0.238
& 0.324 / 0.000 / 0.681
& 0.985 / 0.002 / 0.174
& 0.986 / 0.002 / 0.186 \\

\midrule

\multicolumn{6}{@{}l}{
\textbf{Summary of incorrect warming}} \\
\addlinespace[2pt]

\multicolumn{2}{@{}l}{Incorrect warming fraction}
& 0.006 & 0.000 & 0.003 & 0.000 \\

\bottomrule
\end{tabularx}

\begin{tablenotes}[flushleft]
\footnotesize
\item \textbf{Notes:} Directional agreement was evaluated among daytime
pixel-hours with an absolute SOLWEIG-GPU-simulated UTCI
change greater than 0.1~$^\circ$C, including both edited
and neighboring patches.
Same direction denotes an emulated change with the same sign
as the simulated change.
Opposite direction denotes an emulated change with the
opposite sign and a magnitude greater than 0.1~$^\circ$C.
Negligible response denotes an absolute emulated change
of at most 0.05~$^\circ$C.
Same-direction and negligible-response sets can overlap;
the three fractions therefore do not necessarily sum to one.
Incorrect warming denotes an emulated warming greater than
0.1~$^\circ$C where SOLWEIG-GPU simulates cooling greater
than 0.1~$^\circ$C in magnitude. 
Summary response metrics for all nine benchmark models are reported in Supplementary Table~\ref{tab:intervention_results}, Panel B. At edited pixels of added trees, the Swin-style U-Net predicted a mean UTCI change of $-3.18$~$^\circ$C (SOLWEIG-GPU, $-2.29$~$^\circ$C), with 4.7\% of affected pixels changing in the opposite direction, and its response slopes for building-height adjustment were 0.63--0.69. At 10--30~m from the edits, the response slopes of the Briegel et al.\ U-Net were 0.11--0.33, and 64--67\% of affected pixels showed a negligible response.
\end{tablenotes}

\end{threeparttable}
\end{table}

\clearpage
\begin{table}[htbp]
\centering
\begin{threeparttable}
\caption{\textbf{Computational performance of SOLWEIG-GPU and SHADE-UTCI.}
Runtime per tile-day for 24 hourly predictions over a
$3,000\times3,000$-pixel tile core, evaluated on three of
the nine intervention tiles (Boston, Phoenix, and Seattle)
on a single NVIDIA RTX 5880 Ada Generation GPU.}
\label{tab:runtime}

\scriptsize
\setlength{\tabcolsep}{3pt}
\renewcommand{\arraystretch}{1.20}

\begin{tabularx}{\linewidth}{
    @{}p{0.17\linewidth}
    >{\raggedright\arraybackslash}X
    >{\centering\arraybackslash}p{0.07\linewidth}
    >{\centering\arraybackslash}p{0.13\linewidth}
    >{\centering\arraybackslash}p{0.21\linewidth}
    >{\centering\arraybackslash}p{0.10\linewidth}@{}
}
\toprule

\textbf{Model}
& \textbf{Computational stage}
& \textbf{Runs}
& \makecell{\textbf{Mean}\\\textbf{(s)}}
& \makecell{\textbf{Range}\\\textbf{(s)}}
& \makecell{\textbf{Share}\\\textbf{(\%)}} \\

\midrule

SOLWEIG-GPU
& Wall height and aspect (CPU) & 3 & 381.5 & 314.1--449.8 & 37.6 \\
& GPU computation & 3 & 448.9 & 225.9--692.5 & 44.2 \\
& Input and output & 3 & 171.3 & 147.4--212.1 & 16.9 \\
& Other & 3 & 14.2 & 12.7--15.2 & 1.4 \\
& \textbf{Total} & 3 & \textbf{1,015.9} & 773.5--1,233.3 & 100 \\

\midrule

SHADE-UTCI
& Deterministic shadow computation & 9 & 16.8 & 9.7--22.7 & 36.6 \\
& Static encoder & 9 & 0.24 & 0.16--0.34 & 0.5 \\
& Hourly inference & 9 & 8.4 & 5.9--11.3 & 18.3 \\
& Input and output & 9 & 20.5 & 16.3--25.5 & 44.6 \\
& \textbf{Total} & 9 & \textbf{46.0} & 33.7--59.9 & 100 \\
\midrule
\multicolumn{3}{l}{Speedup, end to end} & 22.1 & & \\
\multicolumn{3}{l}{Speedup, excluding SOLWEIG-GPU wall preprocessing} & 13.8 & & \\
\multicolumn{3}{l}{Speedup, GPU computation vs.\ SHADE-UTCI computation} & 17.6 & & \\

\bottomrule
\end{tabularx}

\begin{tablenotes}[flushleft]
\footnotesize
\item \textbf{Notes:} SOLWEIG-GPU was run once on the baseline
configuration of each timed tile, with a buffered
$3,400\times3,400$-pixel domain, and its runtime was recorded by stage
with GPU synchronization at each stage boundary.
GPU computation comprises sky view factor, hourly radiation, and UTCI
calculations; input and output comprise reading of meteorological
forcing and writing of the nine output fields.
SHADE-UTCI was run three times on the baseline tile-day of the same tiles.
Its stage-specific runtimes were normalized by area to the
full $3,000\times3,000$-pixel tile core.
Runtime ranges were calculated separately for each stage
and therefore do not sum to the total runtime range.
The end-to-end speedup is the ratio of mean SOLWEIG-GPU
runtime to mean area-normalized SHADE-UTCI runtime.
The last speedup compares SOLWEIG-GPU GPU computation with
SHADE-UTCI runtime excluding input and output.
\end{tablenotes}

\end{threeparttable}
\end{table}

\clearpage

\begin{table}[htbp]
\centering
\begin{threeparttable}
\caption{\textbf{Configuration and deployment validation of the Shadeprint web application.}}
\label{tab:shadeprint_config}

\scriptsize
\setlength{\tabcolsep}{3pt}
\renewcommand{\arraystretch}{1.16}

\begin{tabularx}{\linewidth}{
    @{}p{0.30\linewidth}
    >{\raggedright\arraybackslash}X@{}
}
\toprule

\textbf{Component}
& \textbf{Configuration} \\

\midrule

\multicolumn{2}{@{}l}{\textbf{Panel A. Model deployment}} \\
\addlinespace[2pt]

Model
& SHADE-UTCI exported to ONNX \\

Numerical precision
& 16-bit weight storage and 32-bit computation \\

Model file size
& 43.2~MB \\

Export precision
& Maximum differences from the 32-bit ONNX export:
0.021~$^\circ$C for UTCI and 0.088~$^\circ$C for
$T_{\mathrm{mrt}}$ \\

Inference runtime
& ONNX Runtime Web; WebGPU with CPU fallback \\

Web interface
& React, TypeScript, MapLibre GL JS, and deck.gl \\

\midrule

\multicolumn{2}{@{}l}{\textbf{Panel B. Application configuration}} \\
\addlinespace[2pt]

Building data
& Overture Maps \\

Tree canopy data
& Meta--WRI canopy height map \\

Meteorological forcing
& Open-Meteo forecasts or historical reanalysis \\

Spatial resolution
& 2-m grid \\

Prediction patch
& $512\times512$ pixels with an $896\times896$-pixel
morphology context \\

Maximum study area
& 6~km$^2$ \\

Spatial tiling
& Overlapping prediction patches blended across
a 64-m overlap using linear weights \\

Urban design interventions
& Buildings, trees, and shading structures;
shading structures are represented in the canopy
height raster at roof elevation \\

Pedestrian route evaluation
& Comparison of modeled UTCI along alternative
walking routes \\

Air temperature sensitivity
& Fixed air temperature increases of 1.5, 2, or
3~$^\circ$C, with other meteorological inputs
held constant \\

Output formats
& GeoTIFF, CSV, and one-page reports \\

\midrule

\multicolumn{2}{@{}l}{\textbf{Panel C. Deployment validation against SOLWEIG-GPU}} \\
\addlinespace[2pt]

Validation site and date
& Boulevard Oaks, Houston, Texas; 18 August 2025 \\

Validation domain
& Open-ground pixel-hours within the 0.50~km$^2$
study area at 2-m resolution across 23 hourly intervals \\

UTCI MAE
& 0.20~$^\circ$C \\

Daytime UTCI MAE
& 0.31~$^\circ$C \\

UTCI correlation
& 0.996 \\

Intervention-induced change MAE
& 0.56~$^\circ$C \\

Intervention response slope
& 0.86 \\

Intervention response correlation
& 0.91 \\

Maximum UTCI reduction
& 6.0~$^\circ$C (Shadeprint);
6.1~$^\circ$C (SOLWEIG-GPU) \\

\bottomrule
\end{tabularx}

\begin{tablenotes}[flushleft]
\footnotesize
\item \textbf{Notes:} Shadeprint uses different input data
sources and spatial resolution from the training simulations.
Deployment validation was conducted for one site and one day
using SOLWEIG-GPU at 2-m resolution with identical input
rasters and meteorological forcing.
Intervention response metrics were calculated over pixels
where either model predicted an absolute UTCI change of
at least 0.5~$^\circ$C.
\end{tablenotes}

\end{threeparttable}
\end{table}

\clearpage

\begin{table}[htbp]
\centering
\begin{threeparttable}
\caption{\textbf{Urban morphology datasets used for SOLWEIG-GPU simulations and SHADE-UTCI development.}}
\label{tab:urban_morphology_sources}

\scriptsize
\setlength{\tabcolsep}{3pt}
\renewcommand{\arraystretch}{1.16}

\begin{tabularx}{\linewidth}{
    @{}p{0.17\linewidth}
    p{0.23\linewidth}
    >{\centering\arraybackslash}p{0.12\linewidth}
    >{\raggedright\arraybackslash}X
    p{0.14\linewidth}@{}
}
\toprule

\textbf{Input variable}
& \textbf{Dataset}
& \makecell{\textbf{Native}\\\textbf{resolution}}
& \textbf{Source imagery and acquisition period}
& \textbf{Reference} \\

\midrule

Building height
& GlobalBuildingAtlas
& 3~m
& Primarily PlanetScope imagery from 2019,
supplemented by imagery from 2018
& Zhu et al.\ \cite{zhu2025globalbuildingatlas} \\

\addlinespace[3pt]

Tree canopy height
& Meta--WRI High Resolution Canopy Height Maps
& $\sim$1~m
& Imagery from 2009--2020, with approximately
80\% acquired during 2018--2020
& Tolan et al.\ \cite{tolan2024very} \\

\addlinespace[3pt]

Terrain elevation (US cities)
& USGS 3DEP 1/3-arc-second DEM
& $\sim$10~m
& Acquisition dates vary by source elevation survey
& USGS \cite{us20193d} \\

\addlinespace[3pt]

Terrain elevation (Dortmund)
& FABDEM V1-2
& $\sim$30~m
& Derived from Copernicus GLO-30 DEM,
based on TanDEM-X acquisitions during 2011--2015
& Hawker et al.\ \cite{hawker202230} \\

\bottomrule
\end{tabularx}

\begin{tablenotes}[flushleft]
\footnotesize
\item \textbf{Notes:} Native resolution refers to the
spatial resolution of each source product.
All morphology datasets were aligned to a common
1-m spatial grid within each study city.
Building height above ground was calculated as
$\max(\texttt{Building\_DSM}-\mathrm{DEM},0)$
within the common valid domain.
Tree canopy height was represented relative to local
ground elevation.
Source data acquisition periods are distinct from
the simulation dates.
\end{tablenotes}

\end{threeparttable}
\end{table}

\clearpage
\begin{table}[htbp]
\centering
\begin{threeparttable}
\caption{\textbf{SOLWEIG-GPU simulation parameters and model configuration.}
Consistent radiative, vegetation, and surface temperature
parameters were applied across all study cities.}
\label{tab:solweig_parameters}

\scriptsize
\setlength{\tabcolsep}{3pt}
\renewcommand{\arraystretch}{1.16}

\begin{tabularx}{\linewidth}{
    @{}>{\raggedright\arraybackslash}X
    p{0.29\linewidth}
    >{\centering\arraybackslash}p{0.10\linewidth}
    >{\centering\arraybackslash}p{0.13\linewidth}@{}
}
\toprule

\textbf{Parameter}
& \textbf{Model variable}
& \textbf{Value}
& \textbf{Unit} \\

\midrule

\multicolumn{4}{@{}l}{
\textbf{Panel A. Radiation and vegetation parameters}} \\
\addlinespace[2pt]

Pedestrian receptor height
& \texttt{sensorheight}
& 1.1 & m \\

Building wall albedo
& \texttt{albedo\_b}
& 0.20 & -- \\

Ground albedo
& \texttt{albedo\_g}
& 0.15 & -- \\

Building wall emissivity
& \texttt{ewall}
& 0.90 & -- \\

Ground emissivity
& \texttt{eground}
& 0.95 & -- \\

Human shortwave absorptivity
& \texttt{absK}
& 0.70 & -- \\

Human longwave absorptivity
& \texttt{absL}
& 0.95 & -- \\

\addlinespace[2pt]

Lateral angular factor
& \texttt{Fside}
& 0.22 & -- \\

Upper/lower angular factor
& \texttt{Fup}
& 0.06 & -- \\

Cylindrical angular factor
& \texttt{Fcyl}
& 0.28 & -- \\

Cylindrical receptor representation
& \texttt{cyl}
& 1 & Boolean \\

\addlinespace[2pt]

Leaf-on vegetation transmissivity
& \texttt{transVeg}
& 0.03 & -- \\

Leaf-off vegetation transmissivity
& \texttt{psi} (leaf-off)
& 0.50 & -- \\

Leaf-on start day
& \texttt{firstdayleaf}
& 97 & Day of year \\

Leaf-on end day
& \texttt{lastdayleaf}
& 300 & Day of year \\

Trunk-height fraction of canopy height
& --
& 0.25 & -- \\

\midrule

\multicolumn{4}{@{}l}{
\textbf{Panel B. Surface temperature and simulation settings}} \\
\addlinespace[2pt]

Ground temperature coefficient
& \texttt{TgK}
& 0.37 & $^\circ$C\,deg$^{-1}$ \\

Ground temperature offset
& \texttt{Tstart}
& $-3.41$ & $^\circ$C \\

Wall temperature coefficient
& \texttt{TgK\_wall}
& 0.37 & $^\circ$C\,deg$^{-1}$ \\

Wall temperature offset
& \texttt{Tstart\_wall}
& $-3.41$ & $^\circ$C \\

Ground temperature timing parameter
& \texttt{TmaxLST}
& 15 & h \\

Wall temperature timing parameter
& \texttt{TmaxLST\_wall}
& 15 & h \\

\addlinespace[2pt]

Anisotropic sky radiation
& \texttt{anisotropic\_sky}
& 1 & Boolean \\

Sky patch configuration
& \texttt{patch\_option}
& 2 & Model option \\

Global-only shortwave input
& \texttt{onlyglobal}
& 0 & Boolean \\

Sky emissivity correction
& \texttt{elvis}
& 0 & Boolean \\

Land cover material raster
& \texttt{landcover\_filename}
& None & -- \\

\addlinespace[2pt]

UTCI wind speed lower bound
& --
& 0.5 & m\,s$^{-1}$ \\

UTCI wind speed upper bound
& --
& 17 & m\,s$^{-1}$ \\

Building output mask threshold
& Building height above ground
& 2 & m \\

\addlinespace[2pt]

Simulation core size
& \texttt{TILE\_SIZE}
& 3,000 & Pixels/side \\

Computational buffer
& \texttt{SIMULATION\_BUFFER}
& 200 & Pixels/side \\

Temporal interval
& --
& 1 & h \\

Simulation hours
& --
& 24 & Hours/day \\

\bottomrule
\end{tabularx}

\begin{tablenotes}[flushleft]
\footnotesize
\item \textbf{Notes:} Parameters correspond to the
SOLWEIG-GPU implementation used to generate the reference
simulation dataset. Ground and wall temperature amplitudes
follow the implemented relationship
$T_{\mathrm{amp}}=T_g^K\alpha_{\max}+T_{\mathrm{start}}$,
where $\alpha_{\max}$ is expressed in degrees.
All selected simulation dates fall within the leaf-on period.
The \texttt{onlyglobal} setting is specified at the solver call.
Daily surface temperature states were initialized at the
beginning of each simulation day and updated sequentially,
without a preceding-day spin-up period.
Building output masking excludes target pixels while
retaining building geometry in the simulation and emulator inputs.
Wind speed bounds apply to the UTCI calculation.
Boolean values indicate enabled (1) or disabled (0) settings.
Dashes indicate dimensionless quantities or parameters
without a corresponding named model variable, as applicable.
\end{tablenotes}

\end{threeparttable}
\end{table}

\clearpage
\begin{table}[htbp]
\centering
\begin{threeparttable}
\caption{\textbf{Multi-city simulation dataset and spatial partitioning.}
Panel A reports patch-hour counts and retained spatial locations
in the complete indexed dataset. Panel B lists the simulation dates.}
\label{tab:multicity_dataset}

\scriptsize
\setlength{\tabcolsep}{3pt}
\renewcommand{\arraystretch}{1.16}

\begin{tabularx}{\linewidth}{
    @{}p{0.22\linewidth}
    *{5}{>{\centering\arraybackslash}X}@{}
}
\toprule

\multicolumn{6}{@{}l}{\textbf{Panel A. Dataset composition by city}} \\
\addlinespace[2pt]

\textbf{City}
& \textbf{Training}
& \textbf{Validation}
& \makecell{\textbf{Internal}\\\textbf{test}}
& \makecell{\textbf{External}\\\textbf{test}}
& \textbf{Locations} \\

\midrule

Boston
& 14,184 & 1,800 & 1,728 & -- & 246 \\

Chicago
& 86,400 & 10,800 & 10,800 & -- & 1,500 \\

Denver
& 56,520 & 7,056 & 7,056 & -- & 981 \\

Houston
& 216,288 & 27,000 & 27,000 & -- & 3,754 \\

Los Angeles
& 177,480 & 22,176 & 22,176 & -- & 3,081 \\

Miami
& 7,992 & 1,152 & 1,080 & -- & 142 \\

Phoenix
& 198,792 & 24,840 & 24,840 & -- & 3,451 \\

Seattle
& 22,680 & 2,592 & 2,808 & -- & 390 \\

\midrule

\textbf{Eight-city total}
& \textbf{780,336}
& \textbf{97,416}
& \textbf{97,488}
& --
& \textbf{13,545} \\

\addlinespace[3pt]

New York City
& -- & -- & -- & 138,024 & 1,917 \\

\midrule
\end{tabularx}

\begin{tabularx}{\linewidth}{
    @{}p{0.22\linewidth}
    *{3}{>{\centering\arraybackslash}X}@{}
}

\multicolumn{4}{@{}l}{\textbf{Panel B. Simulation dates in 2020}} \\
\addlinespace[2pt]

\textbf{City}
& \textbf{Date 1}
& \textbf{Date 2}
& \textbf{Date 3} \\

\midrule

Boston
& 21 July & 25 July & 3 September \\

Chicago
& 18 June & 25 July & 3 September \\

Denver
& 20 July & 25 July & 3 September \\

Houston
& 22 July & 25 July & 3 September \\

Los Angeles
& 21 July & 25 July & 3 September \\

Miami
& 24 June & 27 July & 1 September \\

Phoenix
& 22 June & 22 July & 3 September \\

Seattle
& 22 June & 20 July & 1 September \\

\addlinespace[3pt]

New York City
& 21 July & 25 July & 3 September \\

\bottomrule
\end{tabularx}

\begin{tablenotes}[flushleft]
\footnotesize
\item \textbf{Notes:} Counts in the training, validation,
and test partitions represent $512\times512$-pixel
patch-hours. Each retained spatial location contributes
72 patch-hours across three dates and 24 hourly intervals
per date.
The eight-city dataset contains 10,838 training,
1,353 validation, and 1,354 internal-test locations.
Spatial partitioning targeted approximately 80\%, 10\%,
and 10\% of eligible locations using whole 6,000-pixel blocks.
Complete $896\times896$-pixel morphology contexts were
contained within their assigned blocks, and all dates and
hours from each location remained in the same partition.
New York City was reserved for independent evaluation.
The benchmark training and validation subsets were
selected from these partitions
(Supplementary Table~\ref{tab:benchmark_subset}).
All simulation times follow local standard time.
Dashes indicate partitions not applicable to the city.
\end{tablenotes}

\end{threeparttable}
\end{table}

\clearpage
\begin{table}[htbp]
\centering
\begin{threeparttable}
\caption{\textbf{Eight-city benchmark subset used for model training and evaluation.}
Counts are reported for the full dataset partitions and the selected
benchmark subsets.}
\label{tab:benchmark_subset}

\scriptsize
\setlength{\tabcolsep}{3pt}
\renewcommand{\arraystretch}{1.16}

\begin{tabularx}{\linewidth}{
    @{}p{0.25\linewidth}
    *{5}{>{\centering\arraybackslash}X}@{}
}
\toprule

& \multicolumn{2}{c}{\textbf{Training}}
& \multicolumn{2}{c}{\textbf{Validation}}
& \textbf{Test} \\

\cmidrule(lr){2-3}
\cmidrule(lr){4-5}
\cmidrule(lr){6-6}

\textbf{City}
& \textbf{Full}
& \textbf{Benchmark}
& \textbf{Full}
& \textbf{Benchmark}
& \makecell{\textbf{Full =}\\\textbf{Benchmark}} \\

\midrule

Boston
& 591 & 591 & 75 & 63 & 72 \\

Chicago
& 3,600 & 1,000 & 450 & 63 & 450 \\

Denver
& 2,355 & 1,000 & 294 & 63 & 294 \\

Houston
& 9,012 & 1,000 & 1,125 & 63 & 1,125 \\

Los Angeles
& 7,395 & 1,000 & 924 & 63 & 924 \\

Miami
& 333 & 333 & 48 & 48 & 45 \\

Phoenix
& 8,283 & 1,000 & 1,035 & 63 & 1,035 \\

Seattle
& 945 & 945 & 108 & 63 & 117 \\

\midrule

\textbf{Total (patch-days)}
& \textbf{32,514}
& \textbf{6,869}
& \textbf{4,059}
& \textbf{489}
& \textbf{4,062} \\

\textbf{Total (patch-hours)}
& \textbf{780,336}
& \textbf{164,856}
& \textbf{97,416}
& \textbf{11,736}
& \textbf{97,488} \\

\bottomrule
\end{tabularx}

\begin{tablenotes}[flushleft]
\footnotesize
\item \textbf{Notes:} Each patch-day represents one spatial
location on one simulation date, including all 24 hourly records.
Benchmark selection was capped at 1,000 training and 63 validation
patch-days per city. Cities with fewer eligible patch-days
contributed all available records.
Samples were distributed across the three simulation dates
and selected within each date using a deterministic hash
ordering (seed 2026).
The benchmark test set includes the complete spatially
held-out internal test partition.
Full partition counts were derived from Supplementary
Table~\ref{tab:multicity_dataset}.
\end{tablenotes}

\end{threeparttable}
\end{table}

\clearpage

\begin{table}[htbp]
\centering
\begin{threeparttable}
\caption{\textbf{Detailed architecture and configuration of SHADE-UTCI.}}
\label{tab:shade_architecture}

\scriptsize
\setlength{\tabcolsep}{3pt}
\renewcommand{\arraystretch}{1.1}

\begin{tabularx}{\linewidth}{
    @{}p{0.29\linewidth}
    p{0.19\linewidth}
    >{\raggedright\arraybackslash}X@{}
}
\toprule

\textbf{Component}
& \textbf{Parameter}
& \textbf{Configuration} \\

\midrule

\multicolumn{3}{@{}l}{\textbf{Panel A. Inputs and static encoder}} \\
\addlinespace[2pt]

Prediction region
& Spatial dimensions
& $512\times512$ pixels \\

Morphology context
& Spatial dimensions
& $896\times896$ pixels \\

Context margin
& Per side
& 192 pixels \\

Static encoder inputs
& Input channels
& Building height, canopy height, terrain elevation,
and validity mask \\

Static encoder
& Architecture
& Residual U-Net encoder with five scales \\

Base width
& Feature channels
& 24, doubled at each of four downsampling steps \\

Coarsest scale
& Context aggregation
& Dilated residual blocks with dilation rates of 1, 2, 4, and 8 \\

Static feature caching
& Temporal dependence
& None; computed once per location \\

Full-context feature pyramid
& Side lengths
& 896, 448, 224, 112, and 56 pixels \\

Center-cropped feature pyramid
& Side lengths
& 512, 256, 128, 64, and 32 pixels \\

\midrule

\multicolumn{3}{@{}l}{
\textbf{Panel B. Exact shadow and hourly conditioning}} \\
\addlinespace[2pt]

Shadow algorithm
& Implementation
& Port of SOLWEIG \texttt{shadowingfunction\_wallheight\_23};
no learnable parameters \\

Shadow receptors
& Spatial extent
& Ground receptors in the central $512\times512$-pixel region \\

Potential occluders
& Spatial extent
& Full $896\times896$-pixel morphology context \\

Vegetation parameters
& Transmissivity; trunk ratio
& 0.03; 0.25 \\

Shadow hours
& Temporal coverage
& $h$, $h-1$, $h-2$, and $h-3$ \\

Shadow-history channels
& Number and composition
& Eight channels: four hourly shadow maps,
lag-weighted shadow, shadow change from $h-1$ to $h$,
and day/night indicators for $h$ and $h-1$ \\

Shadow encoder
& Architecture
& Full-resolution pyramid at five spatial scales \\

Feature fusion
& Operation
& Concatenation, $1\times1$ convolution,
residual block, and FiLM \\

FiLM scalar term
& Input features
& 25 scalar features \\

FiLM spatial term
& Spatial dimensions
& Central $512\times512$ meteorological fields
average-pooled to $32\times32$ pixels \\

FiLM spatial term
& Input channels
& Nine channels: wind speed, relative humidity,
air temperature, pressure, global, diffuse, and direct
shortwave radiation, and sine and cosine of wind direction \\

Final FiLM layers
& Initialization
& Zero \\

\midrule

\multicolumn{3}{@{}l}{
\textbf{Panel C. Height-aware solar attention (HSA)}} \\
\addlinespace[2pt]

Geometry encoder
& Feature scale
& 1/8 \\

Attention application
& Feature scales
& 1/8 and 1/16 \\

Attention layers
& Layers per scale
& 2 \\

Attention heads
& Heads per layer
& 4 \\

Attention hidden dimension
& Feature channels
& 64 \\

Fixed reference distances
& Sampling distances
& 8, 24, 64, 128, and 192~m before learned adjustment \\

Adaptive references
& Number of distances
& 3 \\

Adaptive height fractions
& Height multipliers
& 0.25, 0.5, and 1.0 \\

Context height scale
& Height bounds
& 2--150~m \\

Longitudinal offset
& Maximum adjustment
& $\pm15\%$ of each reference distance \\

Maximum directional distance
& Sampling distance cap
& 384~m after learned adjustment \\

Lateral offset
& Maximum adjustment
& $\pm4$~m \\

Pedestrian receptor height
& Height above ground
& 1.1~m \\

Out-of-support references
& Attention handling
& Invalid references masked; local token retained \\

\midrule

\multicolumn{3}{@{}l}{\textbf{Panel D. Decoder and output}} \\
\addlinespace[2pt]

Decoder
& Number and stages
& One decoder with four upsampling stages
to $512\times512$ pixels \\

Refinement block
& Input features
& Decoder output and eight shadow-history channels \\

Refinement block
& Operation
& Residual refinement with a zero-initialized output layer \\

Output head
& Operation
& $1\times1$ convolution for nine target variables,
including an auxiliary direct UTCI prediction \\

Final UTCI
& Calculation
& Fixed UTCI polynomial using predicted $T_{\mathrm{mrt}}$
and meteorological inputs; no learned UTCI residual \\

Total trainable parameters
& Model size
& 20,587,942 (20.59 million) \\

\bottomrule
\end{tabularx}

\begin{tablenotes}[flushleft]
\footnotesize
\item \textbf{Notes:} FiLM, feature-wise linear modulation.
The 25 scalar features represent time of day, day of year,
solar elevation and azimuth, geographic coordinates,
mean elevation, fixed UTC offset, metric grid-transformation
coefficients, pixel size, and solar elevation and azimuth
for hours $h-1$ to $h-3$.
Hours preceding the start of the simulation day are
treated as nighttime. The lag-weighted shadow map uses
the ground-temperature memory weights of the SOLWEIG
surface temperature delay scheme.
The 384-m sampling distance cap does not guarantee
valid spatial support at that distance for every prediction cell.
Comparison architectures and ablation configurations
are described in Supplementary Table~\ref{tab:model_definitions}.
\end{tablenotes}

\end{threeparttable}
\end{table}

\clearpage
\begin{table}[htbp]
\centering
\begin{threeparttable}
\caption{\textbf{Loss functions and weighting coefficients used in SHADE-UTCI.}}
\label{tab:shade_loss}

\scriptsize
\setlength{\tabcolsep}{3pt}
\renewcommand{\arraystretch}{1.16}

\begin{tabularx}{\linewidth}{
    @{}p{0.34\linewidth}
    p{0.23\linewidth}
    >{\raggedright\arraybackslash}X
    >{\centering\arraybackslash}p{0.09\linewidth}@{}
}
\toprule

\multicolumn{4}{@{}l}{\textbf{Panel A. Primary prediction losses}} \\
\addlinespace[2pt]

\textbf{Target variable}
& \textbf{Symbol}
& \textbf{Loss function}
& \textbf{Weight} \\

\midrule

Universal thermal climate index
& UTCI
& Normalized Smooth L1
& 1.00 \\

Mean radiant temperature
& $T_{\mathrm{mrt}}$
& Normalized Smooth L1
& 0.70 \\

\addlinespace[2pt]

Downward shortwave radiation
& $K_{\downarrow}$
& Normalized Smooth L1
& 0.15 \\

Upward shortwave radiation
& $K_{\uparrow}$
& Normalized Smooth L1
& 0.15 \\

Downward longwave radiation
& $L_{\downarrow}$
& Normalized Smooth L1
& 0.15 \\

Upward longwave radiation
& $L_{\uparrow}$
& Normalized Smooth L1
& 0.15 \\

\addlinespace[2pt]

Ground surface temperature
& $T_g$
& Normalized Smooth L1
& 0.25 \\

Transmission-weighted solar visibility
& $S_{\mathrm{vis}}$
& Normalized Smooth L1
& 0.10 \\

Absorbed radiant flux density
& $S_{\mathrm{str}}$
& Normalized Smooth L1
& 0.30 \\

\midrule

\multicolumn{4}{@{}l}{
\textbf{Panel B. Auxiliary and physics-guided losses}} \\
\addlinespace[2pt]

\textbf{Loss component}
& \textbf{Prediction target}
& \textbf{Loss function}
& \textbf{Weight} \\

\midrule

Additional thermal supervision
& Direct $T_{\mathrm{mrt}}$ output
& Normalized Smooth L1
& 0.25 \\

\addlinespace[2pt]

Auxiliary direct UTCI supervision
& Direct UTCI output
& Normalized Smooth L1
& 0.10 \\

\addlinespace[2pt]

Absorbed radiation reconstruction
& Reference-derived $\log S_{\mathrm{str}}$
& Log-space Smooth L1
& 0.10 \\

\addlinespace[2pt]

Radiation non-negativity
& $K_{\downarrow}$, $K_{\uparrow}$,
$L_{\downarrow}$, $L_{\uparrow}$
& Scaled squared penalty
& 0.02 \\

\addlinespace[2pt]

Multi-scale HSA visibility
& Average-pooled $S_{\mathrm{vis}}$
& Binary cross-entropy with logits
& 0.03 \\

\bottomrule
\end{tabularx}

\begin{tablenotes}[flushleft]
\footnotesize
\item \textbf{Notes:} Primary prediction losses use
training-statistic normalization, Smooth L1 with $\beta=0.5$,
and variable-specific validity masks.
The weighted sum is divided by the sum of included weights
(2.95 when all nine targets are included).
Additional thermal supervision is applied to the same direct
$T_{\mathrm{mrt}}$ prediction used by the fixed UTCI layer.
The direct UTCI prediction is supervised as an auxiliary output;
final UTCI is calculated using the fixed polynomial.
The absorbed radiation reconstruction network receives
predicted radiation and visibility with detached gradients
and uses log-space Smooth L1 with $\beta=0.1$.
Its loss does not impose radiative closure on the primary
predictions.
HSA visibility supervision uses average-pooled soft targets
over valid daylight cells, with losses averaged across
the two scales.
Full-resolution $S_{\mathrm{vis}}$ and internal HSA visibility
logits are distinct outputs.
$S_{\mathrm{vis}}$ is transmission-weighted and can take
intermediate values between zero and one.
Radiation non-negativity scales are 1,000, 300, 600,
and 600~W\,m$^{-2}$ for $K_{\downarrow}$, $K_{\uparrow}$,
$L_{\downarrow}$, and $L_{\uparrow}$, respectively.
\end{tablenotes}

\end{threeparttable}
\end{table}

\clearpage
\begin{table}[htbp]
\centering
\begin{threeparttable}
\caption{\textbf{Model training and evaluation configuration.}}
\label{tab:training_config}

\scriptsize
\setlength{\tabcolsep}{3pt}
\renewcommand{\arraystretch}{1.16}

\begin{tabularx}{\linewidth}{
    @{}p{0.34\linewidth}
    >{\raggedright\arraybackslash}X@{}
}
\toprule

\textbf{Parameter}
& \textbf{Configuration} \\

\midrule

\multicolumn{2}{@{}l}{\textbf{Panel A. Benchmark training}} \\
\addlinespace[2pt]

Model initialization
& Random initialization; no pretrained checkpoint \\

Random seed
& 2026 \\

Training dataset
& 164,856 patch-hours
(Supplementary Table~\ref{tab:benchmark_subset}) \\

Validation dataset
& 11,736 patch-hours \\

GPU configuration
& One NVIDIA RTX 5880 Ada Generation GPU (48~GB) \\

\addlinespace[2pt]

Optimizer
& AdamW \\

Initial learning rate
& $2\times10^{-4}$ \\

Weight decay
& $10^{-4}$ \\

Micro-batch size
& 8 \\

Gradient accumulation
& 8 steps \\

Effective batch size
& 64 \\

Epoch definition
& One pass over all training patch-hours in a seeded order \\

Learning rate schedule
& Cosine annealing over 100 epochs, updated once per epoch;
minimum learning rate of 2\% of the initial rate;
no warm-up \\

Maximum epochs
& 100 \\

Early-stopping patience
& 10 epochs without improvement in the thermal validation score \\

\addlinespace[2pt]

Numerical precision
& Automatic mixed precision (float16) with gradient scaling;
deterministic shadow computation and UTCI polynomial
in float32 \\

Gradient clipping
& Maximum gradient norm of 1.0 at each optimizer step \\

Checkpoint selection
& Minimum thermal validation score over the complete
benchmark validation partition \\

Selected SHADE-UTCI checkpoint
& Epoch 61; the same benchmark-trained checkpoint
was used for all reported SHADE-UTCI evaluations \\

\addlinespace[2pt]

Normalization sampling
& Two training records per city--date--hour stratum;
1,152 patch-hours \\

Normalization pixel sampling
& Up to 20,000 valid pixels per raster \\

Static normalization sampling
& Each sampled spatial location counted once within each city \\

Normalized raster values
& Clipped to $[-10,10]$ \\

\midrule

\multicolumn{2}{@{}l}{\textbf{Panel B. Evaluation protocol}} \\
\addlinespace[2pt]

Internal test dataset
& 97,488 patch-hours across eight development cities \\

Independent city test
& New York City; 138,024 patch-hours \\

Primary thermal variables
& UTCI and $T_{\mathrm{mrt}}$ \\

Prediction metrics
& Bias, MAE, RMSE, and $R^2$ \\

Primary performance summary
& City-averaged metrics with equal weight;
pooled-pixel metrics reported separately \\

Spatial reconstruction metric
& Spatial anomaly $R^2$ after patch-level demeaning \\

Performance stratification
& City, hour, solar elevation, shading condition, tree cover, and urban morphology characteristics \\

Uncertainty estimation
& 2,000 bootstrap resamples of source simulation
tiles within each city \\

Paired model comparisons
& Identical resampled source tiles across architectures \\

\bottomrule
\end{tabularx}

\begin{tablenotes}[flushleft]
\footnotesize
\item \textbf{Notes:} Normalization statistics were estimated
exclusively from the benchmark training partition and shared
across all architectures.
The thermal validation score combines global RMSE (0.50),
patch-macro MAE (0.25), and source-tile-macro MAE (0.25).
Scores for UTCI and $T_{\mathrm{mrt}}$ are normalized by
their respective training-set standard deviations and averaged.
Source-tile aggregation groups records by city, date,
and source simulation tile.
Shading conditions are classified using a reference solar
visibility threshold of 0.5, and tree cover is identified
using canopy heights above 2~m.
Shadow classification metrics are excluded from comparisons
between architectures with and without deterministic shadow
inputs.
All SHADE-UTCI evaluations use the selected benchmark
checkpoint without retraining on the full training pool.
Model-specific training durations and selected epochs
are reported in Supplementary Table~\ref{tab:training_runs}.
\end{tablenotes}

\end{threeparttable}
\end{table}

\clearpage

\begin{table}[htbp]
\centering
\begin{threeparttable}
\caption{\textbf{Training runs of the nine benchmark architectures.}
All models followed the training protocol described in
Supplementary Table~\ref{tab:training_config}.}
\label{tab:training_runs}

\scriptsize
\setlength{\tabcolsep}{2.5pt}
\renewcommand{\arraystretch}{1.16}

\begin{tabularx}{\linewidth}{
    @{}p{0.25\linewidth}
    >{\centering\arraybackslash}p{0.13\linewidth}
    *{5}{>{\centering\arraybackslash}X}@{}
}
\toprule

\textbf{Model}
& \textbf{Parameters}
& \makecell{\textbf{Selected}\\\textbf{epoch}}
& \makecell{\textbf{Last}\\\textbf{epoch}}
& \makecell{\textbf{Validation}\\\textbf{thermal score}}
& \makecell{\textbf{Training}\\\textbf{(h/epoch)}}
& \makecell{\textbf{Validation}\\\textbf{(min/epoch)}} \\

\midrule

Standard U-Net
& 7,766,466
& 100 & 100 & 0.05430 & 1.3--1.9 & 6--8 \\

Swin-style U-Net
& 27,200,294 
& 90 & 100 & 0.05065 & 1.5--2.5 & 5--9 \\

Briegel et al.\ U-Net
& 3,292,354 
& 19 & 29 & 0.09050 & 2.9 & 8--9 \\

Per-pixel MLP + shadow
& 140,802
& 33 & 43 & 0.06641 & 2.0--2.4 & 9--10 \\

U-Net + shadow
& 7,769,058 & 49 & 59 & 0.04197 & 1.5--1.7 & 5--7.5 \\

HSA + single decoder
& 18,594,574 
& 100 & 100 & 0.04787 & 1.9 & 5 \\

HSA + dual decoder
& 20,351,062
& 99 & 100 & 0.04597 & 2.5 & 8--9 \\

HSA + dual decoder + shadow
& 21,665,398
& 57 & 67 & 0.03670 & 2.6--3.1 & 9--13 \\

\addlinespace[3pt]

\textbf{SHADE-UTCI}
& 20,587,942
& 61 & 71 & \textbf{0.03666} & 2.9--3.1 & 8--14 \\

\bottomrule
\end{tabularx}

\begin{tablenotes}[flushleft]
\footnotesize
\item \textbf{Notes:} Training stopped after 10 consecutive
epochs without improvement in the thermal validation score
or upon reaching the maximum of 100 epochs.
The selected epoch corresponds to the checkpoint with the
lowest thermal validation score.
The standard U-Net, Swin-style U-Net, HSA + single decoder, and HSA + dual decoder reached the 100-epoch limit. The Briegel et al.\ U-Net stopped early at epoch 29, with no improvement in the validation thermal score after epoch 19. 
Training and validation times are reported per epoch
on a single NVIDIA RTX 5880 Ada Generation GPU.
The thermal validation score is defined in Supplementary
Table~\ref{tab:training_config}; lower values indicate
better performance.
Bold indicates the lowest available thermal validation score.
\end{tablenotes}

\end{threeparttable}
\end{table}

\clearpage
\begin{table}[htbp]
\centering
\begin{threeparttable}
\caption{\textbf{Phoenix COPE observational dataset and validation protocol.}
Observational eligibility counts and final model--observation
matching counts are reported separately.}
\label{tab:cope_validation}

\scriptsize
\setlength{\tabcolsep}{3pt}
\renewcommand{\arraystretch}{1.16}

\begin{tabularx}{\linewidth}{
    @{}p{0.38\linewidth}
    >{\raggedright\arraybackslash}X@{}
}
\toprule

\textbf{Component}
& \textbf{Configuration} \\

\midrule

\multicolumn{2}{@{}l}{
\textbf{Panel A. Observational sample and matching counts}} \\
\addlinespace[2pt]

Study city
& Phoenix, Arizona \\

Measurement dates
& Three dates across three neighborhoods \\

Total observations
& 648 \\

Observations with complete core variables
& 590 \\

Eligible conventional asphalt observations
& 289 \\

Eligible cool pavement observations
& 241 \\

\addlinespace[2pt]

Observations covered by model predictions
& 566 \\

Common valid conventional asphalt observations
& 277 (primary evaluation) \\

Common valid cool pavement observations
& 229 (sensitivity analysis) \\

\midrule

\multicolumn{2}{@{}l}{
\textbf{Panel B. Spatiotemporal matching and evaluation}} \\
\addlinespace[2pt]

Time reference
& Phoenix local standard time (UTC$-7$) \\

Simulation reference time
& Hourly interval midpoint (HH:30) \\

Temporal matching
& Linear interpolation between adjacent valid
hourly estimates \\

$T_{\mathrm{mrt}}$ measurement
& Six-directional shortwave and longwave radiation (MaRTy) \\

Primary spatial extraction
& Median of valid pixels within a raster-aligned
square window \\

Nominal spatial window half-width
& 3~m \\

Spatial extraction sensitivity
& Single raster cell containing the observation \\

\addlinespace[2pt]

Wind measurement height
& 1.7~m \\

UTCI wind reference height
& 10~m \\

Wind speed adjustment
& Neutral logarithmic wind profile \\

Surface roughness length
& $z_0=0.1$~m \\

Primary temperature variables
& Dataset-provided detrended $T_a$ and
$T_{\mathrm{mrt}}$ \\

Reference UTCI
& Calculated from observed thermal and meteorological
variables with height-adjusted wind speed \\

\addlinespace[2pt]

Primary evaluation variables
& $T_{\mathrm{mrt}}$ and observation-derived UTCI \\

Evaluation metrics
& Bias, MAE, and RMSE \\

Comparison pairs
& SOLWEIG-GPU--observation;
SHADE-UTCI--observation;
SHADE-UTCI--SOLWEIG-GPU \\

Primary comparison metric
& $\Delta\mathrm{MAE}
=\mathrm{MAE}_{\mathrm{SHADE}}
-\mathrm{MAE}_{\mathrm{SOLWEIG}}$ \\

Uncertainty estimation
& 95\% percentile confidence intervals from
5,000 paired bootstrap resamples of the six
neighborhood--surface groups \\

Meteorological forcing sensitivity
& Predicted $T_{\mathrm{mrt}}$ combined with
observed meteorological variables \\

\bottomrule
\end{tabularx}

\begin{tablenotes}[flushleft]
\footnotesize
\item \textbf{Notes:} Measurements were collected in
Garfield (18 August 2020), Maryvale (5 September 2020),
and Westcliff (20 September 2020).
Conventional asphalt eligibility requires complete core
variables, \texttt{StreetCover}=8, and exclusion of
designated reference sites A/B.
Cool pavement eligibility requires complete core variables,
\texttt{StreetCover}=10 or \texttt{SurfaceCover}=10,
and the same reference-site exclusion.
These subsets do not necessarily exhaust or partition
the 590 complete observations.
The spatial extraction window extends
$n=\lceil 3/\Delta\rceil$ pixels in each raster direction
from the observation-containing cell, where $\Delta$
is the grid spacing in meters.
The window is clipped at raster boundaries.
Detrended temperatures were obtained directly from the
observational dataset.
Reference UTCI was calculated from observed variables.
All three comparison pairs use common valid observations
and model predictions for each evaluated variable.
Phoenix was included in model development on separate
simulation dates; the COPE observations provide
independent field validation within a development city.
Validation results are reported in Supplementary
Table~\ref{tab:field_results}.
\end{tablenotes}

\end{threeparttable}
\end{table}

\clearpage

\begin{table}[htbp]
\centering
\begin{threeparttable}
\caption{\textbf{Estimated computational cost of SOLWEIG-GPU dataset generation.}
Estimates are based on spatial tile counts, three simulation dates
per city, and average tile-day processing times.}
\label{tab:simulation_cost}
\scriptsize
\setlength{\tabcolsep}{3pt}
\renewcommand{\arraystretch}{1.16}
\begin{tabular*}{\textwidth}{@{\extracolsep{\fill}}lrrrr}
\toprule
\textbf{City} & \textbf{Spatial tiles} & \textbf{Tile-day runs} & \textbf{GPU compute} & \textbf{End-to-end processing} \\
& & & \textbf{(hours)} & \textbf{(hours)} \\
\midrule
Boston & 45 & 135 & 16.8 & 38.1 \\
Chicago & 102 & 306 & 38.2 & 86.4 \\
Denver & 80 & 240 & 29.9 & 67.7 \\
Houston & 347 & 1,041 & 129.8 & 293.8 \\
Los Angeles & 214 & 642 & 80.1 & 181.2 \\
Miami & 42 & 126 & 15.7 & 35.6 \\
Phoenix & 203 & 609 & 75.9 & 171.9 \\
Seattle & 42 & 126 & 15.7 & 35.6 \\
\midrule
\textbf{Eight-city total} & \textbf{1,075} & \textbf{3,225} & \textbf{402.2} & \textbf{910.1} \\
New York City & 152 & 456 & 56.9 & 128.7 \\
\midrule
\textbf{Nine-city total} & \textbf{1,227} & \textbf{3,681} & \textbf{459.0} & \textbf{1,038.7} \\
\bottomrule
\end{tabular*}
\begin{tablenotes}[flushleft]
\footnotesize
\item \textbf{Notes:} A tile-day comprises 24 hourly conditions over a maximum $3,000\times3,000$-pixel core with a 200-pixel computational buffer on each side, yielding at most $3,400\times3,400$ pixels. GPU compute and end-to-end processing times are estimated from the mean measured runtimes per tile-day on a single NVIDIA RTX 5880 Ada Generation GPU (448.9 and 1,015.9~s, respectively; Supplementary Table~\ref{tab:runtime}). End-to-end processing includes CPU computation of wall heights and aspects, reading of meteorological forcing, and output storage. Reported costs represent single-GPU-equivalent hours. Totals were calculated before rounding.
\end{tablenotes}
\end{threeparttable}
\end{table}

\clearpage

\subsection*{Supplementary Figures}

\begin{figure}[htbp]
\centering
\includegraphics[width=\textwidth]{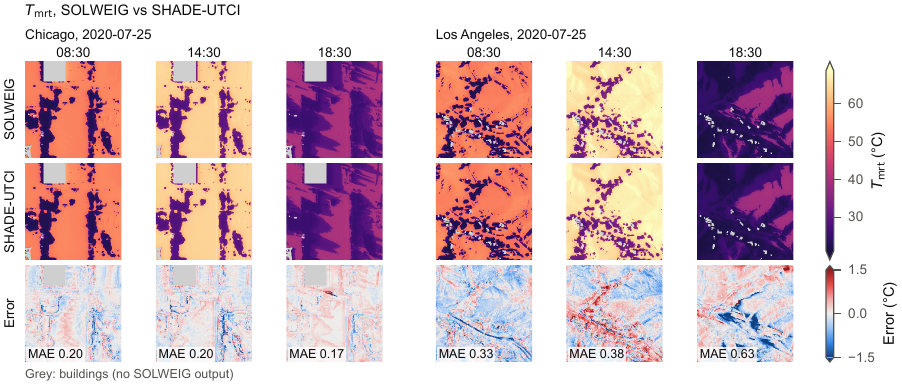}
\caption{\textbf{Mean radiant temperature at the held-out test patches of Fig.~\ref{fig:accuracy}a.} $T_{\mathrm{mrt}}$ from SOLWEIG-GPU (top row), SHADE-UTCI (middle row) and their difference, SHADE-UTCI minus SOLWEIG-GPU (bottom row), for the Chicago and Los Angeles patches on 25 July 2020 at 08:30, 14:30 and 18:30 local standard time. Reference and prediction share one colour scale; errors are clipped at $\pm1.5$~$^\circ$C, the 99th percentile of absolute $T_{\mathrm{mrt}}$ error over the test set, rounded up to 0.5~$^\circ$C. Numbers give the patch MAE (0.17--0.20~$^\circ$C in Chicago, 0.33--0.63~$^\circ$C in Los Angeles). Grey, buildings, for which SOLWEIG-GPU produces no pedestrian-level output.}
\label{fig:reconstruction_tmrt}
\end{figure}

\clearpage

\begin{figure}[htbp]
\centering
\includegraphics[width=\textwidth]{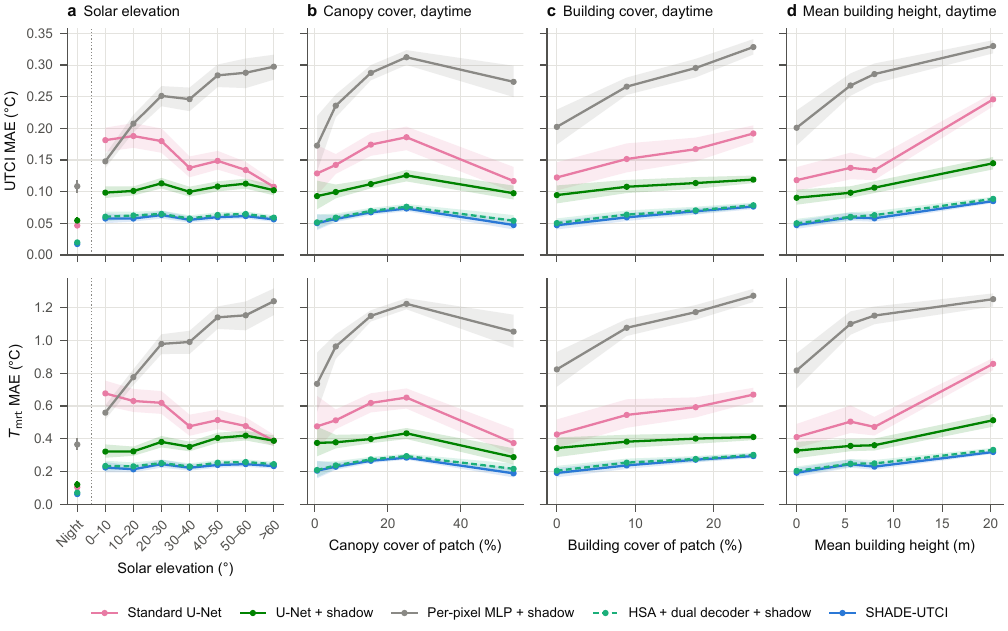}
\caption{\textbf{Error by solar elevation and urban form.} UTCI (top) and $T_{\mathrm{mrt}}$ (bottom) MAE on the benchmark test split (4,062 patch-days; 97,488 patch-hours), pooled over pixels within each bin. \textbf{a}, By solar elevation of the simulated hour; night hours are shown separately. \textbf{b--d}, Daytime error by the canopy cover, building cover and mean building height of each patch. Canopy cover is the fraction of pixels with tree height $\geq$1~m, building cover the fraction with building height $\geq$2~m, and mean building height is averaged over building pixels. Bins are quintiles of the test patches; quintiles with identical bounds are merged, so building cover and building height have four bins. Points are plotted at the bin median. Shading shows 95\% confidence intervals from a city-stratified bootstrap over source tiles (2,000 draws, identical for all models). HSA, height-aware solar attention.}
\label{fig:conditions}
\end{figure}

\clearpage

\begin{figure}[htbp]
\centering
\includegraphics[width=\linewidth]{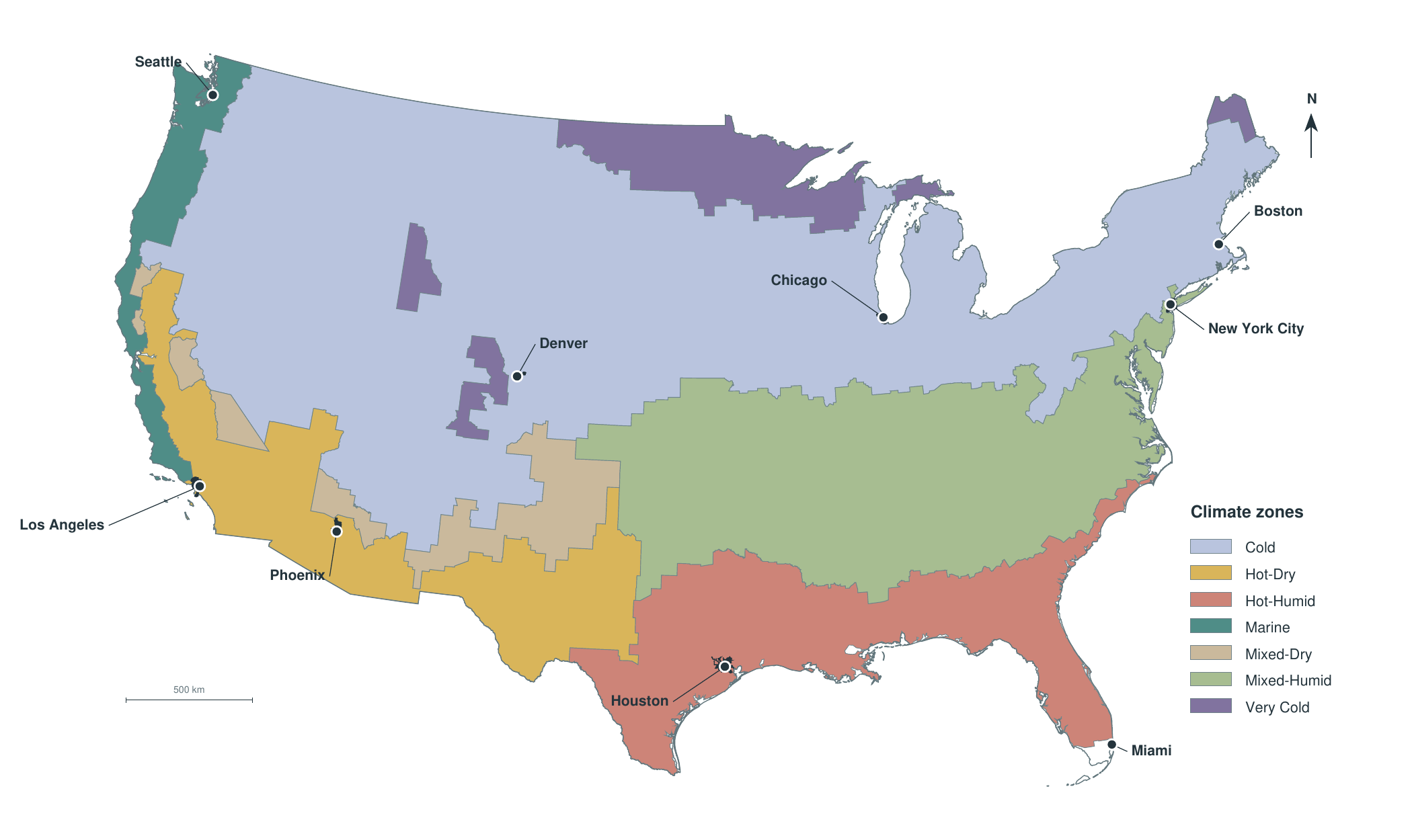}
\caption{\textbf{Study areas and climate zones across the United States.}
Black markers indicate the nine study cities. Background colors indicate the Building America climate zones: Cold, Hot-Dry, Hot-Humid, Marine, Mixed-Dry, Mixed-Humid, and Very Cold. Eight cities were used for model development, and New York City was reserved for independent evaluation.}
\label{fig:study_areas}
\end{figure}

\clearpage

\begin{figure}[htbp]
\centering
\includegraphics[width=0.95\textwidth]{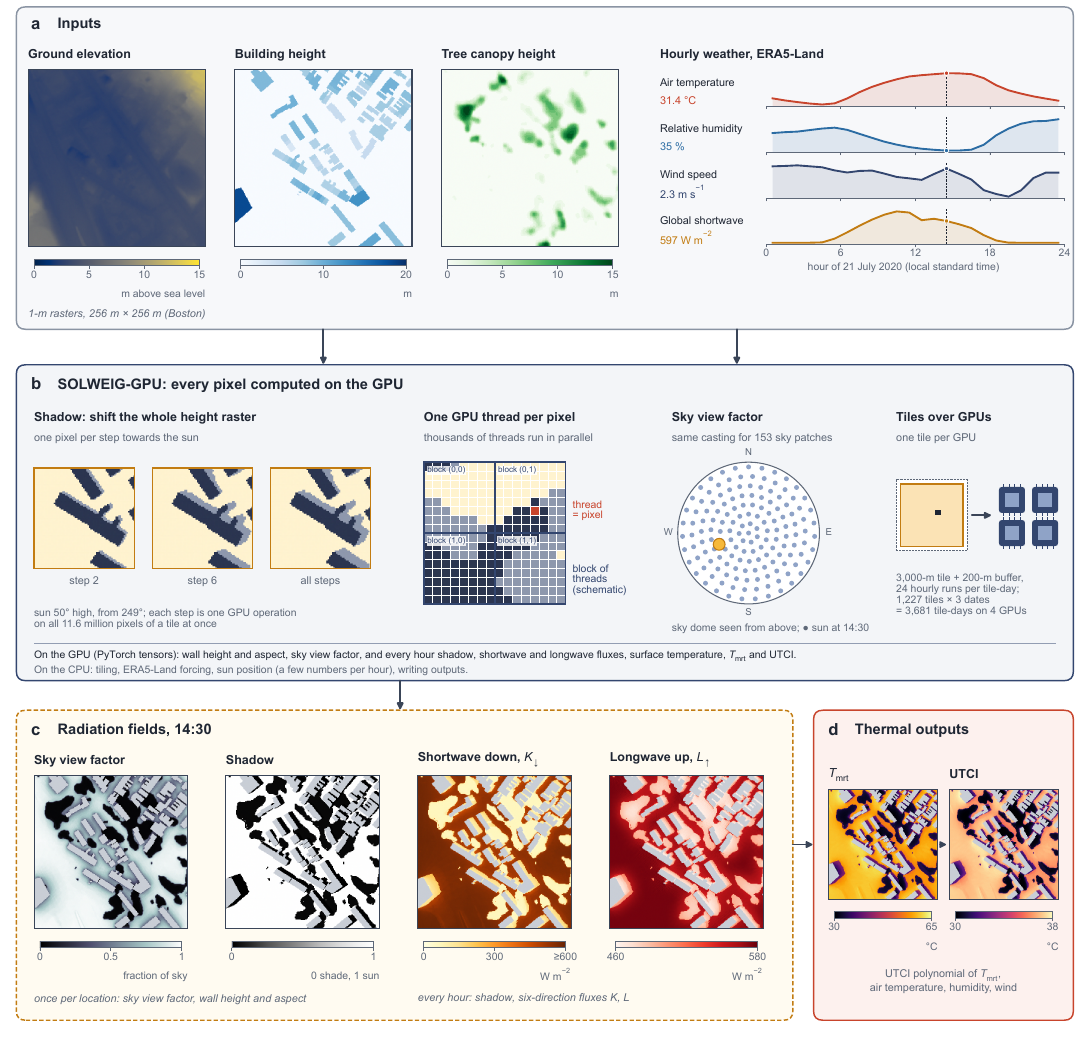}
\caption{\textbf{SOLWEIG-GPU simulation workflow.}
Building surface elevation, canopy height, and terrain elevation provide the urban geometry. ERA5-Land meteorological forcing and midpoint solar geometry support calculations of shading, wall orientation, sky view factors, and shortwave/longwave radiation exchanges. Absorbed radiant flux density determines pedestrian-level mean radiant temperature ($T_{\mathrm{mrt}}$). UTCI is subsequently calculated using $T_{\mathrm{mrt}}$, air temperature, relative humidity, and background 10-m wind speed. The ground-surface temperature output is an absolute modeled temperature, whereas the internal surface--air temperature perturbation is a distinct variable.}
\label{fig:solweig_workflow}
\end{figure}

\clearpage

\begin{figure}[htbp]
\centering
\includegraphics[width=\linewidth,height=0.76\textheight,keepaspectratio]{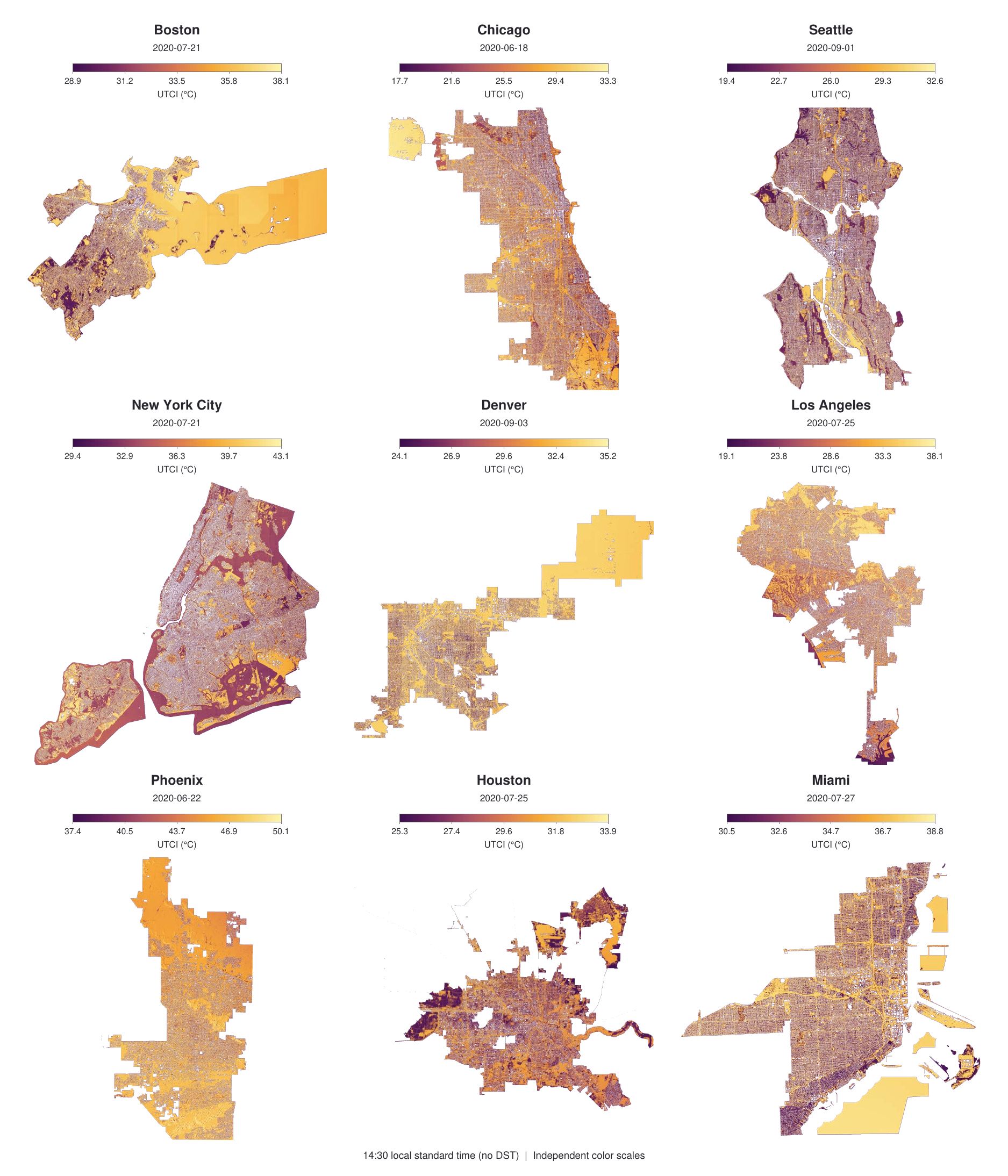}
\caption{\textbf{Examples of SOLWEIG-GPU-simulated UTCI across nine US cities.}
Maps show UTCI at 14:30 local standard time on a selected warm-season date in 2020 for each city. Each map uses a separate color scale ($^\circ$C) to illustrate within-city spatial variation. All maps were generated from SOLWEIG-GPU simulations used to construct the SHADE-UTCI dataset.}
\label{fig:solweig_utci_examples}
\end{figure}

\clearpage

\begin{figure}[htbp]
\centering
\includegraphics[width=\linewidth]{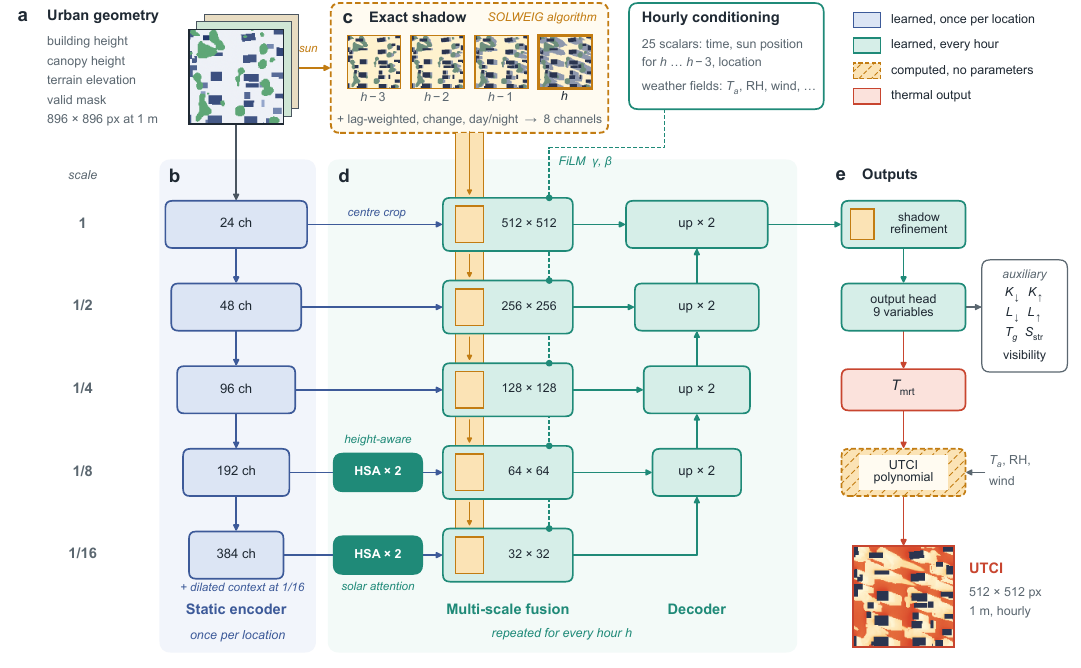}
\caption{\textbf{Architecture of SHADE-UTCI.}
\textbf{(a)} Urban geometry inputs comprise building height, canopy height, terrain elevation, and a validity mask on an $896\times896$-pixel context at 1-m resolution.
\textbf{(b)} The five-scale static encoder processes urban geometry once per location, independently of meteorological conditions and solar geometry.
\textbf{(c)} Ground shading is computed using the SOLWEIG shadow algorithm for hours $h-3$ to $h$ and represented by eight shadow-history channels. This component contains no learnable parameters.
\textbf{(d)} At each scale, center-cropped static features are fused with shadow features (orange) and conditioned through FiLM using 25 scalar features and spatial meteorological fields. HSA operates on static features at 1/8 and 1/16 resolution. A single decoder upsamples the fused features to the $512\times512$-pixel prediction grid.
\textbf{(e)} A full-resolution refinement block integrates shadow information before the output head. The model predicts $T_{\mathrm{mrt}}$ and auxiliary variables, and UTCI is calculated from predicted $T_{\mathrm{mrt}}$, air temperature, relative humidity, and 10-m wind speed using the fixed UTCI polynomial. Maps are schematic illustrations.}
\label{fig:shade_architecture}
\end{figure}

\clearpage

\subsection*{Supplementary Methods}

\paragraph{Residual decoder fusion in dual-decoder ablations.}
The two dual-decoder ablations in Supplementary
Table~\ref{tab:model_definitions} use residual feature fusion.
Let $F^{\mathrm{dir}}$ and $F^{\mathrm{bg}}$ denote the
final directional and background features after
visibility-conditioned multi-scale exchange.
The fused representation is
\begin{equation}
F_{\mathrm{out}}=F^{\mathrm{dir}}+
g_{1\times1}\!\left([F^{\mathrm{dir}},F^{\mathrm{bg}}]\right),
\end{equation}
where brackets denote channel concatenation and
$g_{1\times1}$ is a learned convolution.
Visibility conditions the intermediate feature exchange,
and the final fusion weights are learned.

\paragraph{Primary multi-task supervision.}
For target $j$, let $\mathcal{M}_j$ denote its valid-pixel
set, and let $\widehat z_{j,p}$ and $z_{j,p}$ denote the
normalized prediction and reference, respectively.
The primary objective is
\begin{equation}
\mathcal{L}_{\mathrm{primary}}=
\frac{1}{\sum_{j\in\mathcal{V}}w_j}
\sum_{j\in\mathcal{V}}w_j
\frac{1}{|\mathcal{M}_j|}
\sum_{p\in\mathcal{M}_j}
\operatorname{SmoothL1}_{0.5}
\!\left(\widehat z_{j,p}-z_{j,p}\right),
\end{equation}
where $\mathcal{V}$ contains targets with valid supervision
in the batch.
The sum of weights is 2.95 when all nine targets are included.
Individual loss weights and auxiliary supervision terms
are listed in Supplementary Table~\ref{tab:shade_loss}.

\paragraph{Auxiliary absorbed-radiation reconstruction.}
The reference absorbed radiant flux density is derived
from the reference mean radiant temperature as
\begin{equation}
S_{\mathrm{ref}}=\epsilon_L\sigma
\left(T_{\mathrm{mrt,ref}}+273.2\right)^4,
\end{equation}
where $\epsilon_L=0.95$ and
$\sigma=5.67051\times10^{-8}$~W\,m$^{-2}$\,K$^{-4}$,
consistent with the implemented SOLWEIG conversion.
The auxiliary network receives the four predicted radiation
components and full-resolution solar visibility with
detached gradients.
The radiation components are scaled by 1,000, 300, 600,
and 600~W\,m$^{-2}$ for $K_{\downarrow}$, $K_{\uparrow}$,
$L_{\downarrow}$, and $L_{\uparrow}$, respectively.
The reconstructed positive flux is parameterized as
\begin{equation}
\widetilde S_{\mathrm{aux}}=
S_0\exp\!\left[
2\tanh\!\left(g_{\mathrm{aux}}
(\boldsymbol{x}_{\mathrm{stop}})\right)
\right],
\qquad
S_0=400~\mathrm{W\,m^{-2}}.
\end{equation}
The reconstruction loss uses Smooth L1 with $\beta=0.1$
in log-flux space, with fluxes expressed numerically in
W\,m$^{-2}$ and reference values lower-bounded at
1~W\,m$^{-2}$ before logarithmic transformation.
The primary $S_{\mathrm{str}}$ prediction is independently
supervised.
The auxiliary reconstruction does not determine the final
$T_{\mathrm{mrt}}$ prediction or enforce radiative closure
on the primary outputs.

\paragraph{HSA visibility supervision.}
Reference transmission-weighted solar visibility is
average-pooled to the 1/8 and 1/16 prediction-region grids.
Binary cross-entropy with logits is evaluated on cells
with a pooled target-validity fraction greater than 0.999,
valid HSA geometry support, and positive solar elevation.
The losses are averaged across the two scales.
The pooled targets represent continuous visibility fractions.

\paragraph{Thermal checkpoint selection.}
For each thermal variable
$y\in\{\mathrm{UTCI},T_{\mathrm{mrt}}\}$,
the validation score is
\begin{equation}
S_y=
\frac{
0.50\,\mathrm{RMSE}_{y,\mathrm{global}}
+0.25\,\mathrm{MAE}_{y,\mathrm{patch}}
+0.25\,\mathrm{MAE}_{y,\mathrm{tile}}
}{
\sigma_{y,\mathrm{train}}
},
\end{equation}
where $\sigma_{y,\mathrm{train}}$ is the standard deviation
estimated from the training-only normalization sample.
Patch-macro MAE assigns equal weight to evaluated
patch-hours.
Source-tile-macro MAE assigns equal weight to
city--date--source-tile groups after pooling valid pixels
within each group.
The combined thermal validation score is
\begin{equation}
S_{\mathrm{thermal}}=
\frac{S_{\mathrm{UTCI}}+S_{T_{\mathrm{mrt}}}}{2}.
\end{equation}
The checkpoint minimizing this score on the fixed
benchmark validation subset is selected for evaluation.

\paragraph{Spatial anomaly evaluation.}
For each evaluated patch-hour $i$ and variable $y$,
the prediction and reference are independently demeaned
over their common valid pixels:
\begin{equation}
\widehat y'_{i,p}
=
\widehat y_{i,p}-\overline{\widehat y}_i,
\qquad
y'_{i,p}
=
y_{i,p}-\overline y_i.
\end{equation}
The paired anomalies are pooled across evaluated
patch-hours to calculate
\begin{equation}
R^2_{\mathrm{anomaly}}
=
1-
\frac{
\sum_i\sum_{p\in\mathcal{M}_i}
\left(\widehat y'_{i,p}-y'_{i,p}\right)^2
}{
\sum_i\sum_{p\in\mathcal{M}_i}
\left(y'_{i,p}\right)^2
},
\end{equation}
where $\mathcal{M}_i$ denotes the common valid-pixel set
of patch-hour $i$.
This metric evaluates within-patch spatial reconstruction
independently of differences in patch-mean thermal conditions.

\paragraph{COPE spatiotemporal matching.}
The spatial extraction and observational eligibility
criteria are described in Supplementary
Table~\ref{tab:cope_validation}.
Adjacent valid HH:30 estimates are linearly interpolated
to observation times without bridging missing interior hours.
For observations between the day boundary and the first
or last simulation midpoint, the nearest endpoint is used.
Measured wind speed is adjusted to the UTCI reference
height using a neutral logarithmic wind profile:
\begin{equation}
V_{10}=V_{1.7}
\frac{\ln(10/z_0)}{\ln(1.7/z_0)},
\qquad
z_0=0.1~\mathrm{m}.
\end{equation}
Observation-derived UTCI is calculated using the supplied
detrended air temperature and mean radiant temperature,
measured relative humidity, and height-adjusted wind speed.
The same UTCI wind speed bounds of
0.5--17~m\,s$^{-1}$ are applied.
The meteorological forcing sensitivity analysis combines
model-predicted $T_{\mathrm{mrt}}$ with observed
meteorological variables.

\end{document}